\newif\ifFull
\Fulltrue
\ifdefined\EXTENDED
\Fullfalse
\else
\fi
\newif\ifExtended
\ifFull\Extendedfalse\else\Extendedtrue\fi

\RequirePackage{amsmath}
\documentclass[11pt,a4paper]{article}
\usepackage[margin=27mm]{geometry}
\usepackage{amsthm}
\usepackage[T1]{fontenc}
\usepackage{lmodern}
\begingroup\fontencoding{T1}\fontfamily{lmr}\selectfont\endgroup
\DeclareFontShape{T1}{lmr}{m}{scit}{<->ssub*lmr/m/scsl}{}
\usepackage[bookmarks,hidelinks]{hyperref}
\hypersetup{pdftitle={Deterministic Leader Election in Multi-Hop Beeping Networks},pdfauthor={Klaus-Tycho Foerster, Jochen Seidel, Roger Wattenhofer}}
\usepackage{amsfonts}
\usepackage{amssymb}

\usepackage[capitalize,noabbrev]{cleveref}
\usepackage{xspace}
\usepackage{refcount}
\usepackage[titlenotnumbered,tworuled]{algorithm2e}
\usepackage{graphicx}
\usepackage{xparse}
\usepackage[english]{babel}
\useshorthands{"}
\defineshorthand{"=}{\penalty1000\discretionary{}{}{}\penalty10000\hskip0pt}
\usepackage{paralist}
\usepackage[utf8]{inputenc}

\title{Deterministic Leader Election in Multi-Hop Beeping Networks\thanks{A preliminary extended abstract appeared at DISC 2014~\cite{DBLP:conf/wdag/ForsterSW14}.}}
\author{Klaus-Tycho Foerster$^{1,2}$
\and Jochen Seidel$^{2}$\thanks{Now at Google Zurich, Switzerland.}
\and Roger Wattenhofer$^{2}$}
\date{\small $^{1}$TU Dortmund, Otto-Hahn-Str.\ 16, 44227 Dortmund, Germany\\
$^{2}$ETH Zurich, Gloriastrasse 35, 8092 Zurich, Switzerland}

\NewDocumentEnvironment{tightenumerate}{O{\theenumi.}O{}}{\begin{list}{#1}{\usecounter{enumi} \itemsep 0pt \parsep 0pt \leftmargin 5mm \labelwidth 5mm \parskip 0pt \topsep 0pt #2}}{\end{list}}

\NewDocumentEnvironment{tightitemize}{O{\labelitemi}O{}}{\begin{list}{#1}{\itemsep 0pt \parsep 0pt \leftmargin 4mm \settowidth{\labelwidth}{\labelitemi} \parskip 0pt \topsep 0pt #2}}{\end{list}}

\newtheorem{theorem}{Theorem}
\AddToHook{cmd/@begintheorem/after}{\phantomsection}
\newtheorem{lemma}{Lemma}
\newtheorem{corollary}{Corollary}
\theoremstyle{definition}

\crefname{remark}{Remark}{Remarks}

\newcommand{\A}{\ensuremath{\mathcal A}\xspace}

\usepackage{multirow}

\newcommand{\N}{\ensuremath{\mathcal N}}
\newcommand{\Nat}{\ensuremath{\mathbb N}}
\DeclareMathOperator{\id}{id}

\newenvironment{algo}{%
  \algorithm
}{%
  \endalgorithm
}

\begin{document}

\SetAlgoVlined
\DontPrintSemicolon
\SetCommentSty{emph}
\SetKwProg{Proc}{Procedure}{:}{end}
\SetKwProg{MyAlgo}{Algorithm:}{}{end}
\SetKwComment{Comment}{$\triangleright$ }{}

\SetKw{Initialize}{initialize}
\SetKw{Beep}{beep}
\SetKw{Listen}{listen}
\SetKw{Wait}{wait}
\SetKw{Terminate}{terminate}

\SetKw{Beeps}{beeps}
\SetKw{Listens}{listens}

\SetKwFunction{Campaigning}{Campaigning}
\SetKwFunction{longestid}{campaign\_"=longest\_id}
\SetKwFunction{highestid}{campaign\_"=highest\_id}
\SetKwFunction{transmitid}{campaign\_"=transmit\_id}

\maketitle
\begin{abstract}
We study deterministic leader election in multi-hop radio networks in the beeping model.
More specifically, we address explicit leader election:
One node is elected as the leader, the other nodes know its identifier, and the algorithm terminates at some point with the network being quiescent.
No initial knowledge of the network is assumed, i.e., nodes know neither the size of the network nor their degree, they only have a unique identifier.
Our main contribution is a deterministic explicit leader election algorithm in the synchronous beeping model with a run time of $O(D \log n)$ rounds on graphs of diameter $D$ with $n\geq 2$ nodes and $O(\log n)$-bit identifiers.
This is achieved by carefully combining a fast local election algorithm with two new techniques for synchronization and communication in radio networks.

The proof supplement and a Lean formalization of all 38 numbered results accompany this version.
\end{abstract}

\section{Introduction}
\label{M-sec:introduction}

Distributed computing and wireless communication are prime application areas for randomization, as randomized algorithms are often both simpler and more efficient than their deterministic counterparts.
However, in some cases the randomized algorithm is only of Monte Carlo nature, i.e., with some probability the algorithm fails.
This is a problem if the randomized algorithm is used as a starting point for other (deterministic and Las Vegas) algorithms, as the algorithm as a whole can also not provide any guarantees anymore.
A classic example for such a basic problem is leader election, which is often used as a first step for other wireless algorithms.
We would argue in this article that leader election deserves to be understood deterministically as well, and we present a new algorithm that solves leader election in the wireless beeping model – our algorithm is slower than the fastest known randomized algorithm, but the overhead is bearable.

The beeping model has emerged as an alternative to the traditional radio network model.
The beeping model is binary, in a synchronous time step nodes can only choose to beep or not to beep.
If a node is beeping, it does not get any feedback regarding other nodes.
On the other hand, if a node is silent, it will learn whether all its neighbors are also silent, or whether at least one neighbor is beeping.
The beeping model was introduced to the distributed computing community by Cornejo and Kuhn \cite{Cornejo2010} shortly after it was implemented \cite{Flury2010}.

In this model, we deterministically solve leader election:
All the nodes in the multi-hop network have to agree on a single leader.
As deterministic leader election is in general impossible without nodes having unique identifiers~\cite{Angluin1980}, we assume that each node is equipped with a unique ID.
We want our algorithm to be uniform, i.e., apart from their ID, nodes have no knowledge about any global or local network properties (e.g., the network size, or their degree).

Our main result is an algorithm that deterministically solves the leader election problem in $O(D \log n)$ time for $n\geq 2$, where $D$ is the diameter of the network and $n$ is the number of nodes. More precisely, it takes at most $810\,(D+1)\,l + 470\,D + 550$ rounds, where $l$ is the length of the highest ID in bits (\cref{M-cor:exact-rounds}).
When the election has terminated, all nodes in the network know the leader's ID, and the network is quiescent. We achieve this task by carefully combining several methods.

Since the publication of the preliminary version of this article~\cite{DBLP:conf/wdag/ForsterSW14}, Dufoulon, Burman, and Beauquier~\cite{new} obtained a deterministic leader election algorithm with an asymptotically optimal run time of $O(D + \log n)$ in the same uniform setting, adapting our overlay network approach to achieve termination.
For $n\geq 2$, our algorithm nevertheless terminates before the last loop exit of the variant considered in \cref{M-sec:related-work} whenever the identifiers have at most $98$ bits, or no node is at distance more than $23$ from the leader.
The present article gives the complete description and analysis of our algorithm and of its two building blocks, with corrections to the preliminary version (in \highestid, see \cref{M-subsec:detailsalgo}, in the balanced execution, see \cref{M-sec:balanced-executions}, and in the termination detection, see \cref{M-sec:quiesc-lead-elect}):
the balanced execution technique, which runs an arbitrary sequence of beeping algorithms one after the other without global synchronization, and the overlay network, which lets a candidate detect that its election has completed.

\subsection{Overview}
\label{M-sec:overview}

First, we describe a \Campaigning algorithm (\cref{M-sec:conv-your-neighb}) that can be compared to one iteration of a real-world political campaign:
Every node is equipped with a candidate leader and attempts to convince its neighborhood that this candidate would make a great leader.
The idea is that, if enough campaigns are performed, everyone will be convinced of the same leader, whose influence spreads at least one hop per iteration.
In other words, we would like to perform multiple campaigns, one after another.

As it turns out, in the beeping model ensuring that the next algorithm starts synchronized is a non-trivial task.
We thus develop a technique that allows us to sequentially execute algorithms (\cref{M-sec:conv-your-netw}) and apply it to the \Campaigning algorithm (\cref{M-sec:lead-election}).

The third method establishes a ``back-channel'' (\cref{M-sec:terminating}) that directs messages towards a specific node, in our case the current candidate leaders.
This allows the last remaining candidate to detect its election and turn the network quiescent.
Our main result is now obtained by executing the \Campaigning algorithm multiple times sequentially, while at the same time using the back-channel to notify the global leader when its successful election is detected.
Lastly, we show how our algorithm can be extended to include a simple synchronized wake-up protocol (\cref{M-sec:wake-up-protocol}).

\begin{figure*}[t]
  \centering
  \includegraphics{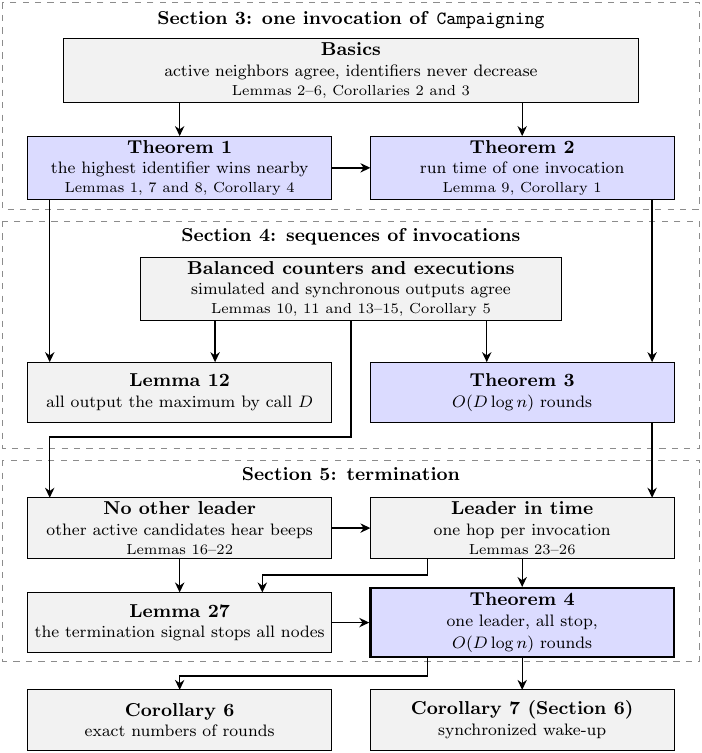}
  \caption{Overview of the proofs. An arrow leads from a result to one that builds on it; only the main dependencies are shown. The arrow between the first two theorems records the use of Lemma~8 in Lemma~9. The theorems are shaded. The complete proofs are given in the supplement.}
  \label{M-fig:proof}
\end{figure*}

Intuitively, the algorithm proceeds as follows.
The nodes that finish the first invocation of \Campaigning in the active role form a nonempty independent set. These nodes are potential leaders and transmit their identifiers to their neighbors.
In subsequent invocations, potential leaders correspond to clusters of nodes with the same campaigning-identifier.
In each invocation, the cluster of the highest identifier grows by one hop until it covers the network, after at most $D$ invocations.
Since $D$ is unknown, the nodes use an overlay network to signal towards their potential leader.
The node with the highest identifier learns of its election and issues the termination signal only after its cluster has absorbed all nodes and these signals have stopped.
\cref{M-fig:proof} shows how the results build on each other.

\paragraph{Supplementary material}
In this article, we describe the algorithms and present the results together with the main ideas of their proofs. The supplementary document contains all proofs in detail. Results have the same numbers in both documents, so that some numbers are skipped here; the missing ones refer to auxiliary results in the supplement.

\paragraph{Formal verification}
We also provide a formalization in the proof assistant Lean~4~\cite{deMouraU21} as supplementary material.
It implements \cref{M-fig:algo-campaign,M-fig:balanced-counter,M-fig:balanced-execution,M-fig:overlay-network,M-fig:overlay-usage} and the wake-up protocol round by round. It proves correctness and the round bounds, including the formulas in \cref{M-fig:comparison}.
The formalization was written using Claude (Anthropic) and ChatGPT (OpenAI). Claude and ChatGPT also aided in revising the original extended version of this article. The models used were Opus 5.5 and 5.6, Astra 6.2 and 6.3, and Sol 6.2. Lean checks the proofs, which do not always follow the proofs given in the text.
The definitions of the model and the algorithms and the statements of the results have to be compared with the article.

\subsection{Related Work}
\label{M-sec:related-work}
Leader election is one of the fundamental problems in distributed computing, studied over decades in various communication and network models~\cite{Lynch1996}.
We restrict ourselves to the closest results; the supplement contains an extended discussion (\cref{S-app:related}).

\paragraph{Radio networks}
In single-hop radio networks, deterministic leader election takes $\Theta(\log n)$ rounds with collision detection~\cite{Capetanakis1979,Greenberg1985,Hayes1978,Tsybakov1978} and $\Theta(n \log n)$ rounds without~\cite{Clementi2003}; for randomized algorithms, the expected run times are $\Theta(\log\log n)$~\cite{Willard1986} and $\Theta(\log n)$~\cite{Bar-Yehuda1992,Kushilevitz1998}, respectively.
In multi-hop networks, Kowalski and Pelc~\cite{Kowalski2013} show that deterministic leader election takes $\Theta(n)$ rounds with collision detection, and $\Omega(n \log n)$ rounds without, see also~\cite{Chlebus2012,DBLP:journals/siamcomp/CzumajD18}.
Their $O(n)$ algorithm requires messages of logarithmic size and an upper bound polynomial in the number of identifiers; our algorithm can be simulated in their model, and is asymptotically faster for $D \in o(n / \log n)$.
Randomized algorithms~\cite{Chlebus2012,Ghaffari2013,DBLP:conf/podc/CzumajD17,CzumajD21jacm} break the $\Omega(n \log n)$ barrier without collision detection.

\paragraph{Beeping networks}
Ghaffari and Haeupler~\cite{Ghaffari2013} give a randomized algorithm for the beeping model that runs in $O((D + \log n \log\log n) \cdot \min(\log\log n, \log \frac{n}{D}))$ rounds w.h.p., with a lower bound of $\Omega(D + \log n)$. They rely on knowledge of $n$, while our algorithm is uniform. Here and in the related work in the supplement, logarithmic factors in asymptotic bounds are at least one by convention.
Czumaj and Davies~\cite{DBLP:conf/podc/CzumajD16,CzumajD19tcs}, given $n$ and $D$, obtain an expected run time of $O(D + \log n)$.
In single-hop beeping networks, Gilbert and Newport~\cite{DBLP:conf/wdag/GilbertN15} study the size of the state machines, and with severely restricted nodes, Vacus and Ziccardi~\cite{VacusZ25} converge to a single leader with six states and without identifiers in $O(D^2 \log n)$ rounds w.h.p., but the nodes do not learn that a single leader has been elected.
Leader election with noisy channels is considered in~\cite{AshkenaziGL22}, and deterministic symmetry breaking and message passing simulations in~\cite{BeauquierBDK18,DaviesPeck25,GarncarekKKM25}.

Dufoulon, Burman, and Beauquier~\cite{new} improved on these results with a deterministic uniform algorithm that takes $O(D + \log n)$ rounds, which matches the lower bound from~\cite{Ghaffari2013}. They extend an information diffusion technique of Casteigts et al.~\cite{DBLP:journals/algorithmica/CasteigtsMRZ19}, and adapt our overlay network (\cref{M-sec:terminating}) to achieve termination.

\begin{figure}[tb]
  \centering
  \includegraphics[width=\columnwidth]{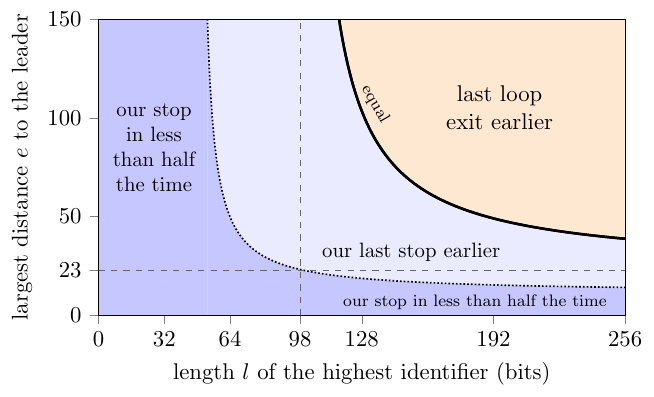}
  \caption{Rounds to termination of our algorithm (\cref{M-sec:quiesc-lead-elect}), $810\,(e+1)\,l + 470\,e + 550$, and through the last loop exit of the variant of~\cite{new} in Section~1.2, $9984\,(2l+8e+6)$, for $n \geq 2$ and $e \geq 1$. For the continuous extensions of these formulas, the counts agree on the solid curve and ours is half the other on the dotted curve. The dashed lines are $l=98$ and $e=23$.}
  \label{M-fig:comparison}
\end{figure}

\paragraph{Comparison of the numbers of rounds}
For the comparison we use the algorithm of~\cite{new} with the deletion rule of Casteigts et al.~\cite{DBLP:journals/algorithmica/CasteigtsMRZ19}. If several deletions are possible, the node deletes as many letters as possible.
With the parameters given in~\cite{new}, which were not optimized, each phase of their algorithm consists of $1664$ rounds for communication and $8320$ rounds for termination detection, i.e., of $9984$ rounds.
Let $l$ be the length of the highest identifier, and let $e \leq D$ be the largest distance of a node from the leader.
For $n \geq 2$, this variant takes $9984\,(2l+8e+6)$ rounds through the phase in which the last node leaves the election loop. A final relay follows.
Our algorithm needs $810\,(e+1)\,l + 470\,e + 550$ rounds (\cref{M-cor:exact-rounds}).
This is smaller whenever $l \leq 98$ or $e \leq 23$, see \cref{M-fig:comparison}, e.g., for all networks with $64$-bit identifiers; for identifiers of at most $48$ bits, our algorithm needs less than half as many rounds.
For example, for $l = 64$ and $e = 10$, our algorithm takes $575\,490$ rounds, compared with $2\,136\,576$ rounds for this variant.

\subsection{Work Building on the Preliminary Version}
\label{M-sec:building-on}
The preliminary version of this article~\cite{DBLP:conf/wdag/ForsterSW14} has been used in later work in three ways.
Czumaj and Davies~\cite{DBLP:conf/opodis/CzumajD15,CzumajD19jpdc} begin their algorithms for multi-broadcast with our leader election, since it needs no knowledge of the network and the leader knows by when the nodes at each distance have terminated. With simultaneous wake-up, all nodes can start the next algorithm in a common round (\cref{M-cor:exact-rounds}~(3)).
Dufoulon, Burman, and Beauquier~\cite{new} detect the termination of their algorithm with an adapted version of our overlay network, in which the beeps also indicate to which overlay network they belong.
Beauquier, Burman, Dufoulon, and Kutten~\cite{BeauquierBDK18} extend our balanced execution technique to nested phases, i.e., to algorithms with loops inside of loops, for maximal independent set and $(\Delta+1)$-coloring, see also~\cite{Dufoulon19thesis}.
The guarantees and the asymptotic run time of our algorithm are the same as those stated in the preliminary version, so that the corrections do not affect results that use only these guarantees.
For the balanced execution and for the overlay network, we recommend to use the versions given here.

\section{Preliminaries}
\label{M-sec:preliminaries}

\paragraph{Network Model}
\label{M-sec:network-model}
The network is modeled as a finite, nonempty, connected, simple undirected graph $G=(V,E)$ with node set $V$ and edge set $E$.
We denote by $D$ the diameter of $G$, and by $n$ the number of nodes in $V$.
All nodes $u \in V$ have a unique identifier (ID), denoted by $\id(u)$, from the range $\left\{1,2,\dots,O(n^\gamma)\right\}$, with $\gamma \geq 1$ being a constant~\cite[\S2]{DBLP:journals/tcs/Vaya14}.
We denote by $l(u)$ the \emph{length} of $u$'s identifier in bits, i.e., $l(u) = \lfloor \log_2(\id(u)) \rfloor + 1$.
The \emph{neighborhood} $\N(u)$ of $u$ is the set $\{u\} \cup \{v: (u,v) \in E\}$. %
In a similar fashion, the \emph{$d$-neighborhood} $\N(u,d)$ of a node $u$ contains all nodes with a distance of at most $d$ to $u$, e.g., $\N(u,1) = \N(u)$.

\paragraph{Beeping Model}
\label{M-sec:beeping-model}
We consider one of the most basic communication models, the synchronous beeping model:
All nodes start synchronized\footnote{In \cref{M-sec:wake-up-protocol} we also handle the case in which only a subset of the nodes wakes up.} in round 0, and communication between nodes proceeds in synchronous rounds, where messages are transmitted via the edges of the network.
In every round, each node may choose to either \emph{beep} or \emph{listen} to incoming messages.
If a node $v$ beeps, its neighbors can hear it, and $v$ receives no feedback.
Otherwise, if $v$ listens, then the message received by $v$ in a round is defined as follows:%
\begin{inparaenum}[(i)]
\item if no node in $\N(v)$ beeps, then $v$ receives a $0$ (\emph{silence}), and
\item if one or more nodes in $\N(v)$ beeps, then $v$ receives a $1$ (\emph{beep}). %
\end{inparaenum}

\paragraph{Uniform Algorithms}
\label{M-sec:uniform-algorithms}

We only consider uniform algorithms.
That is, unless mentioned otherwise, the input for a node $v$ consists of only $\id(v)$ (but not the value of $\gamma$).
Note that neither $n$, nor $D$, nor any upper bounds on those network parameters, can be inferred from the value $\id(v)$ (or $l(v)$) of a single node $v$.
Nodes also do not have any knowledge about the network topology, e.g., the IDs of their neighbors, or even their own degree.
We require the leader election algorithm to reach quiescence, i.e., from some round on, no node transmits a beep.

\section{Convincing Your Neighbors}
\label{M-sec:conv-your-neighb}
In this section, we give an algorithm called \Campaigning that can be compared to a political campaign at a word of mouth level.
All participants are convinced that either they themselves are good candidates, or that they know the name of a good candidate.
If you know a better candidate than all of your neighbors and their neighbors, you will try to convince your direct neighbors.
However, if they are aware that a better candidate is out there --- they will ignore your conversion attempts.
Some candidates might reach a good deal of local followers, but only a globally best candidate can guarantee to spread their sphere of influence all the time.

The algorithm \Campaigning can be seen as one iteration of this process, where nodes exchange information only with their local neighborhood.
The general idea is that after $D$ iterations are performed, \emph{``There can be only one!''}\footnote{Connor MacLeod, 1985. In \emph{Highlander}.}, and all nodes will be convinced of the same leader.
The candidates are positive integers and need not be distinct. For instance, all nodes may have the same candidate.

We have to reach a state where nodes can transmit information to their neighbors, without other nodes disturbing them, since beeps do not encode relevant further information.
Particular challenges arise from the facts that the algorithm has to be uniform, i.e., that $n$ is not known, and that we are confined to the restricted beeping model.
E.g., one cannot just ``beep the identifier'' and then proceed with another part of the algorithm, since any receiving node will hear all its neighbors -- and cannot distinguish if all sent a beep or just one.

The main idea is to first reach local consensus on the longest identifier, then to agree locally on the highest identifier, and finally, to let those with the locally highest identifier transmit their identifier to their neighbors.
To reach a state of local consensus, we turn some nodes into \mbox{buffer-nodes} that no longer participate.
Therefore, we divide our algorithm into three separate procedures \longestid, \highestid, and \transmitid.%

We first give an overview of the three procedures in Subsection \ref{M-subsec:overviewproc}, followed by a detailed mode of operations for \Campaigning in Subsection \ref{M-subsec:detailsalgo}.
\ifExtended
The full version also contains a pseudo-code description of our algorithm.
\else
A pseudo-code description of our algorithm is presented in \cref{M-fig:algo-campaign}.
\fi
We conclude by stating correctness and run time results in Subsection \ref{M-subsec:theoremsandstuff}, and sketch their proofs in Subsection \ref{M-subsec:proofs-3}.

\subsection{Overview of the Procedures}\label{M-subsec:overviewproc}
Every node $v$ gets as input an $\id$, referred to as \emph{campaigning-identifier}, that is stored in $v$'s variable $\id_{in}$.
Also, all nodes start in an \emph{active} \emph{role}, but can change to be \emph{passive} or \emph{inactive} during the algorithm.
Active nodes might convince their neighbors at the end and passive nodes might receive a new candidate, but it can be necessary to turn nodes inactive to let them act as local separators.

After the first procedure, \longestid, exactly those nodes $v$ with the \emph{longest} $\id_{in}$ in their 2-neighborhood are still active.
If a node $v$ is not active, but has an active neighbor $w$, then $v$ turns passive, since it is interested in the campaigning-identifier of $w$, unless $v$ hears the relayed beep of a longer campaigning-identifier and becomes a buffer node.
All other nodes turn inactive. %
Furthermore, to separate clusters of active nodes with campaigning-identifiers of different length, the procedure creates buffers of inactive nodes between them.
Thus, inside a cluster, all active campaigning-identifiers are of equal length, allowing each cluster to agree on a common starting time for the following procedure.

The second procedure \highestid mimics the first procedure, but now for the \emph{highest} instead of the \emph{longest} identifier.
If $v$ has the highest $\id_{in}$ in its 2-neighborhood, it is still active after \highestid. All active neighbors of a passive node have the same $\id_{in}$.
The buffer of inactive nodes is extended to separate active nodes with different campaigning-identifiers.
Hence, in the third procedure \transmitid, all still active nodes can convince their passive neighbors unhindered.

\begin{figure}[p]
  \vspace{-1.5em}
	\begin{scriptsize}
	\centering
	\begin{algo}

		\MyAlgo{\Campaigning{$\id_{in}$}}{
		 \Initialize $role \gets active$ and	$l_{out} \gets l_{in}$ and $\id_{out} \gets \id_{in}$ \;
		 \longestid \;
		 \highestid \;
		 \transmitid \;
                 \Return{$\id_{out}$}
		}
			\Proc{campaign\_longest\_id}{
				\For{phase $p \gets 1,2,\dots,l_{in}-1$}{
					\Beep in slot 0 and slot 1 \;
					\Listen in slot 2 \;
				}
				\Listen in slot 0 \;
				\lIf{a beep was heard in slot 0}{$role \gets passive$ and \Beep in slot 1} \lElse{\Listen in slot 1} %
				\lIf{a beep was heard in slot 1}{$role \gets inactive$ and \Terminate and \Return{$\id_{out}$}} %
				\lIf{$role = active$}{\Beep in slot 2} %
				\lElse{\Listen in slot 2}
				\lIf{a beep was heard in slot 2 and slot 0}{$role \gets inactive$ and \Terminate and \Return{$\id_{out}$}}%
				\If{ $role = passive$}
					{
						\Repeat{no beep is heard in either slot 0 or slot 1 of the same phase}
							{
								\Listen in slot 0 and $l_{out} \gets l_{out}+1$ \;
								\lIf{a beep was heard in slot 0}{\Beep in slot 1} \lElse{\Listen in slot 1} %
								\lIf{a beep was heard in slot 1}{$role \gets inactive$ and \Terminate and \Return{$\id_{out}$}} %
								\Listen in slot 2 \;
								\lIf{no beep was heard in any of slots 0, 1 and 2}{$role \gets inactive$ and \Terminate and \Return{$\id_{out}$}} %
							}
					}

			}

			\Proc{campaign\_highest\_id}{
				\For{phase $p \gets 1,2,\dots,l_{out}$}{
					\If{$role = passive$}
					{
						\Listen in slot 0 \;
						\lIf{a beep was heard in slot 0}{\Beep in slot 1} \lElse{\Listen in slot 1}
						\lIf{a beep was heard in slot 1}{$role \gets inactive$, \Terminate and \Return{$\id_{out}$}} %
						\Listen in slot 2 \;
						\lIf{no beep was heard in slot 2 and $p=l_{out}$}{$role \gets inactive$ and \Terminate and \Return{$\id_{out}$}} %
					}
					\If{$role = active$}
					{
						\lIf{at position $p$ of $\id_{in}$ is a 1}{\Beep in slot 0} \lElse{\Listen in slot 0}
						\lIf{at position $p$ of $\id_{in}$ is a 1}{\Beep in slot 1}
						\lElseIf{a beep was heard in slot 0}{$role \gets passive$ and \Beep in slot 1}
						\lElse{\Listen in slot 1}
						\lIf{a beep was heard in slot 1}{$role \gets inactive$, \Terminate and \Return{$\id_{out}$}} %
						\lIf{$p=l_{out}$ and $role = active$}{\Beep in slot 2}
						\lElse{\Listen in slot 2}
					}
				}
			}

			\Proc{campaign\_transmit\_id}{
			\lIf{$role = passive$}{$\id_{out} \gets $ a bitstring of $l_{out}$ 0s}
			\For{phase $p \gets 1,2,\dots,l_{out}$}{
				\lIf{$role = active$ and at position $p$ of $\id_{in}$ is a 1}{\Beep in slot 0}
				\lElse{\Listen in slot 0}
				\lIf{$role = passive$ and a beep was heard in slot 0}{position $p$ of $\id_{out} \gets 1$}
					\Listen in slot 1 and slot 2\;
			}
		}

	\end{algo}
	\end{scriptsize} %
	\caption{The Algorithm \texttt{Campaigning}.}
  \label{M-fig:algo-campaign}

\end{figure}

\subsection{Details of the Algorithm}\label{M-subsec:detailsalgo}
In this subsection, we describe the algorithm \Campaigning and each of its three procedures for a node $v\in V$.
We describe the algorithm from the perspective of a single node $v$.
The input campaigning-identifier for $v$ is stored in $\id_{in}$, and the length of $\id_{in}$ in bits is stored in the variable $l_{in}$.
Furthermore, $v$ initializes the variables $role \gets active$, $l_{out} \gets l_{in}$, and $\id_{out} \gets \id_{in}$.
Then, the node $v$ executes \longestid, \highestid, \transmitid, and the output of node $v$ is $\id_{out}$.
Should a node become inactive at any time, i.e., if $role = inactive$, then the algorithm immediately terminates and the value currently stored in $\id_{out}$ is returned as $v$'s output.

Each procedure consists of \emph{phases}, which are divided into three rounds each.
For ease of notation, we call the rounds in one phase \emph{slots}, i.e., slot 0, slot 1, and slot 2.
Conceptually, the first two slots 0 and 1 of each phase are used to transmit data, while slot 2 will exclusively be used for notification signals from active nodes.
Recall that $v$ \emph{hears} a beep only if some node $u \in \N(v)$, $u \not= v$ transmits a beep, i.e., $v$ does not hear beeps of itself.

\paragraph{\texttt{campaign\_longest\_id}}
The length of \longestid may vary;
at the end of the procedure, node $v$ stores the number of elapsed phases in $l_{out}$ if at the end of the procedure $v$ is active or passive.
Node $v$ starts by beeping in slots 0 and 1 for the first $l_{in}-1$ phases.
In phase $l_{in}$, $v$ listens in slot~0.
If it hears a beep, it turns passive and relays the beep in slot~1.
In this case it turns inactive if it hears a beep in slot~2 of this phase.
We now consider the situation that already in slot $0$ of phase $l_{in}$ there was no beep to relay for $v$.
In that case, if a (relayed) beep is received in slot $1$, then $v$ turns inactive.
Else $v$ beeps in slot 2 of that phase and finishes the procedure as active.
In each later phase, a passive $v$ increments $l_{out}$ and listens in slot~0. If it hears a beep, it relays it in slot~1, listens in slot~2 and continues to the next phase. Otherwise it listens in slot~1 and turns inactive if it hears a beep.
If it hears no beep in either slot, $v$ finishes the procedure as passive if it hears a beep in slot~2 and turns inactive otherwise.

\paragraph{\texttt{campaign\_highest\_id}}
This procedure consists of $l_{out}$ phases, and we denote the current phase of node $v$ by $p$.

If $v$ is passive at the beginning of phase $p$, then beeps heard in slot 0 are relayed in slot 1.
Should no beep be heard in slot 0, but a beep is heard in slot 1, $v$ turns inactive.
Also, if no beep is heard in slot 2 of phase $l_{out}(v)$, then $v$ turns inactive.

We denote by the positions $1, \dots, l_{in}$ the bits of $\id_{in}$, starting from the most significant bit.
If $v$ is active at the beginning of phase $p$, then $v$ beeps in slots 0 and 1 if position $p$ in $\id_{in}$ is a $1$ bit.
If its bit is $0$ and it hears a beep in slot~0, $v$ turns passive and relays it in slot~1.
If no beep is heard in slot 0, but a (relayed) beep is heard in slot 1, then $v$ turns inactive:
an active node with a higher campaigning-identifier is two hops away, and $v$ becomes a buffer node, exactly as a passive node does in this situation.
If the current phase is $l_{out}$ and $v$ is still active, then $v$ beeps in slot 2.

\paragraph{\texttt{campaign\_transmit\_id}}
Much like \highestid, this procedure consists of $l_{out}$ phases. %
An active node $v$ uses the $l_{out}$ phases to transmit the $l_{out}$ bits of $\id_{in}$,
whereas passive nodes store the $l_{out}$ received bits in $\id_{out}$.

\begin{figure*}[t]
  \centering
  \includegraphics{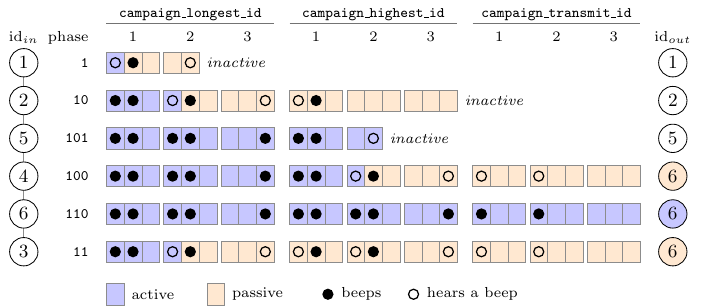}
  \caption{Example for \texttt{Campaigning}: a path of six nodes with campaigning-identifiers $1,2,5,4,6,3$, shown in decimal and in binary. Every phase consists of the slots $0$, $1$, and $2$. The color gives the role at the beginning of a slot. Slots after termination are left blank.}
  \label{M-fig:campaigning-example}
\end{figure*}

\Cref{M-fig:campaigning-example} shows an example, in which we refer to the nodes by their campaigning-identifiers.
Node $1$ relays the beep of node $2$ in phase $1$, and in phase $2$ it turns inactive because of the longer campaigning-identifier of node $5$, while nodes $2$ and $3$ turn passive.
In phase $2$ of \highestid, node $6$ beeps, node $4$ relays this beep and turns passive, and node $5$ turns inactive, since the highest campaigning-identifier in its 2-neighborhood is not its own.
Hence node $2$ is left without an active neighbor, and turns inactive in phase $3$.
In \transmitid, node $6$ convinces both of its neighbors.

\subsection{Convincing via \texttt{Campaigning}}\label{M-subsec:theoremsandstuff}
We can now state some important properties of the algorithm \texttt{Campaigning}, which will be used in the next sections to prove our main result.
\ifExtended
For formal proofs please refer to the full version of this article;
here we restrict ourselves to presenting the necessary key ideas.
\else
The ideas of the proofs are presented in Subsection~\ref{M-subsec:proofs-3}, and the complete proofs in the supplement.
\fi
We begin with the following correctness lemma, which essentially states that nodes may only adopt identifiers from their neighborhood, i.e., identifiers spread only locally and no new identifiers are created.

\setcounterref{lemma}{S-lemma:i-only-get-ids-from-1-hop}\addtocounter{lemma}{-1}
\begin{lemma}
  \label{M-lemma:i-only-get-ids-from-1-hop}
  Let $v$ be a node that just finished algorithm \Campaigning{$\id_{in}(v)$}.
  Then
	$\exists x \in \N(v,1)$ s.t. $\id_{out}(v) = \id_{in}(x)$.
\end{lemma}

The proof of Lemma~\ref{M-lemma:i-only-get-ids-from-1-hop} consists of a careful case distinction based on the node's $role$ in the \Campaigning algorithm.
In Theorem \ref{M-theorem:campaign-ueberzeugung}, we show that the influence of a potential leader will spread one hop per execution of \Campaigning.
This is crucial for the whole leader election process, since it will be extended later on to show that $D$ executions of the algorithm suffice to convince all nodes of the leader.

\setcounterref{theorem}{S-theorem:campaign-ueberzeugung}\addtocounter{theorem}{-1}
\begin{theorem}
  \label{M-theorem:campaign-ueberzeugung}
	Execute algorithm \Campaigning{$\id_{in}(v)$} for $\forall v \in V$.
	Let $v' \in V$ be a node with $\id_{in}(v') = \max_{w \in \N(v',3)}\id_{in}(w)$.
	Then for all nodes $u \in \N(v',1)$ holds: $\id_{out}(u) = \id_{in}(v')$. %

\end{theorem}

The above theorem is established by observing that a node $v$ with a locally highest campaigning-identifier (i.e., the highest $\id_{in}$ in $\N(v,3)$) remains active, its neighbors do not turn inactive, and thus the campaigning-identifier is propagated one hop.
Finally, we bound the run time at $v$ by nine times the largest campaigning-identifier length in $\N(v,1)$.

\setcounterref{theorem}{S-theorem:campaign-laufzeit}\addtocounter{theorem}{-1}
\begin{theorem}
  \label{M-theorem:campaign-laufzeit}
	Execute algorithm \Campaigning{$\id_{in}(v)$} for $\forall v \in V$. The run time for each node $v$ is $O(\max_{w \in \N(v,1)} l_{in}(w))$ rounds.

\end{theorem}

In our repeated use of \Campaigning, every campaigning-identifier is an original node ID by \cref{M-lemma:i-only-get-ids-from-1-hop}. Its length is thus $O(\log n)$. More generally, we obtain the following corollary.

\setcounterref{corollary}{S-corollary:campaign-laufzeit}\addtocounter{corollary}{-1}
\begin{corollary}
  \label{M-corollary:campaign-laufzeit}
  Let $\max_{v \in V}l_{in}(v) \in O(\log n)$.
  It holds that the run time of algorithm \Campaigning{$\id_{in}(v)$} is $O(\log n)$ rounds for $\forall v \in V$.
\end{corollary}

\subsection{Proof Ideas}
\label{M-subsec:proofs-3}
We sketch why the results of this section hold; the complete proofs are given in \cref{S-subsec:proofs-3} of the supplement.
First, neighbors that remain active or passive agree on the length and on the value of the campaigning-identifier.

\setcounterref{lemma}{S-lemma:gleichenummer}\addtocounter{lemma}{-1}
\begin{lemma}
  \label{M-lemma:gleichenummer}
  Let $a \neq b$ be two neighboring nodes, i.e., $a \in \N(b,1)$, that just finished the first procedure \longestid of \Campaigning.
  If neither $a$ nor $b$ is inactive, then $l_{out}(a)=l_{out}(b)$.
  Moreover, if $a$ is not inactive, then no neighbor of $a$ executes a phase of \longestid after phase $l_{out}(a)$.
\end{lemma}

\setcounterref{lemma}{S-lemma:gleichenummer1}\addtocounter{lemma}{-1}
\begin{lemma}
  \label{M-lemma:gleichenummer1}
	Let $a \neq b$ be two neighboring nodes, i.e., $a \in \N(b,1)$, that just finished \Campaigning.
        If neither $a$ nor $b$ is inactive, then $\id_{out}(a)=\id_{out}(b)$.
\end{lemma}

We distinguish between active and passive nodes.
An active node beeps in slot~2 of the last phase of \longestid and \highestid, so a passive node without an active neighbor turns inactive. If two neighbors followed active nodes with different campaigning-identifiers, then the beeps of the longer, respectively higher one would be relayed in slot~1 and turn one of the two neighbors inactive.
In particular, all active neighbors of a passive node hold the same campaigning-identifier (\cref{S-lemma:smaller required}), so that it is received correctly in \transmitid, and nodes that are not passive keep their campaigning-identifier (\cref{S-lemma:only-passive gets bigger}). This gives \cref{M-lemma:i-only-get-ids-from-1-hop}.
Moreover, no node outputs a smaller identifier than its input, and a passive node outputs a larger one (\cref{S-corr:not-smaller}).

\setcounterref{corollary}{S-corr:fuerdie1}\addtocounter{corollary}{-1}
\begin{corollary}\label{M-corr:fuerdie1}
	\label{M-corr:the-algo-spreads}
	Let $v$ be a node that just finished \Campaigning{$\id_{in}(v)$}.
	If $\id_{in}(v) = \max_{z \in \N(v,3)}\id_{in}(z)$, then $v$ is active and for all nodes $x \in \N(v,1)$ holds: $\id_{out}(x) = \id_{in}(v)$.
\end{corollary}

Such a node $v$ never hears a beep that exceeds its own campaigning-identifier, neither directly nor relayed, so it remains active. A neighbor $x$ of $v$ hears the final beep of $v$ in slot~2 if it listens there, and could only turn inactive because of a node within distance $2$ of $x$, i.e., within distance $3$ of $v$, that has a longer or higher campaigning-identifier than $v$. This gives \cref{M-theorem:campaign-ueberzeugung}.
\cref{M-theorem:campaign-laufzeit} holds since each of the three procedures takes at most $l_{out}(v)$ phases of three rounds:

\setcounterref{lemma}{S-cor:runtime-is-lout}\addtocounter{lemma}{-1}
\begin{lemma}
  \label{M-cor:runtime-is-lout}
  Let $v$ be a node that executes \Campaigning{$\id_{in}(v)$}, where every campaigning-identifier is the identifier of some node in $V$. Then
  \begin{tightenumerate}
  \item $l_{out}(v) \leq \max_{w \in \N(v,1)} l_{in}(w)$;
  \item the run time of \Campaigning at $v$ is at most $9 \cdot l_{out}(v)$ rounds, and hence at most $9 \cdot \max_{u \in V} l(u)$ rounds;
  \item if $\id_{in}(v) = \max_{u \in V} \id(u)$, then the run time of \Campaigning at $v$ is exactly $9 \cdot l_{in}(v) = 9 \cdot l_{out}(v)$ rounds.
  \end{tightenumerate}
\end{lemma}

\section{Convincing Your Network}
\label{M-sec:conv-your-netw}

We would like to apply the campaigning method presented in the previous section to propagate the highest ID further.
In other words, we need to execute \Campaigning multiple times in succession.
This task would be easy if there was some kind of global synchronization in order to guarantee that all nodes can start the next invocation of the campaigning algorithm at the same time.
However, since the node labels have different lengths, so does each campaign.
To overcome this obstacle, we design a generic approach to sequentially execute arbitrarily many algorithms in the beeping model.
The key ingredient in our approach is the following \emph{balanced counter} technique.

\subsection{Balanced Counters}
\label{M-sec:balanced-counting}

\SetKwFunction{Increment}{increment}
\SetKwFunction{Reset}{reset}
We present a method that enables the network to manage a balanced counter for every node $u$.
At every node $u$, our balanced counter technique stores an integer value denoted by $counter$.
To manipulate $counter$ the two methods \Increment and \Reset, which instruct the counter to increment its value by one or reset it to zero, respectively, are provided.
Our goal is to satisfy the following \emph{balancing property}:
For any two neighboring nodes $u,v$ \emph{participating}, i.e., in state \textsc{Count}, the $counter$ values of $u$ and $v$ shall differ by at most $1$.

To ensure the balancing property it suffices to transmit $counter$ modulo $3$. In three slots a participating node can detect whether a neighbor in \textsc{Count} or \textsc{Reset-Wait} is one behind. In this case it defers its increment.

\newcommand{\state}{\textsc}
We describe the balanced counter technique from the perspective of some node $u$ using a state machine.
Each node may be in one of the following states: \state{Count}, \state{Reset-Notify}, or \state{Reset-Wait}, and we denote $u$'s current state by $state$.
If $state = \state{Count}$, then $u$ is considered to be a \emph{participating} node, and either \Increment or \Reset may be invoked at $u$.
A node may issue a call before a phase, including immediately after a return, or remain idle. A pending call cannot be replaced and may block indefinitely. No new call is allowed in the other two states.
The only allowed state transitions for node~$u$~are%
\begin{tightenumerate}%
\item \state{Count} $\to$ \state{Reset-Notify} if no node $v \in \N(u)$ is in \state{Reset-Wait},
\item \state{Reset-Notify} $\to$ \state{Reset-Wait} if no node $v \in \N(u)$ is in \state{Count}, and
\item \state{Reset-Wait} $\to$ \state{Count} if no node $v \in \N(u)$ is in \state{Reset-Notify}.
\end{tightenumerate}
Communication of the balanced counter technique is subdivided into phases indexed by the positive integers.
Each individual phase consists of $6$ rounds;
to avoid confusion we use the term slot to refer to the individual rounds within a phase.
The role of the first three slots ($0,1,2$) is to transmit the counter residues, whereas the last three slots ($3,4,5$) are used to transmit the node's current state.
We now give a detailed description of the balanced counter technique;
\ifExtended
the full version also includes a pseudo-code description.
\else
for convenience,
we also include a pseudo-code description (\cref{M-fig:balanced-counter}).
\fi

\begin{figure}[t]
  \centering
  \SetKwProg{MyTechnique}{Technique:}{}{end}
  \begin{algo}
    \MyTechnique{Balanced-Counter {\normalfont from the perspective of node $u$}}{
      \Initialize $counter \gets 0$ and $state \gets \state{Count}$ \;
      \For{ever}{
        \If{$state = \state{Count}$}{
          \Beep in slot $counter \pmod 3$ \;
          \Beep in slot 3 \;
        }
        \ElseIf{$state = \state{Reset-Notify}$}{
          \Beep in slot 4 \;
        }
        \ElseIf{$state = \state{Reset-Wait}$}{
          \Beep in slot $counter \pmod 3$ \;
          \Beep in slot 5 \;
        }
        \Listen in all other slots \;
      }
      \Proc{\Increment}{
        \Wait for the first phase $p$ in which no beep is received in slot $counter-1 \pmod 3$ \;
        $counter \gets counter + 1$ at the end of phase $p$\;
      }
      \Proc{\Reset}{
        \Wait for the first phase $p$ in which no beep is received in slot $5$ \; %
        $state \gets \state{Reset-Notify}$ at the end of phase $p$ \;
        $counter \gets 0$ at the end of phase $p$ \;
        \Wait for the first phase $q > p$ in which no beep is received in slot $3$ \; %
        $state \gets \state{Reset-Wait}$ at the end of phase $q$\;
        \Wait for the first phase $r > q$ in which no beep is received in slot $4$ \; %
        $state \gets \state{Count}$ at the end of phase $r$ \;
      }
    }
  \end{algo}
  \caption{The balanced counter technique.}
  \label{M-fig:balanced-counter}
\end{figure}

Initially, the state of $u$ is \state{Count}, and $counter = 0$.
In each phase, the operation at node $u$ is as follows:
\begin{tightenumerate}%
\item If $state = \state{Count}$, then $u$ beeps in slot $counter \pmod 3$ and in slot $3$;
\item If $state = \state{Reset-Notify}$, then $u$ beeps in slot $4$; and
\item If $state = \state{Reset-Wait}$, then $u$ beeps in slot $counter \pmod 3$ and in slot $5$.
\end{tightenumerate}
Node $u$ listens in all slots in which it does not beep.

\paragraph{\texttt{Increment}}
\label{M-sec:increment-operation}
The purpose of this operation is to increment $counter$ by one without violating the balancing property.
When \Increment is invoked at node $u$, then $u$ waits for the first phase in which no beep is received in slot $counter - 1 \pmod 3$ (note that $u$ never transmits in slot $counter - 1 \pmod 3$).
Node $u$ increments $counter$ by $1$ at the end of that phase and returns from the \Increment operation.

\paragraph{\texttt{Reset}}
\label{M-sec:reset-operation}
The purpose of this operation is to reset node $u$'s value of $counter$ to zero in accord with neighboring nodes $v \in \N(u)$, while allowing nodes $v$ to proceed participating before invoking \Reset themselves.
Specifically, when \Reset is invoked at node $u$, then $u$ successively transitions %
\begin{inparaenum}[(1)]%
\item from \state{Count} to \state{Reset-Notify}, thereby setting $counter \gets 0$,
\item from \state{Reset-Notify} to \state{Reset-Wait}, and
\item from \state{Reset-Wait} back to \state{Count}.
\end{inparaenum}
In this process $u$ respects the aforementioned restrictions for state transitions, utilizing the transmissions in slots $3$ to $5$.
In each state, $u$ takes the next step at the end of the first phase with no beep in slot $5$, $3$, or $4$, respectively.

\ifExtended
An inductive argument can be used to establish the following lemma;
a formal proof is presented in the full version of this article.
\else
We establish the following lemma, whose proof is sketched in Subsection~\ref{M-subsec:proofs-4}.
We recall the balancing property, i.e., for any two neighboring nodes $u,v$ \emph{participating}, i.e., in state \state{Count}, the $counter$ values of $u$ and $v$ shall differ by at most $1$.

\fi
\setcounterref{lemma}{S-lemma:balanced-counter}\addtocounter{lemma}{-1}
\begin{lemma}
  \label{M-lemma:balanced-counter}
  The balanced counter technique satisfies the balancing property.
\end{lemma}

\subsection{Balanced Executions}
\label{M-sec:balanced-executions}

\newcommand{\B}{\ensuremath{\mathcal B}\xspace}
Consider two algorithms \A and \B that shall be simulated sequentially.
To achieve our goal, we intend to simulate the execution of \A and \B in the network.
In \A's simulation, the balanced counter is used as a round counter.
By the balancing property, as long as neighboring nodes are in state \state{Count}, their counters differ by at most one.
When the simulation of \A terminates at $u$, node $u$ increments its counter once more and then invokes \Reset.
Node $u$ then waits until its round counter returns to the \state{Count} state and thereupon starts the simulation of \B.

One needs to ensure that when round $r$ of \A (or \B) is simulated at node $u$, then, if $u$ listened in round $r-1$, it can determine whether a neighbor beeped in that round.
To that end, we extend each phase of the counter technique by three additional slots and reserve the first 6 slots ($0$--$5$) for the balanced counter technique.
Consider a phase $p$ and a node $u$ currently simulating algorithm \A, and denote by $r$ the $counter$ value for node $u$ at the beginning of phase $p$.
The three new slots ($6$--$8$) are used to transmit and receive the beeps emitted during the simulation as follows; \cref{M-fig:balanced-execution} summarizes the technique.

\begin{figure*}[t]
  \centering
  \includegraphics{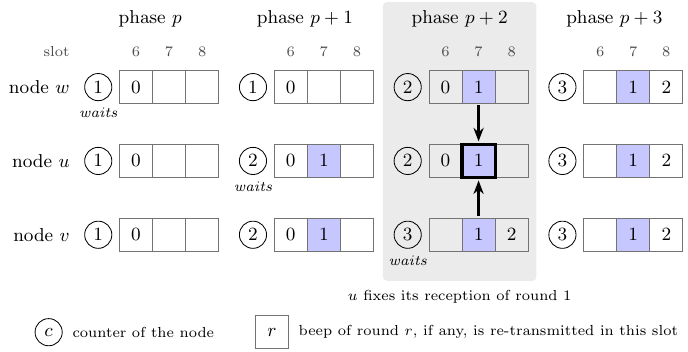}
  \caption{Balanced execution at the last three nodes $w,u,v$ of a six-node path. The first algorithm takes $2,1,1,1,1,1$ rounds along the path and the second takes four rounds at every node. In phase $p=8$, the preceding node has counter~$0$. A node waits if a neighbor is behind. Round~$1$ of the second algorithm is colored. The arrows show possible senders. Let round~$0$ be silent and let only $v$ beep in round~$1$, independently of earlier receptions. Node $u$ hears $v$ in phase $p+1$ while blocked and fixes its reception in phase $p+2$ (thick box). Re-transmitting just the last round would make $u$ record silence.}
  \label{M-fig:execution-example}
\end{figure*}

On incrementing its counter from $0$ to $1$, node $u$ determines its action in round~$0$ from its input. Now let $r\geq 1$.
At counter $r$, while an ordinary \Increment is pending, $u$ has determined its actions in rounds $0,\dots,r-1$ of \A.
In each such phase, node $u$ beeps in slot $(r' \bmod 3) + 6$ for each of the two rounds $r' \in \{r-1, r-2\}$, $r'\geq 0$ in which it beeped under \A, and, if it listened in round $r-1$ under \A, it listens in slot $((r-1) \bmod 3) + 6$.
If $u$ listened, its reception in round $r-1$ of \A is the result of this listening in the phase in which $u$ increments its counter from $r$ to $r+1$.
In that phase, no neighbor in \state{Count} has counter $r-1$ (by the definition of \Increment) or a counter larger than $r+1$ (by the balancing property).
Hence every neighbor that simulates \A has counter $r$ or $r+1$ and re-transmits a beep of round $r-1$, if any, in slot $((r-1) \bmod 3) + 6$, while no neighbor uses this slot for any other round.
If \A has not terminated, $u$ determines its action in round $r$ and invokes \Increment again.
Two rounds are re-transmitted since $u$ uses only what it receives in this phase: for a neighbor that is one counter value ahead, round $r-1$ can be the second to last simulated round (see \cref{M-fig:execution-example} for an example).

If \A terminates at $u$ after round $r-1$, node $u$ invokes \Increment once more.
While waiting for this increment, its counter is $r+1$, so only the beep of round $r-1$, if any, is re-transmitted. This also applies to the last algorithm of a finite sequence.
Only then does $u$ invoke \Reset. During this operation it remains silent in slots $6$--$8$. Each call takes effect at the end of a nine-slot phase.
However, the simulated execution of the next algorithm $\mathcal B$ (possibly using $u$'s output of \A as input) only starts once $u$ continues participating in the balanced counter, i.e., when $state = \state{Count}$.
\ifExtended

In the full paper we explain how to exploit the balanced counter property to obtain the following correctness lemma.
It essentially states that the balanced execution technique behaves as if global synchronization was used to start the algorithms one after the other.
\else
We establish the following lemma, the proof of which is sketched in Subsection~\ref{M-subsec:proofs-4}.
\fi

We assume that the algorithms are deterministic and that, on the specified inputs, each terminates at every node after at least one round. A node then keeps its final state and no longer beeps in that algorithm. We encode inputs and outputs as natural numbers.

\setcounterref{lemma}{S-cor:balanced-execution-intermediate-results}\addtocounter{lemma}{-1}
\begin{lemma}
  \label{M-cor:balanced-execution-intermediate-results}
  Let $A = (\A_1,\A_2,\dots)$ be a sequence of algorithms.
  Denote, for every $v \in V$, by $\hat o_1(v)$ the output produced at $v$ by $\A_1$ when executed on $G$.
  For $i > 1$ and for every $v \in V$, denote by $\hat o_i(v)$ the output produced at $v$ by $\A_i$ when executed on $G$, where the input to every $u \in V$ for $\A_i$ is specified as $\hat o_{i-1}(u)$.

  It holds that for every node $v$, and for every $i \in \Nat, i \geq 1$, the output $o_i(v)$ produced at $v$ by algorithm $\A_i$ when using the balanced execution technique for $A$ is $o_i(v) = \hat o_i(v)$.
\end{lemma}

\begin{figure}[tbh]
  \centering
  \SetKwProg{MyTechnique}{Technique:}{}{end}
  \begin{algo}
    \MyTechnique{Balanced-Execution {\normalfont of $A = (\A_1, \A_2, \dots)$ from the perspective of node $u$}}{
      run the balanced counter technique (\cref{M-fig:balanced-counter}) in slots $0$--$5$ of every phase \;
      before phase 1, set $i \gets 1$, start $\A_1$ with $u$'s input and request \Increment \;
      \For{every phase $p$ with an ordinary \Increment pending}{
        $r \gets counter$ \;
        \For{$r' \in \{r-2, r-1\}$, $r' \geq 0$}{
          \lIf{$u$ beeped in round $r'$ of $\A_i$}{\Beep in slot $(r' \bmod 3) + 6$}
        }
        \lIf{$r\geq 1$ and $u$ listened in round $r-1$ of $\A_i$}{\Listen in slot $((r-1) \bmod 3) + 6$}
        \If{this \Increment returns at the end of phase $p$}{
          \lIf{$r \geq 1$ and $u$ listened in round $r-1$}{use the result of listening in slot $((r-1) \bmod 3) + 6$ of phase $p$ as $u$'s reception in round $r-1$ of $\A_i$}
          \eIf{$r \geq 1$ and $\A_i$ terminated at $u$ after round $r-1$}{
            request one extra \Increment. Until it returns, re-transmit only the beep of round $r-1$, if any, in slot $((r-1)\bmod 3)+6$. Then invoke \Reset \;
            when \Reset returns, set $i \gets i+1$, start $\A_i$ with the output of $\A_{i-1}$ and request \Increment \;
          }{
            determine $u$'s action in round $r$ of $\A_i$ and request \Increment \;
          }
        }
      }
    }
  \end{algo}
  \caption{Balanced execution. Each request is for an ordinary increment unless marked extra. The first increment determines the action in round~$0$.}
  \label{M-fig:balanced-execution}
\end{figure}

\subsection{Leader Election through Campaigning}
\label{M-sec:lead-election}

\SetKwFunction{Restless}{Restless-LE}

We now have the tools available to design a non-quiescent leader election algorithm.
Utilizing the balanced execution technique, every node executes the \Campaigning algorithm sequentially, again and again.
For every node $u$, the input to the first invocation of \Campaigning is $\id(u)$, and the input to every following invocation of \Campaigning is the output of the previous one.
In the following we refer to this basic protocol as the \Restless (for leader election) algorithm.
It is immediate from the design of \Restless, that the network will never reach a quiescent state --- for instance, the balanced counter technique never ceases to transmit.
The following lemma states that \Restless obtains the desired result after at most $D$ invocations of \Campaigning. For $n = 1$, there is nothing to show.

\setcounterref{lemma}{S-lemma:seq-campaigning-correct}\addtocounter{lemma}{-1}
\begin{lemma}
  \label{M-lemma:seq-campaigning-correct}
  If $n \geq 2$ and network $G$ executes \Restless, then for every node $u \in V$, the output produced at $u$ by the $D$-th invocation of \Campaigning is $\max_{v\in V} \id(v)$.
\end{lemma}

Utilizing the balanced execution technique, \cref{M-lemma:seq-campaigning-correct} can be obtained by inductively applying \cref{M-lemma:i-only-get-ids-from-1-hop,M-theorem:campaign-ueberzeugung} for $D$ times.
Simulating $D$ invocations of \Campaigning takes $O(D \log n)$ rounds, as is stated in \cref{M-theorem:seq-campaigning-runtime}.
\ifExtended
The proofs to both \cref{M-lemma:seq-campaigning-correct,M-theorem:seq-campaigning-runtime} appear in the full version.
\else
Both proofs are sketched in Subsection~\ref{M-subsec:proofs-4}.
\fi

\setcounterref{theorem}{S-theorem:seq-campaigning-runtime}\addtocounter{theorem}{-1}
\begin{theorem}
  \label{M-theorem:seq-campaigning-runtime}
  If $n \geq 2$ and network $G$ executes \Restless, then for every node $u \in V$, the $D$-th invocation of \Campaigning terminates after $O(D \log n)$ rounds.
\end{theorem}

Note that the network never reaches quiescence since the balanced counter technique continues to beep even after the $D$-th invocation of \Campaigning has terminated.
The nodes are not given $D$, and \Restless itself provides no stopping rule.

\subsection{Proof Ideas}
\label{M-subsec:proofs-4}
The complete proofs are given in \cref{S-subsec:proofs-4} of the supplement. They are based on the \emph{position} of a node $u$ in phase $P$: if $u$ has moved from \state{Count} to \state{Reset-Notify} $\rho$ times before phase $P$, then $\mathit{pos}(u,P)$ is $3\rho$, $3\rho-2$ or $3\rho-1$ if $u$ is in state \state{Count}, \state{Reset-Notify} or \state{Reset-Wait}, respectively.
So the position runs through \state{Count} of $\A_1$, \state{Reset-Notify} and \state{Reset-Wait} after $\A_1$, \state{Count} of $\A_2$, and so on, and it never decreases.

\setcounterref{lemma}{S-lemma:d-positions}\addtocounter{lemma}{-1}
\begin{lemma}
  \label{M-lemma:d-positions}
  For all neighbors $u$ and $v$ and every phase $P$ of the balanced counter technique, $|\mathit{pos}(u,P) - \mathit{pos}(v,P)| \leq 1$.
\end{lemma}

This follows by induction on $P$: each state transition waits until no neighbor is in the state before the current one, i.e., until no neighbor is one position behind.
Hence neighbors in state \state{Count} simulate the same algorithm, and a node in state \state{Reset-Wait} only has neighbors with counter $0$ or $1$ (\cref{S-lemma:reset-wait}); as a node increments its counter only if no participating neighbor is behind, \cref{M-lemma:balanced-counter} follows.
For \cref{M-cor:balanced-execution-intermediate-results}, one shows by induction on the rounds that the reception that $u$ fixes for round $r-1$ is the one of the synchronous execution: every participating neighbor has counter $r$ or $r+1$ in this phase, and thus re-transmits its beep of round $r-1$, if any.
\cref{M-lemma:seq-campaigning-correct} then follows by applying \cref{M-lemma:i-only-get-ids-from-1-hop,M-theorem:campaign-ueberzeugung} to each invocation.

For the run time, let $z$ be the node with the highest identifier $m$, let $l(m)$ be its length, and let $B_i(v)$ be the phase at the end of which $v$ starts the $i$-th invocation.
We prove that every node starts invocation $i$ by the end of phase
\[ t_i = (i-1)\,(9\,l(m)+5), \]
and that $B_i(v) = t_i$ for all nodes $v$ that start this invocation with campaigning-identifier $m$.
Here, $9\,l(m)$ is the largest number of rounds of an invocation (\cref{M-cor:runtime-is-lout}), and five further phases are needed for the additional increments and the three state transitions.
The key step is that $x$ phases after phase $t_i$, every node that is still in state \state{Count} of invocation $i$ has a counter of at least $x$, or has completed its last increment; so delays do not add up along the network. This gives \cref{M-theorem:seq-campaigning-runtime}.

\section{Terminating \& Achieving Quiescence}
\label{M-sec:terminating}
\SetKwFunction{Quiescent}{Quiescent-LE}
\SetKwFunction{JoinMyParent}{join}
\SetKwFunction{JoinMyChildren}{beep\_depth}
\newcommand{\lastout}{\ensuremath{last\_out}\xspace}
\newcommand{\lastin}{\ensuremath{last\_in}\xspace}
\newcommand{\lastrole}{\ensuremath{last\_role}\xspace}

It seems that in the previous section we robbed Peter to pay Paul:
We obtained \Restless which finds a leader in time $O(D \log n)$, but now our algorithm does not achieve quiescence, nor does a node know when to terminate.
These two flaws could be considered a major drawback if one wishes to use the leader election algorithm as a foundation for another algorithm, since it is unclear when the latter can be started.
To overcome this obstacle we implement an overlay network protocol that executes concurrently to the \Campaigning invocations.
The overlay network we establish on top of the original communication graph resembles the layers of an onion with the elected leader at its core.
Utilizing the overlay network, we then describe how candidates detect whether the leader election process has terminated.
Causing all non-elected nodes to terminate is now achieved by sending a broadcast message.

In order to form the overlay network, each node $u$ keeps track of one additional variable $depth$ taking values from the set $\{0,1,2\}$, initially set to $0$.
We say that a path $\pi = (u_1,\dots,u_k)$, $(u_{i-1}, u_i) \in E$ for $2 \leq i \leq k$, is a \emph{downward overlay path} if for all $i \geq 2$ it holds that $depth(u_i) = depth(u_{i-1})+1 \pmod 3$.
Conversely, we say that $\pi$ is an \emph{upward overlay path} if $\pi$ reversed is a downward overlay path.
One can think of downward overlay paths as leading away from the network's core, whereas upward overlay paths lead towards it.
Note that initially, all overlay paths consist of only a single node.
The general idea is to relay beeps along upward and downward overlay paths.
Before extending the \Restless algorithm to utilize the overlay network, thus obtaining the quiescent terminating leader election algorithm \Quiescent in \cref{M-sec:quiesc-lead-elect}, we describe the operation of our overlay network technique in more detail.
A pseudo-code representation of the overlay network technique is given in \cref{M-fig:overlay-network}.

Every round $r$ of the leader election algorithm is replaced by a \emph{phase} consisting of $10$ slots, one single slot and three triplets of slots.
The single slot is reserved to execute the non-terminating leader election algorithm we obtained in \cref{M-sec:lead-election}.
For clarity, we refer to the first slot triplet as \emph{control} slots, to the second triplet as \emph{up channel} slots, and to the last triplet as \emph{down channel} slots.
The control slots, up channel slots, and down channel slots are numbered from $0$ to $2$ (e.g., up channel slot $2$ is the last slot in the second triplet of slots in a phase).
Control slots establish the overlay network. Up and down channel slots carry beeps to the preceding and following layers, respectively, with depths taken modulo~$3$.

More specifically, in every phase $p$, unless it beeps in the respective slot, node $u$ listens in the up channel slot $depth + 1 \pmod 3$ and in the down channel slot $depth - 1 \pmod 3$.
In phase $p+1$, $u$ relays each such beep in slot $depth$ of the corresponding channel. Reception uses the depth at the start of $p$, and relaying uses the depth at the start of $p+1$.
The overlay network further provides the two operations \JoinMyChildren and \JoinMyParent, which are implemented as follows.
When \JoinMyChildren is invoked by node $u$, then $u$ transmits a beep in control slot $depth$.
The corresponding \JoinMyParent operation causes $u$ to listen in the three control slots;
at the end of the phase, node $u$ then sets $depth \gets i+1 \pmod 3$, where $i$ denotes the index of the first control slot in which a beep was received, thereby joining the overlay network of one of its neighbors that invoked \JoinMyChildren (if no beep was received, $depth$ is not changed).

\begin{figure}[tbh]
  \centering
  \SetKwProg{MyTechnique}{Technique:}{}{end}
  \begin{algo}
    \MyTechnique{Overlay Network {\normalfont from the perspective of node $u$}}{
      \Initialize $depth \gets 0$, $up \gets down \gets \mathit{false}$ \;
      \For{every phase $p$}{
        \Listen in all control slots in which $u$ does not beep \;
        \lIf{$up$}{\Beep in up channel slot $depth$}
        \lIf{$down$}{\Beep in down channel slot $depth$}
        $up \gets$ beep heard in up channel slot $(depth+1)\bmod 3$ \;
        $down \gets$ beep heard in down channel slot $(depth-1)\bmod 3$ \;
      }
      \Proc{$\JoinMyParent$}{
        \If{a control beep was received}{
          $i \gets$ the index of the first such slot \; at phase end set $depth \gets (i+1)\bmod 3$ \; }
      }
      \Proc{$\JoinMyChildren$}{
        \Beep in control slot $depth$ \;
      }
    }
  \end{algo}
  \caption{The overlay network technique. Sends take precedence over listening. The flags record receptions using the depth at phase entry. Without a control beep the depth is unchanged.}
  \label{M-fig:overlay-network}
\end{figure}

\subsection{Quiescent Leader Election}
\label{M-sec:quiesc-lead-elect}

In this section, we describe the \Quiescent algorithm that utilizes the overlay network technique in conjunction with the \Restless algorithm.
Formation of the overlay network is tightly coupled with \Restless and the invocations of \Campaigning therein.
After adopting a new ID, a node joins the overlay network of a neighbor that transmitted this ID, according to rule (R1) below. Nodes that do not display the active role send a warning in the up channel.

In particular, when an invocation of \Campaigning terminates at node $u$, let $\sigma$ denote the state of $u$ at the end of this invocation.
Denote further by \lastrole, \lastin, and \lastout the values of the corresponding variables $role$, $\id_\text{in}$ and $\id_\text{out}$ in $\sigma$; we say that $u$ \emph{displays} these values.
They are updated when an invocation terminates, with one exception (rule (D) below).
Before the first invocation terminates at $u$, we set $\lastrole = \bot$ and $\lastin = \lastout = \id(u)$.
Node $u$ is called a \emph{candidate} if $\lastout = \id(u)$, i.e., if $u$ has not adopted the identifier of another node so far.
By \cref{M-lemma:i-only-get-ids-from-1-hop}, every campaigning-identifier is the identifier of some node.
We call the node $c$ with $\id(c) = \lastout$ the \emph{leader of $u$}.
The idea is now to utilize the overlay network so that nodes may join the overlay network of their corresponding leader.
After \lastout changes, i.e., after a passive finish, the node sets $depth$ according to rule (R1) below.

In \Quiescent, the operation of node $u$ is as follows (for convenience a pseudo-code description appears in \cref{M-fig:overlay-usage}).
If $\lastrole = active$, then $u$ invokes \JoinMyChildren, thus allowing nodes $v \in \N(u)$ to set their depth.
If $\lastrole = passive$, node $u$ invokes \JoinMyParent while in \state{Reset-Wait} to set its depth.
In any case, if $\lastrole \not= active$, then node $u$ beeps in all three up channel slots in contrast to the normal up channel operation.
An active candidate is \emph{silent} in a phase if it receives no beep in its up channel slot in that phase. After $18$ consecutive silent phases, it initiates the termination signal. Each node terminates after sending or relaying this signal and returns \lastout. The node $u$ that returns its own identifier $\id(u)$ is the leader.

In addition, the following three rules determine when a node takes up its place in the overlay network of its leader.
The preliminary version of this article~\cite{DBLP:conf/wdag/ForsterSW14} did not contain them.

\smallskip
\noindent(R1) \emph{Reset-Wait join}: a node with $\lastrole = passive$ invokes \JoinMyParent only in phases in which its balanced counter is in state \state{Reset-Wait}.

\noindent(M1) \emph{Overlapping streams}: in the first phase in which $\lastrole = active$ after a phase in which $\lastrole \not= active$, a node beeps in up channel slot $depth$, whether or not it received a beep in the previous phase.

\noindent(D) \emph{Late activation}: if an invocation of \Campaigning terminates at $u$ in the active role while $\lastrole(u) \not= active$, then $u$ postpones the update of $\lastrole$, $\lastin$ and $\lastout$ to the first phase in which its balanced counter is in state \state{Reset-Wait}. All other updates are made at once.
\smallskip

\begin{figure*}[t]
  \centering
  \includegraphics{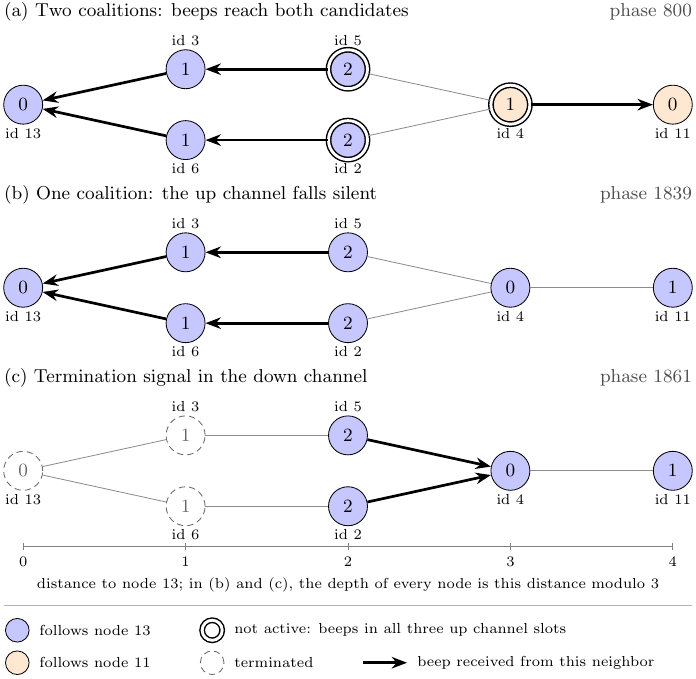}
  \caption{Three phases of \texttt{Quiescent-LE}. The number inside a node is its $depth$ at phase entry. The nodes display their roles and $\lastout$ after the first slot. Arrows mark transmissions in the receiver's designated up or down slot.
  (a)~The nodes that are not active cause beeps that are relayed towards the candidates $13$ and $11$, so neither of them terminates.
  (b)~All nodes are active and follow node $13$. The last beeps travel towards it, and the up channel is already silent behind them.
  (c)~After $18$ silent phases, node $13$ has sent the termination signal, which moves away from it by one hop per phase. The beeps from $5$ and $2$ give node $4$ a single reception.}
  \label{M-fig:overlay-example}
\end{figure*}

\noindent A node whose displayed role is not active beeps in all three up channel slots. This includes the initial display and any postponed activation. Thus every adjacent active node hears a beep regardless of its depth.
When the sender turns active, it has no up beep to relay, since it could not listen on that channel in the preceding phase. Rule (M1) closes this gap.
Rules (R1) and (D) use that a node whose balanced counter is in state \state{Reset-Wait} knows that all its neighbors have terminated the same invocation (\cref{S-lemma:d-waiting}).
An active node keeps its campaigning-identifier (\cref{S-lemma:only-passive gets bigger}). Hence (D) may delay a change of $\lastrole$ and $\lastin$, but $\lastout$ is unchanged.
Thus a single bit suffices to mark a pending update to $(active,\lastout,\lastout)$, although \cref{M-fig:overlay-usage} stores $\sigma$ for clarity. Rule (M1) also needs one bit.
\cref{M-fig:overlay-example} shows three phases of an execution of \Quiescent, and \ref{M-app:example} follows a complete execution on another network.

\begin{figure}[t]
  \centering
  \footnotesize
  \begin{algo}
    \MyAlgo{\Quiescent, from the perspective of node $u$}{
      \Initialize the overlay network technique \;
      \Initialize $\lastrole \gets \bot$, $\lastin \gets \id(u)$, $\lastout \gets \id(u)$, $silent \gets 0$, $\mathit{pending} \gets \bot$, $\mathit{wasactive} \gets \mathit{false}$ \;
      \For{every phase $p$ of the overlay network technique}{
        \Comment{In the first slot:}
        execute one round of the non-quiescent leader election algorithm \Restless from \cref{M-sec:lead-election}\;
        \Comment{In the remaining slots:}
        \If{an invocation of \Campaigning executed by $u$ has just terminated}{
          $\sigma \gets$ the state of $u$ at the end of that invocation \;
          \eIf{$role^\sigma = active$ and $\lastrole \not= active$}{
            $\mathit{pending} \gets \sigma$ \Comment*[r]{rule (D)}
          }{
            $\lastrole \gets role^\sigma$, $\lastin \gets \id_\text{in}^\sigma$, $\lastout \gets \id_\text{out}^\sigma$, $\mathit{pending} \gets \bot$ \;
          }
        }
        \If{$\mathit{pending} \not= \bot$ and the balanced counter of $u$ is in state \state{Reset-Wait}}{
          $\lastrole \gets role^{\mathit{pending}}$, $\lastin \gets \id_\text{in}^{\mathit{pending}}$, $\lastout \gets \id_\text{out}^{\mathit{pending}}$, $\mathit{pending} \gets \bot$ \Comment*[r]{rule (D)}
        }
        \If{$\lastrole = active$}{
          $\JoinMyChildren$ \;
        }\ElseIf{$\lastrole = passive$ and the balanced counter of $u$ is in state \state{Reset-Wait}}{
          $\JoinMyParent$ \Comment*[r]{rule (R1)}
        }
        \If{$\lastrole \not= active$}{
          \Beep in up channel slots 0, 1, and 2 \;
        }\ElseIf{$\mathit{wasactive} = \mathit{false}$}{
          \Beep in up channel slot $depth$ \Comment*[r]{rule (M1)}
        }
        at the end of the phase: $\mathit{wasactive} \gets (\lastrole = active)$ \;
        \eIf{$u$ is a candidate and $\lastrole = active$}{
          \lIf{$up$}{$silent \gets 0$}
          \lElse{$silent \gets silent + 1$}
          \If{$silent = 18$}{
            \Beep in down channel slot $depth$ in phase $p+1$ \;
            \Terminate after phase $p+1$ and \Return{$\lastout$} \;
          }
        }{
          $silent \gets 0$ \;
          \If{$down$}{
            \Terminate after phase $p+1$ and \Return{$\lastout$} \;
          }
        }
      }
    }
  \end{algo}
  \caption{Leader election using the overlay network. The flags $up$ and $down$ are the receptions recorded in this phase (\cref{M-fig:overlay-network}). The counter state is taken before the transition at phase end. In \state{Reset-Wait} a node first applies any postponed update and then uses the updated $\lastrole$.}
  \label{M-fig:overlay-usage}
\end{figure}

\subsection{Analysis of \texttt{Quiescent-LE}}
\label{M-sec:analysis-quiescent}
We present the main steps of the analysis; the complete proofs are given in \cref{S-sec:analysis-quiescent} of the supplement.
A node $u$ is \emph{active} in phase $p$ if it displays $\lastrole = active$ in this phase. For a node $c$, the \emph{coalition} of $c$ in phase $p$ consists of the \emph{followers} of $c$, i.e., of all nodes $v$ with $\lastout = \id(c)$ in phase $p$.
Every node is a member of exactly one coalition, and in the continued execution there is only the grand coalition $V$ of the node $z$ with the highest identifier once all nodes have finished $D$ invocations of \Campaigning (\cref{M-lemma:seq-campaigning-correct} and \cref{S-lemma:d-display}).
We denote by $d(z,v)$ the hop distance between $z$ and $v$, and by $e = \max_{v} d(z,v)$ the largest distance from $z$.
We first consider the \emph{continued execution}, in which the nodes run \Restless and the overlay network forever and ignore the termination signal. It coincides with the actual execution until some candidate initiates the termination signal.

\paragraph{No false leader}
By \cref{S-lemma:d-waiting}, a node in state \state{Reset-Wait} knows that all its neighbors have finished the same invocation. With rules (R1) and (D), this implies the following two properties.
First, two adjacent active nodes always belong to the same coalition:

\setcounterref{lemma}{S-lemma:d-ab}\addtocounter{lemma}{-1}
\begin{lemma}
  \label{M-lemma:d-ab}
  In every phase $t$ of the continued execution, two adjacent active nodes belong to the same coalition, i.e., they display the same $\lastout$.
\end{lemma}

Second, when $x$ adopts the identifier of $c$, consider its last \state{Reset-Wait} phase before the next invocation. Its depth is set from a neighbor of minimum depth among the active followers of $c$ that it hears. This neighbor is $c$ or adopted $\id(c)$ earlier. Following these choices gives a \emph{depth-parent path} $c=w_0,\dots,w_\lambda=x$. The choices refer to the respective joining phases. For $1\le j\le\lambda$, while $w_j$ displays an active or inactive finish with output $\id(c)$, its depth is congruent to $j$ modulo~$3$ (\cref{S-lemma:d-join,S-lemma:d-depth-parent}).
Together, these properties show that a candidate cannot be silent too early:

\setcounterref{lemma}{S-lemma:d-never-silent}\addtocounter{lemma}{-1}
\begin{lemma}
  \label{M-lemma:d-never-silent}
  Let $c$ be a candidate that is active in a phase $T$ of the continued execution, and assume that some node is not an active follower of $c$ in any phase $\tau \leq T$. Then $c$ receives a beep in its up channel slot in phase $T$. In particular, this holds for every active candidate $c \not= z$.
\end{lemma}

\begin{proof}[Proof sketch]
As $G$ is connected, there is an edge between a node $w$ that has been an active follower of $c$ (or $w = c$) and a node $v$ that has not.
Consider the path $c = v_0, \dots, v_L = v$ that consists of the depth-parent path of $w$ and of $v$, and follow it from $c$ while going back in time by one phase per hop.
Let $1\leq i\leq\min\{T,L\}$ be least such that $v_i$ is not active in phase $T-i$ or $T-i+1$. If $T\leq L$, such an $i$ exists since no node is active in phase~$0$. For $L<T$, the absence of such an $i$ would make all nodes along the path active followers of $c$ in the respective phases (\cref{M-lemma:d-ab} and \cref{S-lemma:d-stable}), contrary to the choice of $v$.
Then $v_i$ beeps in up channel slot $i\bmod 3$ in phase $T-i+1$. If it is not active, it beeps in all three slots. Otherwise it has just turned active. By \cref{M-lemma:d-ab}, it displays the same $\id(c)$ as its active predecessor. Hence $v_i\ne v$ and its depth is $i\bmod 3$. Thus it beeps by (M1).
For each $1\le j<i$, $v_j$ is active with depth $j\bmod 3$ in phases $T-j$ and $T-j+1$. It listens in slot $(j+1)\bmod 3$ in the former and forwards in slot $j\bmod 3$ in the latter. Hence $c$ hears a beep in slot~$1$ in phase~$T$.
\end{proof}

\paragraph{The leader}
The identifier of $z$ spreads by exactly one hop per invocation of \Campaigning.

\setcounterref{lemma}{S-lemma:z-wave}\addtocounter{lemma}{-1}
\begin{lemma}
  \label{M-lemma:z-wave}
  Let $j \geq 1$. A node $v$ starts the $j$-th invocation of \Campaigning with campaigning-identifier $\id(z)$ if and only if $d(z,v) \leq j-1$.
  Every such node finishes the $j$-th invocation in the active role, and every node $v$ with $d(z,v) = j$ finishes it in the passive role with $\id_{out}(v) = \id(z)$.
\end{lemma}

Moreover, the nodes that start invocation $i$ with $\id(z)$ run in lockstep. They start it at the end of the same balanced phase $t_i$ (see \cref{M-subsec:proofs-4}).
So in invocation $e+1$, all nodes finish in the active role with $\id(z)$. Until all display this, $z$ receives a beep in every phase in which it is active (\cref{S-lemma:d-z-never-silent}). In the first phase in which all display it, nodes at distance $e$ beep by (M1). Every node $v$ now has $depth(v) \equiv d(z,v) \pmod 3$. From the next phase on, only relays remain in the up channel.
Then $z$ initiates the termination signal after $18$ silent phases.

Once nodes have terminated, they no longer beep, also not in the slots of \Restless. The following lemma shows that the remaining nodes keep their output and depth.

\setcounterref{lemma}{S-lemma:after-initiation}\addtocounter{lemma}{-1}
\begin{lemma}
  \label{M-lemma:after-initiation}
  Let $e = \max_{v} d(z,v)$. Let $\phi$ be a phase of \Quiescent such that no node has terminated before phase $\phi$, and such that in phase $\phi$ every node $v$ is active with $\lastout(v,\phi) = \id(z)$ and $depth_\phi(v) \equiv d(z,v) \pmod 3$. Then the following holds in the actual execution.
  \begin{tightenumerate}
  \item In every phase $\tau \geq \phi$, every node $v$ that has not terminated before phase $\tau$ is active with $\lastout(v,\tau) = \id(z)$ and $depth_\tau(v) \equiv d(z,v) \pmod 3$. In particular, only $z$ can be a candidate.
  \item If $p \geq \phi$ is the first phase of the execution in which some candidate initiates the termination signal, then every node $v$ terminates after a phase $q \leq p + d(z,v) + 1$ and returns $\id(z) = \max_{u \in V} \id(u)$, and from phase $p + e + 2$ on no node beeps.
  \end{tightenumerate}
\end{lemma}

With input $\id(z)$ at all nodes, all take the same action in each simulated round. When a listener fixes its reception on incrementing, any neighbor still sending in the corresponding data slot has also executed the preceding counter slots. Its beep would thus belong to the same simulated round, in which all listen. Missing transmissions cannot change this reception.

\setcounterref{theorem}{S-theorem:terminate}\addtocounter{theorem}{-1}
\begin{theorem}
  \label{M-theorem:terminate}
  The uniform algorithm \Quiescent terminates at every node, for $n \geq 2$ after $O(D \log n)$ rounds.
  Every node returns the same output $\max_{v \in V} \id(v)$.
\end{theorem}

\begin{proof}
For $n = 1$, the only node receives no beep and terminates. Let $n \geq 2$.
By \cref{M-lemma:d-never-silent}, no active candidate other than $z$ is ever silent, so only $z$ can initiate the termination signal, and it does so only when all nodes are active followers of $z$ with matching depths (\cref{S-lemma:d-z,S-lemma:d-z-never-silent}).
Hence \cref{M-lemma:after-initiation} applies, and every node terminates and returns $\id(z)$.
As in the proof of \cref{M-theorem:seq-campaigning-runtime}, all nodes have finished invocation $e+1 \leq D+1$ after $O(D \log n)$ rounds, and $z$ initiates the signal at most $e + 18$ phases after all of them display it. The signal needs at most $e+1$ further phases of constant length.
\end{proof}

\paragraph{Exact round numbers}
The proofs also give the number of rounds without asymptotic notation.

\setcounterref{corollary}{S-cor:exact-rounds}\addtocounter{corollary}{-1}
\begin{corollary}
  \label{M-cor:exact-rounds}
  Let $n \geq 2$.
  \begin{tightenumerate}
  \item In \Restless, the $D$-th invocation of \Campaigning has terminated at every node after at most $9\,(D\,(9\,l(m)+5) - 4) = 81\,D\,l(m) + 45\,D - 36$ rounds, and at $z$ it terminates after exactly this number of rounds.
  \item In \Quiescent, every node $v$ terminates after exactly $9\,(e+1)(9\,l(m)+5) + e + d(z,v) + 10$ phases of $10$ rounds each. Hence, the last node terminates after exactly
  $810\,(e+1)\,l(m) + 470\,e + 550$ rounds, i.e., after at most $810\,(D+1)\,l(m) + 470\,D + 550$ rounds.
  \item In \Quiescent, every node $v$ can compute $d(z,v)$ and $e$ when it terminates, if it counts its rounds and invocations. So all nodes know a common round by which every node has terminated, and the diameter up to a factor of $2$, as $e \leq D \leq 2e$.
  \item The run time of \Quiescent is $\Theta(D \log n)$ rounds in every network; the last node does not terminate before $405\,D \log_2 n$ rounds.
  \end{tightenumerate}
\end{corollary}

For~(2), the first phase in which all nodes are active followers of $z$ is $9\,(e+1)(9\,l(m)+5) - 8$. The last up channel beep heard by $z$ arrives $e-1$ phases later. Then $z$ waits for $18$ silent phases, and the signal moves by one hop per phase.
For~(3), $v$ knows $l(m)$ from its output. It records the index of the last invocation that changed its output, initially~$0$. This is $d(z,v)$ (\cref{M-lemma:z-wave}), so $v$ can solve the formula in~(2) for $e$.
The threshold of $18$ silent phases is not optimized; for $n \geq 2$, a single silent phase suffices, see the supplement.

\section{Synchronized Wake-Up Protocol}
\label{M-sec:wake-up-protocol}

Note that one may also study a variant of the beeping model (see, e.g., \cite{Ghaffari2014}) in which only a nonempty subset $S \subseteq V$ of the nodes wakes up in round $0$. %
Nodes in $V \setminus S$ are initially \emph{asleep}, and can only be woken up by beeps from their neighbors.
We now extend our algorithm to include a wake-up protocol.

Each original slot of \Quiescent is replaced by two slots. The node records its reception in the first slot and completes the update at the end of the second, silent slot.
Additionally, the phase is preceded by another two slots, referred to as wake-up slots.
Consider an asleep node $u$.
As soon as $u$ receives a beep, it enters an intermediate \emph{snooze} state, and if $u$ receives a beep in the next round as well, then it turns \emph{awake}.
Otherwise, $u$ falls asleep again, i.e., $u$ turns awake after receiving beeps in two consecutive rounds.
A node awakened by a pair of beeps starts \Quiescent in the first original slot immediately after the pair, in step with its awake neighbors.
If a neighbor already has counter $1$, the beep of $u$ at counter $0$ prevents that neighbor from incrementing until $u$ catches up.
Lastly, a node $u$ that is awake and has not terminated beeps in both wake-up slots whenever $u$ starts a phase of \Quiescent that coincides with the beginning of a balanced execution phase, and remains silent in the wake-up slots otherwise.

\setcounterref{corollary}{S-cor:wake-up}\addtocounter{corollary}{-1}
\begin{corollary}
  \label{M-cor:wake-up}
  Let $n \geq 2$, let $W = \max_{v \in V} \min_{s \in S} d(s,v)$ be the largest distance of a node to a node that wakes up in round~$0$, and let $W' = \max\{0, W-1\}$.
  With the wake-up protocol, \Quiescent is correct, i.e., every node returns $\max_{v \in V} \id(v)$ and no node beeps after the last node has terminated. Every node $v$ terminates after at most $9\,(W' + (e+1)(9\,l(m)+5)) + e + d(z,v) + 10$ phases of $22$ rounds each, counted from round~$0$. Hence, the last node terminates after at most
  \[ 1782\,(e+1)\,l(m) + 1034\,e + 198\,W' + 1210 \]
  rounds. If $W \leq 1$, both bounds hold with equality.
\end{corollary}

The proof is given in \cref{S-supp:wakeup} of the supplement. An asleep node acts like a node in state \state{Count} with $counter = 0$ that sends no beeps, and its neighbors can make at most one increment before it wakes up, so that the balancing property is preserved. By \cref{M-lemma:d-never-silent}, no active candidate is silent while some node is asleep.

\section{Conclusion}
\label{M-sec:conclusion}

We described a deterministic uniform leader election algorithm in the beeping model that achieves quiescence after $O(D \log n)$ rounds.
There are three main ingredients to our algorithm:

\begin{tightenumerate}
\item \label{M-it:camp} A \Campaigning algorithm that propagates the locally highest identifier one hop per invocation.
\item \label{M-it:seq} A technique to sequentially execute arbitrarily many algorithms in the beeping model, based on a simple balanced counter approach.
\item \label{M-it:onion} An overlay network, based on the onion layer principle.
\end{tightenumerate}

Our algorithm is obtained by using the sequential execution technique (\ref{M-it:seq}.) to execute the \Campaigning method (\ref{M-it:camp}.) multiple times, one after the other, which yields the non-quiescent uniform algorithm \Restless.
Since the diameter $D$ is unknown, the onion layer overlay network (\ref{M-it:onion}.) is used to inform the eventual leader of its election, in turn allowing it to issue a termination signal to all nodes (see \cref{M-sec:overview} for a more detailed intuition).
Lastly, we explain how the algorithm can be extended to handle the wake-up situation described in \cite{Ghaffari2014}.

\section*{Funding}
This research did not receive any specific grant from funding agencies in the public, commercial, or not-for-profit sectors.

\section*{Acknowledgements}
We would like to thank the anonymous reviewers of the 28th International Symposium on Distributed Computing (DISC’14) for their
helpful comments on our preliminary extended abstract~\cite{DBLP:conf/wdag/ForsterSW14}.
We would also like to thank the anonymous reviewers of an earlier version submitted to JPDC for their detailed comments, which helped to improve various parts of the article.

\vspace{0.4cm}

\appendix
\section{A Complete Execution}
\label{M-app:example}
\setcounter{figure}{0}
\renewcommand{\theHfigure}{appendix.\arabic{figure}}

\begin{figure}[htb]
  \centering
  \includegraphics[width=\columnwidth]{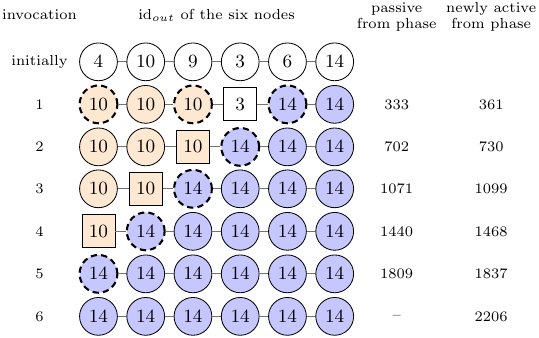}
  \caption{An execution of \texttt{Quiescent-LE} on a path. Each numbered row shows the campaigning-identifiers of the nodes after an invocation of \texttt{Campaigning}, and their roles in it: active (solid circle), passive (dashed circle), or inactive (square). The right columns show the phases from which on the nodes that finish the invocation in the passive role display it, and those that newly finish it in the active role display that role.}
  \label{M-fig:run}
\end{figure}

We follow \Quiescent on a path of six nodes with the identifiers $4$, $10$, $9$, $3$, $6$, $14$, from the first phase until all nodes have terminated, and refer to the nodes by their identifiers.
Here, $z$ is the node $14$, with $l(m) = 4$ and $e = D = 5$.
\Cref{M-fig:run} shows the first six invocations of \Campaigning.
Successive invocations start $9\,l(m)+5 = 41$ balanced phases apart in this example, i.e., $9 \cdot 41 = 369$ phases of \Quiescent.

\paragraph{Two coalitions}
In the first invocation, the nodes $10$ and $14$ have the highest identifier in their 3-neighborhoods and convince their neighbors (\cref{M-theorem:campaign-ueberzeugung}); node $3$ turns inactive.
Both nodes first become active candidates in phase $361$.
Node $10$ wins all of its neighborhood, but no further node, as node $3$ joins the coalition of node $14$ in the second invocation.

\paragraph{The coalition of node $10$ shrinks}
In each of the first five invocations, $\id(z) = 14$ advances by one hop (\cref{M-lemma:z-wave}), and the next node on the path, if there is one, turns inactive.
Node $10$ is an active candidate in the phases $361$ to $899$, and it receives a beep in its up channel slot in each of them (\cref{M-lemma:d-never-silent}), so it does not terminate.
In phase $900$, it displays the inactive role of the third invocation, and in phase $1440$ it adopts the identifier $14$ and is no longer a candidate.

\paragraph{Termination}
The last node, node $4$, adopts the identifier $14$ in the fifth invocation, and from phase $2206$ on all nodes are active followers of node $14$.
Node $14$ hears its last up channel beep in phase $2210$ and relays it in phase $2211$. After $18$ silent phases, it initiates the termination signal in phase $2228$, and a node at distance $d$ from it terminates after phase $2229+d$ (\cref{M-cor:exact-rounds}~(2)).
So the last node terminates after $2234$ phases, i.e., $22\,340$ rounds, as stated in \cref{M-cor:exact-rounds}.
The phases given in this section are verified in the formalization.

\bibliographystyle{clickable-doi-or-url}
\bibliography{bleader}

@inproceedings{DBLP:conf/podc/HaeuplerW16,
  doi = {10.1145/2933057.2933121},
  author    = {Bernhard Haeupler and
               David Wajc},
  title     = {A Faster Distributed Radio Broadcast Primitive: Extended Abstract},
  booktitle = {{PODC}},
  pages     = {361--370},
  publisher = {{ACM}},
  year      = {2016}
}

@inproceedings{DBLP:conf/wdag/CasteigtsMRZ16,
  author    = {Arnaud Casteigts and Yves M{\'{e}}tivier and John Michael Robson and Akka Zemmari},
  title     = {Deterministic Leader Election in {$O(D+\log n)$} Time with Messages of Size {$O(1)$}},
  booktitle = {{DISC}},
  series    = {Lecture Notes in Computer Science},
  volume    = {9888},
  pages     = {16--28},
  publisher = {Springer},
  year      = {2016},
  doi       = {10.1007/978-3-662-53426-7_2}
}

@article{DBLP:journals/algorithmica/CasteigtsMRZ19,
  author    = {Arnaud Casteigts and Yves M{\'{e}}tivier and J. M. Robson and Akka Zemmari},
  title     = {Deterministic Leader Election Takes {$\Theta(D+\log n)$} Bit Rounds},
  journal   = {Algorithmica},
  volume    = {81},
  number    = {5},
  pages     = {1901--1920},
  year      = {2019},
  doi       = {10.1007/s00453-018-0517-3}
}

@inproceedings{new,
  author    = {Fabien Dufoulon and Janna Burman and Joffroy Beauquier},
  title     = {Beeping a Deterministic Time-Optimal Leader Election},
  booktitle = {32nd International Symposium on Distributed Computing, {DISC} 2018},
  series    = {LIPIcs},
  volume    = {121},
  pages     = {20:1--20:17},
  publisher = {Schloss Dagstuhl - Leibniz-Zentrum f{\"{u}}r Informatik},
  year      = {2018},
  doi       = {10.4230/LIPIcs.DISC.2018.20}
}

@INPROCEEDINGS{Angluin1980,
  doi = {10.1145/800141.804655},
  author = {Dana Angluin},
  title = {Local and Global Properties in Networks of Processors (Extended Abstract)},
  booktitle = {STOC},
  year = {1980},
  pages = {82-93},
  ee = {http://doi.acm.org/10.1145/800141.804655}
}

@ARTICLE{Bar-Yehuda1992,
  doi = {10.1016/0022-0000(92)90042-H},
  author = {Reuven Bar-Yehuda and Oded Goldreich and Alon Itai},
  title = {On the Time-Complexity of Broadcast in Multi-hop Radio Networks:
	An Exponential Gap Between Determinism and Randomization},
  journal = {J. Comput. Syst. Sci.},
  year = {1992},
  volume = {45},
  pages = {104-126},
  number = {1},
  ee = {http://dx.doi.org/10.1016/0022-0000(92)90042-H}
}

@ARTICLE{Capetanakis1979,
  doi = {10.1109/TIT.1979.1056093},
  author = {John Capetanakis},
  title = {Tree algorithms for packet broadcast channels},
  journal = {IEEE Transactions on Information Theory},
  year = {1979},
  volume = {25},
  pages = {505-515},
  number = {5},
  ee = {http://dx.doi.org/10.1109/TIT.1979.1056093}
}

@INPROCEEDINGS{Chlebus2012,
  doi = {10.1007/978-3-642-35476-2_8},
  author = {Chlebus, Bogdan S. and Kowalski, Dariusz R. and Pelc, Andrzej},
  title = {Electing a Leader in Multi-hop Radio Networks},
  booktitle = {OPODIS},
  year = {2012},
  pages = {106-120},
  isbn = {978-3-642-35475-5}
}

@ARTICLE{Chrobak2007,
  author = {Marek Chrobak and Leszek Gasieniec and Dariusz R. Kowalski},
  title = {The Wake-Up Problem in MultiHop Radio Networks},
  journal = {SIAM J. Comput.},
  year = {2007},
  volume = {36},
  pages = {1453-1471},
  number = {5},
  doi = {10.1137/S0097539704442726}
}

@ARTICLE{Clementi2003,
  doi = {10.1016/S0304-3975(02)00851-4},
  author = {Andrea E. F. Clementi and Angelo Monti and Riccardo Silvestri},
  title = {Distributed broadcast in radio networks of unknown topology},
  journal = {Theor. Comput. Sci.},
  year = {2003},
  volume = {302},
  pages = {337-364},
  number = {1-3},
  ee = {http://dx.doi.org/10.1016/S0304-3975(02)00851-4}
}

@INPROCEEDINGS{Cornejo2010,
  doi = {10.1007/978-3-642-15763-9_15},
  author = {Alejandro Cornejo and Fabian Kuhn},
  title = {Deploying Wireless Networks with Beeps},
  booktitle = {DISC},
  year = {2010},
  pages = {148-162}
}

@INPROCEEDINGS{Flury2010,
  doi = {10.1145/1791212.1791216},
  author = {Roland Flury and Roger Wattenhofer},
  title = {Slotted programming for sensor networks},
  booktitle = {IPSN},
  year = {2010},
  pages = {24-34}
}

@ARTICLE{Gasieniec2001,
  author = {Leszek Gasieniec and Andrzej Pelc and David Peleg},
  title = {The Wakeup Problem in Synchronous Broadcast Systems},
  journal = {SIAM J. Discrete Math.},
  year = {2001},
  volume = {14},
  pages = {207-222},
  number = {2},
  doi = {10.1137/S0895480100376022}
}

@ARTICLE{Ghaffari2014,
  doi = {10.48550/arXiv.1210.8439},
  author = {Mohsen Ghaffari and Bernhard Haeupler},
  title = {Near Optimal Leader Election in Multi-Hop Radio Networks},
  journal = {CoRR},
  year = {April 2014},
  volume = {abs/1210.8439v2},
  ee = {http://arxiv.org/abs/1210.8439v2}
}

@INPROCEEDINGS{Ghaffari2013,
  doi = {10.1137/1.9781611973105.54},
  author = {Mohsen Ghaffari and Bernhard Haeupler},
  title = {Near Optimal Leader Election in Multi-Hop Radio Networks},
  booktitle = {SODA},
  year = {2013},
  pages = {748-766},
  ee = {http://dx.doi.org/10.1137/1.9781611973105.54}
}

@ARTICLE{Greenberg1985,
  author = {Greenberg, Albert G. and Winograd, Schmuel},
  title = {A Lower Bound on the Time Needed in the Worst Case to Resolve Conflicts
	Deterministically in Multiple Access Channels},
  journal = {J. ACM},
  year = {1985},
  volume = {32},
  pages = {589--596},
  number = {3},
  month = jul,
  acmid = {214125},
  address = {New York, NY, USA},
  doi = {10.1145/3828.214125},
  issn = {0004-5411},
  issue_date = {July 1985},
  numpages = {8},
  publisher = {ACM}
}

@ARTICLE{Hayes1978,
  author = {Hayes, Jeremiah F.},
  title = {An Adaptive Technique for Local Distribution},
  journal = {Communications, IEEE Transactions on},
  year = {1978},
  volume = {26},
  pages = {1178-1186},
  number = {8},
  month = {Aug},
  doi = {10.1109/TCOM.1978.1094204},
  issn = {0090-6778}
}

@ARTICLE{Jurdzinski2005,
  doi = {10.1007/s00224-005-1144-3},
  author = {Tomasz Jurdzinski and Grzegorz Stachowiak},
  title = {Probabilistic Algorithms for the Wake-Up Problem in Single-Hop Radio
	Networks},
  journal = {Theory Comput. Syst.},
  year = {2005},
  volume = {38},
  pages = {347-367},
  number = {3},
  ee = {http://dx.doi.org/10.1007/s00224-005-1144-3}
}

@ARTICLE{Kowalski2013,
  author = {Dariusz R. Kowalski and Andrzej Pelc},
  title = {Leader election in ad hoc radio networks: A keen ear helps},
  journal = {Journal of Computer and System Sciences },
  year = {2013},
  volume = {79},
  pages = {1164 - 1180},
  number = {7},
  doi = {10.1016/j.jcss.2013.04.003},
  issn = {0022-0000}
}

@ARTICLE{Kushilevitz1998,
  doi = {10.1137/S0097539794279109},
  author = {Eyal Kushilevitz and Yishay Mansour},
  title = {An {$\Omega (D\log (N/D))$} Lower Bound for Broadcast in Radio Networks},
  journal = {SIAM J. Comput.},
  year = {1998},
  volume = {27},
  pages = {702-712},
  number = {3},
  ee = {http://dx.doi.org/10.1137/S0097539794279109}
}

@BOOK{Lynch1996,
  title = {Distributed Algorithms},
  publisher = {Morgan Kaufmann},
  year = {1996},
  author = {Nancy A. Lynch},
  isbn = {1-55860-348-4}
}

@ARTICLE{Pelc2007,
  author = {Andrzej Pelc},
  title = {Activating anonymous ad hoc radio networks},
  journal = {Distributed Computing},
  year = {2007},
  volume = {19},
  pages = {361-371},
  number = {5-6},
  doi = {10.1007/s00446-007-0021-5}
}

@ARTICLE{Tsybakov1978,
  author = {Tsybakov, Boris S. and Mikhailov, V.A.},
  title = {FREE SYNCHRONOUS PACKET ACCESS IN A BROADCAST CHANNEL WITH FEEDBACK.},
  journal = {Probl Inf Transm},
  year = {1978},
  volume = {14},
  pages = {259-280},
  number = {4}
}

@ARTICLE{Willard1986,
  doi = {10.1137/0215032},
  author = {Dan E. Willard},
  title = {Log-Logarithmic Selection Resolution Protocols in a Multiple Access
	Channel},
  journal = {SIAM J. Comput.},
  year = {1986},
  volume = {15},
  pages = {468-477},
  number = {2},
  ee = {http://dx.doi.org/10.1137/0215032}
}

@inproceedings{DBLP:conf/wdag/ForsterSW14,
  author    = {Klaus{-}Tycho Foerster and Jochen Seidel and Roger Wattenhofer},
  title     = {Deterministic Leader Election in Multi-hop Beeping Networks - (Extended Abstract)},
  booktitle = {Distributed Computing - 28th International Symposium, {DISC} 2014, Austin, TX, USA, October 12-15, 2014. Proceedings},
  series    = {Lecture Notes in Computer Science},
  volume    = {8784},
  pages     = {212--226},
  publisher = {Springer},
  year      = {2014},
  doi       = {10.1007/978-3-662-45174-8_15}
}

@InProceedings{DBLP:conf/podc/CzumajD16,
  doi = {10.1145/2933057.2933076},
  author    = {Artur Czumaj and Peter Davies},
  title     = {Brief Announcement: Optimal Leader Election in Multi-Hop Radio Networks},
  booktitle = {{PODC}},
  year      = {2016},
  pages     = {47--49}
}

@InProceedings{DBLP:conf/wdag/GilbertN15,
  doi = {10.1007/978-3-662-48653-5_3},
  author    = {Seth Gilbert and Calvin C. Newport},
  title     = {The Computational Power of Beeps},
  booktitle = {{DISC}},
  year      = {2015},
  pages     = {31--46}
}

@InProceedings{DBLP:conf/opodis/CzumajD15,
  doi = {10.4230/LIPIcs.OPODIS.2015.30},
  author    = {Artur Czumaj and Peter Davies},
  title     = {Communicating with Beeps},
  booktitle = {{OPODIS}},
  year      = {2015},
  pages     = {30:1--30:16}
}

@InProceedings{DBLP:conf/podc/GilbertN17,
  doi = {10.1145/3087801.3087814},
  author    = {Seth Gilbert and Calvin C. Newport},
  title     = {Symmetry Breaking with Noisy Processes},
  booktitle = {{PODC}},
  year      = {2017},
  pages     = {273--282}
}

@Article{DBLP:journals/siamcomp/CzumajD18,
  doi = {10.1137/17M1111322},
  author  = {Artur Czumaj and Peter Davies},
  title   = {Deterministic Communication in Radio Networks},
  journal = {{SIAM} J. Comput.},
  year    = {2018},
  volume  = {47},
  number  = {1},
  pages   = {218--240}
}

@Article{DBLP:journals/tpds/CzyzowiczGKP11,
  doi = {10.1109/TPDS.2010.162},
  author  = {Jurek Czyzowicz and Leszek Gasieniec and Dariusz R. Kowalski and Andrzej Pelc},
  title   = {Consensus and Mutual Exclusion in a Multiple Access Channel},
  journal = {{IEEE} Trans. Parallel Distrib. Syst.},
  year    = {2011},
  volume  = {22},
  number  = {7},
  pages   = {1092--1104}
}

@Article{DBLP:journals/tcs/Vaya14,
  doi = {10.1016/j.tcs.2013.08.009},
  author  = {Shailesh Vaya},
  title   = {Information dissemination in unknown radio networks with large labels},
  journal = {Theor. Comput. Sci.},
  year    = {2014},
  volume  = {520},
  pages   = {11--26}
}

@InProceedings{DBLP:conf/podc/CzumajD17,
  doi = {10.1145/3087801.3087825},
  author    = {Artur Czumaj and Peter Davies},
  title     = {Exploiting Spontaneous Transmissions for Broadcasting and Leader Election in Radio Networks},
  booktitle = {{PODC}},
  year      = {2017},
  pages     = {3--12},
  publisher = {{ACM}}
}

@article{AshkenaziGL22,
  author  = {Yagel Ashkenazi and Ran Gelles and Amir Leshem},
  title   = {Noisy beeping networks},
  journal = {Inf. Comput.},
  volume  = {289},
  pages   = {104925},
  year    = {2022},
  doi     = {10.1016/j.ic.2022.104925}
}

@inproceedings{VacusZ25,
  author    = {Robin Vacus and Isabella Ziccardi},
  title     = {Minimalist Leader Election Under Weak Communication},
  booktitle = {Proceedings of the {ACM} Symposium on Principles of Distributed Computing, {PODC} 2025},
  pages     = {406--416},
  publisher = {{ACM}},
  year      = {2025},
  doi       = {10.1145/3732772.3733559}
}

@article{DaviesPeck25,
  author  = {Peter Davies{-}Peck},
  title   = {Optimal message-passing with noisy beeps},
  journal = {Distributed Comput.},
  volume  = {38},
  number  = {3},
  pages   = {247--260},
  year    = {2025},
  doi     = {10.1007/s00446-025-00488-6}
}

@inproceedings{DufoulonBB20,
  author    = {Fabien Dufoulon and Janna Burman and Joffroy Beauquier},
  title     = {Can Uncoordinated Beeps tell Stories?},
  booktitle = {{PODC} '20: {ACM} Symposium on Principles of Distributed Computing, Virtual Event, Italy, August 3-7, 2020},
  pages     = {408--417},
  publisher = {{ACM}},
  year      = {2020},
  doi       = {10.1145/3382734.3405699}
}

@inproceedings{BeauquierBDD19,
  author    = {Joffroy Beauquier and Janna Burman and Peter Davies and Fabien Dufoulon},
  title     = {Optimal Multi-broadcast with Beeps Using Group Testing},
  booktitle = {Structural Information and Communication Complexity - 26th International Colloquium, {SIROCCO} 2019},
  series    = {Lecture Notes in Computer Science},
  volume    = {11639},
  pages     = {66--80},
  publisher = {Springer},
  year      = {2019},
  doi       = {10.1007/978-3-030-24922-9_5}
}

@inproceedings{EfremenkoKS20,
  author    = {Klim Efremenko and Gillat Kol and Raghuvansh R. Saxena},
  title     = {Noisy Beeps},
  booktitle = {{PODC} '20: {ACM} Symposium on Principles of Distributed Computing, Virtual Event, Italy, August 3-7, 2020},
  pages     = {418--427},
  publisher = {{ACM}},
  year      = {2020},
  doi       = {10.1145/3382734.3404501}
}

@article{CzumajD19tcs,
  author  = {Artur Czumaj and Peter Davies},
  title   = {Leader election in multi-hop radio networks},
  journal = {Theor. Comput. Sci.},
  volume  = {792},
  pages   = {2--11},
  year    = {2019},
  doi     = {10.1016/j.tcs.2019.02.027}
}

@article{CzumajD21jacm,
  author  = {Artur Czumaj and Peter Davies},
  title   = {Exploiting Spontaneous Transmissions for Broadcasting and Leader Election in Radio Networks},
  journal = {J. {ACM}},
  volume  = {68},
  number  = {2},
  pages   = {13:1--13:22},
  year    = {2021},
  doi     = {10.1145/3446383}
}

@article{CzumajD19jpdc,
  author  = {Artur Czumaj and Peter Davies},
  title   = {Communicating with beeps},
  journal = {J. Parallel Distributed Comput.},
  volume  = {130},
  pages   = {98--109},
  year    = {2019},
  doi     = {10.1016/j.jpdc.2019.03.020}
}

@inproceedings{BeauquierBDK18,
  author    = {Joffroy Beauquier and Janna Burman and Fabien Dufoulon and Shay Kutten},
  title     = {Fast Beeping Protocols for Deterministic {MIS} and ({$\Delta+1$})-Coloring in Sparse Graphs},
  booktitle = {2018 {IEEE} Conference on Computer Communications, {INFOCOM} 2018},
  pages     = {1754--1762},
  publisher = {{IEEE}},
  year      = {2018},
  doi       = {10.1109/INFOCOM.2018.8486015}
}

@inproceedings{GarncarekKKM25,
  author    = {Pawel Garncarek and Dariusz R. Kowalski and Shay Kutten and Miguel A. Mosteiro},
  title     = {Beeping Deterministic {CONGEST} Algorithms in Graphs},
  booktitle = {33rd Annual European Symposium on Algorithms, {ESA} 2025},
  series    = {LIPIcs},
  volume    = {351},
  pages     = {20:1--20:17},
  publisher = {Schloss Dagstuhl - Leibniz-Zentrum f{\"{u}}r Informatik},
  year      = {2025},
  doi       = {10.4230/LIPIcs.ESA.2025.20}
}

@article{FreiGGN26,
  author  = {Fabian Frei and Ran Gelles and Ahmed Ghazy and Alexandre Nolin},
  title   = {Content-oblivious leader election on rings},
  journal = {Distributed Comput.},
  volume  = {39},
  number  = {2},
  pages   = {12},
  year    = {2026},
  doi     = {10.1007/s00446-025-00491-x}
}

@inproceedings{ChalopinCCDZ25,
  author    = {J{\'{e}}r{\'{e}}mie Chalopin and Yi{-}Jun Chang and Lyuting Chen and Giuseppe A. Di Luna and Haoran Zhou},
  title     = {Content-Oblivious Leader Election in 2-Edge-Connected Networks},
  booktitle = {39th International Symposium on Distributed Computing, {DISC} 2025},
  series    = {LIPIcs},
  volume    = {356},
  pages     = {21:1--21:22},
  publisher = {Schloss Dagstuhl - Leibniz-Zentrum f{\"{u}}r Informatik},
  year      = {2025},
  doi       = {10.4230/LIPIcs.DISC.2025.21}
}

@article{AlistarhRV25,
  author  = {Dan Alistarh and Joel Rybicki and Sasha Voitovych},
  title   = {Near-Optimal Leader Election in Population Protocols on Graphs},
  journal = {Distributed Comput.},
  volume  = {38},
  number  = {3},
  pages   = {207--245},
  year    = {2025},
  doi     = {10.1007/s00446-025-00487-7}
}

@inproceedings{AfekEK18,
  author    = {Yehuda Afek and Yuval Emek and Noa Kolikant},
  title     = {Selecting a Leader in a Network of Finite State Machines},
  booktitle = {32nd International Symposium on Distributed Computing, {DISC} 2018},
  series    = {LIPIcs},
  volume    = {121},
  pages     = {4:1--4:17},
  publisher = {Schloss Dagstuhl - Leibniz-Zentrum f{\"{u}}r Informatik},
  year      = {2018},
  doi       = {10.4230/LIPIcs.DISC.2018.4}
}

@inproceedings{EmekW13,
  author    = {Yuval Emek and Roger Wattenhofer},
  title     = {Stone age distributed computing},
  booktitle = {{ACM} Symposium on Principles of Distributed Computing, {PODC} '13},
  pages     = {137--146},
  publisher = {{ACM}},
  year      = {2013},
  doi       = {10.1145/2484239.2484244}
}

@inproceedings{FeldmannKS20,
  author    = {Michael Feldmann and Ardalan Khazraei and Christian Scheideler},
  title     = {Time- and Space-Optimal Discrete Clock Synchronization in the Beeping Model},
  booktitle = {{SPAA} '20: 32nd {ACM} Symposium on Parallelism in Algorithms and Architectures},
  pages     = {223--233},
  publisher = {{ACM}},
  year      = {2020},
  doi       = {10.1145/3350755.3400246}
}

@InProceedings{DufoulonEG23,
  author    = {Fabien Dufoulon and Yuval Emek and Ran Gelles},
  title     = {Beeping Shortest Paths via Hypergraph Bipartite Decomposition},
  booktitle = {14th Innovations in Theoretical Computer Science Conference, {ITCS} 2023},
  series    = {LIPIcs},
  volume    = {251},
  pages     = {45:1--45:24},
  year      = {2023},
  doi       = {10.4230/LIPIcs.ITCS.2023.45}
}

@Article{GiakkoupisTZ26,
  author  = {George Giakkoupis and Volker Turau and Isabella Ziccardi},
  title   = {Self-stabilizing {MIS} computation in the beeping model},
  journal = {Distributed Comput.},
  volume  = {39},
  pages   = {2},
  year    = {2026},
  doi     = {10.1007/s00446-025-00497-5}
}

@InProceedings{EmekK21,
  author    = {Yuval Emek and Eyal Keren},
  title     = {A Thin Self-Stabilizing Asynchronous Unison Algorithm with Applications to Fault Tolerant Biological Networks},
  booktitle = {{PODC}},
  pages     = {93--102},
  year      = {2021},
  doi       = {10.1145/3465084.3467922}
}

@InProceedings{KowalskiM26,
  author    = {Dariusz R. Kowalski and Miguel A. Mosteiro},
  title     = {Weighted Beeping Networks},
  booktitle = {{DISC}},
  series    = {LIPIcs},
  volume    = {397},
  pages     = {54:1--54:24},
  year      = {2026},
  doi       = {10.4230/LIPIcs.DISC.2026.54}
}

@InProceedings{deMouraU21,
  author    = {Leonardo de Moura and Sebastian Ullrich},
  title     = {The {Lean} 4 Theorem Prover and Programming Language},
  booktitle = {{CADE}},
  series    = {Lecture Notes in Computer Science},
  volume    = {12699},
  pages     = {625--635},
  publisher = {Springer},
  year      = {2021},
  doi       = {10.1007/978-3-030-79876-5_37}
}

@PhdThesis{Dufoulon19thesis,
  author = {Fabien Dufoulon},
  title  = {Overcoming interference in the beeping communication model},
  school = {Universit{\'e} Paris-Saclay},
  year   = {2019},
  url    = {https://theses.hal.science/tel-02402275}
}

\clearpage
\pdfbookmark[0]{Proof Supplement}{proof-supplement}
\section*{Proof Supplement}
\setcounter{section}{0}
\setcounter{figure}{0}
\setcounter{lemma}{0}
\setcounter{theorem}{0}
\setcounter{corollary}{0}
\setcounter{remark}{0}
\renewcommand{\thesection}{S\arabic{section}}
\renewcommand{\thefigure}{S\arabic{figure}}
\renewcommand{\theHsection}{supp.\arabic{section}}
\renewcommand{\theHfigure}{supp.\arabic{figure}}
\renewcommand{\theHlemma}{supp.\arabic{lemma}}
\renewcommand{\theHtheorem}{supp.\arabic{theorem}}
\renewcommand{\theHcorollary}{supp.\arabic{corollary}}
\renewcommand{\theHremark}{supp.\arabic{remark}}
\SetKwFunction{Increment}{increment}
\SetKwFunction{Reset}{reset}
\SetKwFunction{Restless}{Restless-LE}
\SetKwFunction{Quiescent}{Quiescent-LE}
\SetKwFunction{JoinMyParent}{join}
\SetKwFunction{JoinMyChildren}{beep\_depth}

\section{Overview}
We restate the results of the article and prove them in the same order; all numbers of theorems, lemmas and corollaries are those of the article. References to sections and figures without the prefix ``S'' are to the article.
The article contains an overview of the proofs (\cref{M-fig:proof}).

\section{Proofs for \texorpdfstring{\cref{M-sec:conv-your-neighb}}{Section 3}}
\label{S-subsec:proofs-3}

Throughout this section, the campaigning-identifiers are positive integers and need not be distinct.

\begin{lemma}
  \label{S-lemma:i-only-get-ids-from-1-hop}
  Let $v$ be a node that just finished algorithm \Campaigning{$\id_{in}(v)$}.
  Then
	$\exists x \in \N(v,1)$ s.t. $\id_{out}(v) = \id_{in}(x)$.
\end{lemma}

\begin{theorem}
  \label{S-theorem:campaign-ueberzeugung}
	Execute algorithm \Campaigning{$\id_{in}(v)$} for $\forall v \in V$.
	Let $v' \in V$ be a node with $\id_{in}(v') = \max_{w \in \N(v',3)}\id_{in}(w)$.
	Then for all nodes $u \in \N(v',1)$ holds: $\id_{out}(u) = \id_{in}(v')$. %

\end{theorem}

\begin{theorem}
  \label{S-theorem:campaign-laufzeit}
	Execute algorithm \Campaigning{$\id_{in}(v)$} for $\forall v \in V$. The run time for each node $v$ is $O(\max_{w \in \N(v,1)} l_{in}(w))$ rounds.

\end{theorem}

\begin{corollary}
  \label{S-corollary:campaign-laufzeit}
  Let $\max_{v \in V}l_{in}(v) \in O(\log n)$.
  It holds that the run time of algorithm \Campaigning{$\id_{in}(v)$} is $O(\log n)$ rounds for $\forall v \in V$.
\end{corollary}

In this section we present the proofs for Lemma \ref{S-lemma:i-only-get-ids-from-1-hop}, Theorem \ref{S-theorem:campaign-ueberzeugung}, and Theorem \ref{S-theorem:campaign-laufzeit}.
To this end, we first present some preliminary statements in Subsection~\ref{S-subsub:helper}, which are used for the proof of Lemma \ref{S-lemma:i-only-get-ids-from-1-hop} in Subsection \ref{S-subsubsec:die1} and the proof of Theorem \ref{S-theorem:campaign-ueberzeugung} in Subsection \ref{S-subsubsec:thm1}, before we prove Theorem \ref{S-theorem:campaign-laufzeit} in Subsection \ref{S-subsubsec:thm2}.

\subsection{Supporting Statements}
\label{S-subsub:helper}
We begin by stating that after finishing \longestid, two non-inactive neighboring nodes will have reached consensus on a common $l_{out}$:

\begin{lemma}
  \label{S-lemma:gleichenummer}
  Let $a \neq b$ be two neighboring nodes, i.e., $a \in \N(b,1)$, that just finished the first procedure \longestid of \Campaigning.
  If neither $a$ nor $b$ is inactive, then $l_{out}(a)=l_{out}(b)$.
  Moreover, if $a$ is not inactive, then no neighbor of $a$ executes a phase of \longestid after phase $l_{out}(a)$.
\end{lemma}

\begin{proof}[Proof of Lemma \ref{S-lemma:gleichenummer}]
We first prove the second statement. Let $a$ finish \longestid in phase $l=l_{out}(a)$ without turning inactive, and consider a neighbor $b$ of $a$ that still executes \longestid in phase $l$.
	If $a$ finished the procedure as active, then it heard no beep in slots 0 and 1 of phase $l$ and beeped in slot 2. If $a$ finished it as passive, then it heard no beep in slots 0 and 1 of phase $l$ and a beep in slot 2.
	So $b$ did not beep in slots 0 and 1 of phase $l$. Hence $l_{in}(b) \leq l$, and $b$ did not hear a beep in slot 0 of phase $l$, since it would have relayed it in slot 1.
	If $b$ is active in phase $l$, then $l = l_{in}(b)$ is its last phase of the procedure. If $b$ is passive, then it either hears a beep in slot 1 and turns inactive, or it hears no beep in slots 0 and 1, and then it turns inactive or finishes the procedure.
	In each case, $b$ executes no phase of \longestid after phase $l$.
	Now suppose neither $a$ nor $b$ turns inactive in \longestid. By the second statement, neither can finish later than the other, so $l_{out}(a)=l_{out}(b)$.
	In particular, neighbors that finish \longestid as active or passive start \highestid together and, if neither turns inactive there, also start \transmitid together.
\end{proof}

We note for later use that every node $v$ that is passive after \highestid has an active neighbor.
If $v$ was already passive at the beginning of the last phase of \highestid, then it received a beep in slot 2 of this phase, as it would have turned inactive otherwise, and only active nodes beep in slot 2.
Else, $v$ turned passive in the last phase, i.e., it received a beep in slot 0 from an active neighbor $u$. As $u$ beeps in slots 0 and 1 of this phase, it hears no beep in them and remains active.

In the same spirit, we state that after \Campaigning was run, two non-inactive neighboring nodes will have reached consensus on a common $\id_{out}$:
\begin{lemma}
  \label{S-lemma:gleichenummer1}
	Let $a \neq b$ be two neighboring nodes, i.e., $a \in \N(b,1)$, that just finished \Campaigning.
        If neither $a$ nor $b$ is inactive, then $\id_{out}(a)=\id_{out}(b)$.
\end{lemma}

\begin{proof}[Proof of Lemma \ref{S-lemma:gleichenummer1}]
We distinguish three cases according to the roles of the two nodes.
We already know from Lemma \ref{S-lemma:gleichenummer} that $l_{out}(a) = l_{out}(b)$.

	Let $a,b$ be both active.
	Being active, they only transmit their campaigning-identifier in \transmitid (never changing their campaigning-identifier in the algorithm).
	Thus, we look at \highestid.
	For each phase $p'$ of \highestid holds:
	If $a$ had a 0 at position $p'$ of $\id_{in}(a)$, then $a$ heard a 0 in slot 0 and a 0 in slot 1 of phase $p'$.
	Else, $a$ would have changed its role to not active.
	The same holds for $b$.
	Now assume for contradiction w.l.o.g. that $\id_{out}(a) > \id_{out}(b)$ (the lengths are equal by the above).
	Consider the most significant bit $p^*$ where $a$ has a 1 in $\id_{in}(a)$ and $b$ has a 0 in $\id_{in}(b)$.
	Then there would have been a phase $p^*$ in \highestid s.t.\ $a$ beeps a 1 in slot 0, but $b$ listens in slot 0 and hears a 1.
	This would lead to $b$ turning not active in the algorithm, a contradiction.

	Let w.l.o.g.\ $a$ be active and $b$ be passive.
	We start with $\id_{out}(a) > \id_{out}(b)$.
	After the procedure \transmitid, node $b$ has a 1 in its campaigning-identifier at every position where $a$ has a 1 in its campaigning-identifier.
	Thus, $\id_{out}(a) > \id_{out}(b)$ is a contradiction.
	We now consider the remaining case:
	If $\id_{out}(b) > \id_{out}(a)$, then some active node $c \in \N(b,1)$ transmitted a beep in slot 0 in \transmitid in some phase where $a$ transmitted no beep.
	Note that there is a 2-hop path from $a$ to $c$ via $b$.
	We distinguish between the cases $\id_{out}(c) > \id_{out}(a)$ and $\id_{out}(c) < \id_{out}(a)$.
	If $\id_{out}(c) > \id_{out}(a)$, then, in the first phase of \highestid in which $c$ beeped and $a$ listened in slot 0, $b$ would have beeped in slot 1, since it either heard $c$ in slot 0 or was active and beeped itself.
	Then $a$ would have changed its role to not active.
	In the same fashion, if $\id_{out}(a) > \id_{out}(c)$, then $b$ would have beeped in slot 1 of the first phase in which $a$ beeped and $c$ listened in slot 0.
	Then $c$ would have changed its role to not active.
	Both cases lead to a contradiction.

	Let $a$ and $b$ be both passive.
	Again, assume w.l.o.g. that $\id_{out}(a) > \id_{out}(b)$.
	After \highestid, both $a$ and $b$ have an active neighbor, say $a' \in \N(a,1)$ and $b' \in \N(b,1)$, respectively, as noted above.
	At the end of \transmitid, $\id_{out}(a) = \id_{out}(a')$ and $\id_{out}(b) = \id_{out}(b')$ by the preceding case, since $a'$ and $b'$ stay active and never change their campaigning-identifiers.
	Thus, by assumption, $\id_{out}(a') > \id_{out}(b')$.
	Also, $a \in \N(b',2)$, $a \in \N(a',1)$ and $b \in \N(a',2)$, $b \in \N(b',1)$.
	Consider the most significant bit $p'$ where $a'$ has a 1 in $\id_{in}(a')$ and $b'$ has a 0 in $\id_{in}(b')$.
	I.e., in all phases of \highestid before $p'$, $a'$ and $b'$ sent the same beeps.
	In phase $p'$ of \highestid, $a'$ beeps in slot 0, so $a$ beeps in slot 1. The node $b$ neither beeped nor received a beep in slot 0, since otherwise $b'$, which listens in slots 0 and 1, would hear $b$ in slot 0 or slot 1 and not remain active.
	Thus, $b$ hears the beep of $a$ in slot 1.
	Therefore, $b$ turns inactive, a contradiction to $b$ being passive.
\end{proof}

From Lemma \ref{S-lemma:gleichenummer1} it follows that if a node is adjacent to a node with another identifier, at least one of the two nodes has to be inactive:
\begin{corollary}
	\label{S-corr:different-id-not-both-active}
	Let $a \neq b$ be two neighboring nodes, i.e., $a \in \N(b,1)$, that just finished \Campaigning.
        If $\id_{out}(a) \neq \id_{out}(b)$, then at least one of the nodes $a,b$ is not active.
\end{corollary}

We continue with lemmas that show that the algorithm does assign new identifiers in a correct fashion.
We start by showing that if a node is not passive, it cannot change its identifier.
\begin{lemma}
  \label{S-lemma:only-passive gets bigger}
  Let $v$ be a node that just finished Algorithm \Campaigning{$\id_{in}(v)$} with the role of not being passive. Then $v$ kept its campaigning-identifier as its output, i.e., $\id_{in}(v) = \id_{out}(v)$.
\end{lemma}

\begin{proof}[Proof of Lemma \ref{S-lemma:only-passive gets bigger}]
$v$ only receives a new $\id_{out}$ in \transmitid, but only if $v$ is passive.
Since $v$ is not passive, $\id_{in}(v) = \id_{out}(v)$ holds.
\end{proof}

It remains to investigate passive nodes:

\begin{lemma} %
  \label{S-lemma:smaller required}
  Let $v$ be a node that just finished \highestid in the Algorithm \Campaigning{$\id_{in}(v)$} with the role of being passive. All its active neighbors $x \in \N(v,1)$ have the same campaigning-identifier at the beginning of \transmitid and the same $\id_{out}$ at the end of \transmitid, i.e., at the end of \Campaigning.

\end{lemma}

\begin{proof}[Proof of Lemma \ref{S-lemma:smaller required}]
Due to Lemma \ref{S-lemma:only-passive gets bigger}, active nodes $w$ do not change their identifiers during \Campaigning, i.e., their campaigning-identifier is the same as $\id_{in}(w)$ and $\id_{out}(w)$.
For any two active neighbors $y,z$ of $v$, Lemma \ref{S-lemma:gleichenummer1} applied to the two edges gives $\id_{in}(y)=\id_{out}(y)=\id_{out}(v)=\id_{out}(z)=\id_{in}(z)$.

\end{proof}

We now show that passive nodes cannot obtain a smaller identifier:

\begin{lemma} %
  \label{S-lemma:ids-do-not-get-smaller}
  Let $v$ be a node that just finished Algorithm \Campaigning{$\id_{in}(v)$} with the role of being passive. Then $v$ did not get a smaller campaigning-identifier as its output, i.e., $\id_{in}(v) \leq \id_{out}(v)$.
\end{lemma}

\begin{proof}[Proof of Lemma \ref{S-lemma:ids-do-not-get-smaller}]
The assignment of an $\id_{out}(v)$ with $\id_{out}(v) \neq \id_{in}(v)$ can only happen in \transmitid to a passive node.
Due to Lemma~\ref{S-lemma:smaller required}, $v$ obtaining $\id_{out}(v) < \id_{in}(v)$ would thus require that all active nodes $w \in \N(v,1)$ have the same smaller identifier $\id_{out}(w) = \id_{in}(w) < \id_{in}(v)$.
As $v$ has an active neighbor $w$ (see the remark before \cref{S-lemma:gleichenummer1}), we can show that this assumption leads to a contradiction.

We first consider the special case $l_{in}(w) < l_{in}(v)$:
In that case, $v$ would have beeped in slot 0 of phase $l_{in}(w)$ of \longestid, while $w$ would have listened in slot 0 of the same phase.
Thus, $w$ would have heard a 1 in slot 0 and would not have remained active, a contradiction.

We can therefore assume $l_{in}(w) \geq l_{in}(v)$, but $l_{in}(w) > l_{in}(v)$ is impossible due to the assumption $\id_{in}(w) < \id_{in}(v)$.
Hence, we only need to consider $l_{in}(w) = l_{in}(v)$ (meaning that $v$ is still active at the beginning of \highestid, if $v$ would be passive here, then $v$ would have relayed a beep in \longestid to $w$, so that $w$ would not be active) and $\id_{in}(w) < \id_{in}(v)$.
However, $v$ was active at the beginning of \highestid and is passive at the end of \highestid.
$v$ therefore heard a beep in a slot 0 of \highestid, which caused $v$ to change its role to passive from active.
Let $p$ be the phase in which this happened. As $v$ and $w$ were both active before phase $p$, their identifiers agree in the positions $1,\dots,p-1$, and $\id_{in}(v)$ has a 0 at position $p$.
If $\id_{in}(w)$ had a 1 at position $p$, then $\id_{in}(w) > \id_{in}(v)$, a contradiction.
Hence, $w$ listens in slot 0 of phase $p$. Either it hears a beep there and turns passive, or it listens in slot 1, hears the relay of $v$ and turns inactive, a contradiction in either case.
\end{proof}

We combine Lemma~\ref{S-lemma:only-passive gets bigger} and Lemma~\ref{S-lemma:ids-do-not-get-smaller} to obtain the following statement:

\begin{corollary}\label{S-corr:not-smaller}
Let $v$ be a node that just finished \Campaigning{$\id_{in}(v)$}. It holds that
$\id_{out}(v) \geq \id_{in}(v)$. If $v$ is passive, then $\id_{out}(v) > \id_{in}(v)$.
\end{corollary}

\begin{proof}[Proof of \cref{S-corr:not-smaller}]
  The first statement combines the two lemmas.
  For the second, let $v$ finish in the passive role. Then $v$ has an active neighbor at the end of \highestid (see the remark before \cref{S-lemma:gleichenummer1}); all its active neighbors hold the same campaigning-identifier $X$ at the beginning of \transmitid (\cref{S-lemma:smaller required}), and $\id_{out}(v) = X$.
  If $v$ turned passive in \longestid, then it received a beep in slot~0 of phase $l_{in}(v)$, so $l_{out}(v) > l_{in}(v)$. By \cref{S-lemma:gleichenummer}, an active neighbor $x$ has $l_{in}(x) = l_{out}(x) = l_{out}(v)$, so $X$ has more bits than $\id_{in}(v)$, and $X > \id_{in}(v)$.
  Otherwise, $v$ turned passive in phase $p$ of \highestid: its bit was $0$, it received a beep in slot~0, and it relayed it in slot~1. Let $x$ be a neighbor of $v$ that is active at the end of \highestid. In every phase $q < p$, $x$ and $v$ were both active, and an active node whose bit is $0$ turns passive when a neighbor beeps its bit $1$; hence their bits agree in phases $1, \dots, p-1$. In phase $p$, if the bit of $x$ were $0$, then $x$ would either receive a beep in slot~0 and turn passive, or receive the relayed beep of $v$ in slot~1 and turn inactive. So the bit of $x$ in phase $p$ is $1$, and $X = \id_{in}(x) > \id_{in}(v)$, as both have length $l_{out}(v)$.
\end{proof}

\subsection{Construction for the Proof of Lemma \ref{S-lemma:i-only-get-ids-from-1-hop}}
\label{S-subsubsec:die1}
We can now prove Lemma \ref{S-lemma:i-only-get-ids-from-1-hop}, which states that nodes may only adopt identifiers from their neighborhood, not any other ones.

\begin{proof}[Proof of Lemma \ref{S-lemma:i-only-get-ids-from-1-hop}]
We perform the proof by case distinction over the role of $v$. If $v$ is inactive or active, then $\id_{in}(v) = \id_{out}(v)$ holds due to Lemma \ref{S-lemma:only-passive gets bigger}.

If $v$ is passive, then it has at least one active neighbor $x \in \N(v,1)$, see the remark before \cref{S-lemma:gleichenummer1}.
Hence, $v$ obtained $\id_{out}{(v)}$ in \transmitid from an active neighbor $x \in \N(v,1)$, where all active neighbors $y\in \N(v,1)$ have the same campaigning-identifier due to Lemma~\ref{S-lemma:smaller required}.
With Lemma \ref{S-lemma:gleichenummer1} it holds that $\id_{out}(v) = \id_{out}(x) = \id_{in}(x)$, completing the proof.
\end{proof}

\subsection{Construction for the Proof of Theorem \ref{S-theorem:campaign-ueberzeugung}}
\label{S-subsubsec:thm1}

We begin by stating Lemmas \ref{S-lemma:3-hop-so-gross} and \ref{S-lemma:3-hop-so-gross-ich-aktiv}, which leads to Corollary \ref{S-corr:fuerdie1}, which in turn implies Theorem \ref{S-theorem:campaign-ueberzeugung}. To this end, the proof of Lemma \ref{S-lemma:3-hop-so-gross} will make use of the Lemmas \ref{S-lemma:gleichenummer} and \ref{S-lemma:gleichenummer1}.

If an active node had the highest campaigning-identifier in its 3-hop neighborhood, it will convince all of its neighbors:
\begin{lemma}
  \label{S-lemma:3-hop-so-gross}
  Let $v$ be a node that just finished Algorithm \Campaigning{$\id_{in}(v)$}.
	If $v$ is active and $\id_{in}(v) = \max_{z \in \N(v,3)}\id_{in}(z)$, then for all nodes $x \in \N(v,1)$ holds: $\id_{out}(x) = \id_{in}(v)$.
\end{lemma}

\begin{proof}[Proof of Lemma \ref{S-lemma:3-hop-so-gross}]
First, recall Lemmas~\ref{S-lemma:i-only-get-ids-from-1-hop} and~\ref{S-lemma:only-passive gets bigger}. By the maximality of $\id_{in}(v)$ in $\N(v,3)$, no neighbor of $v$ can output a larger identifier. Now, let us assume that there is a node $y \in \N(v,1)$ with $\id_{out}(y) < \id_{out}(v) = \id_{in}(v)$.
Then $y$ must be inactive due to Lemma \ref{S-lemma:gleichenummer1}.
The node $y$ could have only gone inactive in the procedure \longestid or \highestid.

We start with \longestid:
By the second statement of \cref{S-lemma:gleichenummer}, while $y$ executes \longestid, each of its neighbors also executes \longestid or has terminated, so all beeps considered here are beeps of \longestid.
Due to $l_{in}(y) \leq l_{in}(v)$ as implied by the maximality of $\id_{in}(v)$, $y$ never hears a beep in slot 1 before phase $l_{in}(v)$, since $v$ beeps in slots 0 and 1 of all these phases -- and $y$ either beeps itself or relays the beep in these slots 1.
In phase $l_{in}(v)$, no neighbor of $y$ can beep in slot 0 or 1. Such a beep would require a node in $\N(y,2) \subseteq \N(v,3)$ with a longer campaigning-identifier than $v$, either beeping directly or causing a relay.
If $l_{in}(y)<l_{in}(v)$, then $y$ could turn inactive by hearing a beep in slot~2 of phase $l_{in}(y)$ after relaying in slot~1.
But $y$ beeps in slot~1 of every phase before $l_{in}(v)$. No neighbor can then beep in slot~2, since this would require listening in slot~1 and hearing silence.
Also, $v$ beeps in every slot 0 before phase $l_{in}(v)$ and beeps in slot 2 of phase $l_{in}(v)$, thus preventing the last possible option for $y$ going inactive.

This leaves only \highestid:
We know that $y$ is either active or passive after \longestid, and thus $l_{out}(v) = l_{out}(y)$ by Lemma \ref{S-lemma:gleichenummer}.
In \highestid, $y$ can turn inactive in only two ways.
First, $y$ could be passive at the beginning of the last phase of \highestid and not hear a beep in slot 2.
This is not possible, since $v$ remains active by assumption and beeps in slot 2 of this phase.
Second, $y$ (active or passive) could hear a beep in slot 1, but not in slot 0, in some phase $p'$.
Since $v$ is active and $y$ hears no beep in slot 0, $v$ has a 0 at position $p'$ of $\id_{in}(v)$.
An active neighbor of $y$ with a 1 at position $p'$ would beep in slot 0 as well; hence the beep in slot 1 was relayed by a passive neighbor $w$ of $y$, which heard a beep in slot 0 from an active node $u \in \N(w,1) \subseteq \N(v,3)$ with a 1 at position $p'$.
None of $u, w, y, v$ is inactive after \longestid, and they form a path, so they have the same $l_{out}$ (\cref{S-lemma:gleichenummer}). As $u$ and $v$ are active, $l_{in}(u) = l_{out}(u) = l_{out}(v) = l_{in}(v)$; moreover, $\id_{in}(u) \leq \id_{in}(v)$.
As $u$ has a 1 and $v$ has a 0 at position $p'$, there is an earlier position $q < p'$, the most significant one at which the two differ, where $v$ has a 1 and $u$ has a 0.
In phase $q$, node $v$ beeps in slots 0 and 1.
Hence $y$ beeps in slot 1 of phase $q$: either $y$ hears $v$ in slot 0 and relays the beep (turning passive if it was active), or $y$ is active with a 1 at position $q$.
Now consider $w$ in phase $q$.
If $w$ beeps in slot 0 (i.e., $w$ is active with a 1 at position $q$), then $u$, which has a 0 at position $q$ and listens, hears this beep and turns passive.
If $w$ hears a beep in slot 0, then $w$ relays it in slot 1. Either $u$ has already heard a beep in slot 0 and turns passive, or it hears the relay in slot 1 and turns inactive.
Otherwise, $w$ hears the beep of $y$ in slot 1 but no beep in slot 0, and turns inactive; then $w$ does not relay anything in phase $p' > q$.
In each case, $u$ is not active in phase $p'$ or $w$ is inactive in phase $p'$, a contradiction.

This concludes the proof, since $y$ cannot be inactive.
\end{proof}

Also, if a node had the highest campaigning-identifier in its 3-hop neighborhood, it will end the algorithm being in an active role:
\begin{lemma}
  \label{S-lemma:3-hop-so-gross-ich-aktiv}
  Let $v$ be a node that just finished Algorithm \Campaigning{$\id_{in}(v)$}.
	If $\id_{in}(v) = \max_{z \in \N(v,3)}\id_{in}(z)$, then $v$ is active.
\end{lemma}

\begin{proof}[Proof of Lemma \ref{S-lemma:3-hop-so-gross-ich-aktiv}]
The node $v$ can become inactive or passive either during the procedure \longestid or during the procedure \highestid.

We begin with analyzing \longestid: $v$ cannot become inactive or passive until phase $l_{in}(v)$.
In phase $l_{in}(v)$, $v$ can only become inactive or passive if $v$ hears a beep in slot 0 or 1.
By the second statement of \cref{S-lemma:gleichenummer}, each neighbor of a node that executes \longestid also executes \longestid or has terminated, so a beep in that phase in slot 0 or 1 can only happen if there is a node $z \in \N(v,2)$ with $l_{in}(z) > l_{in}(v)$, which is a contradiction.

In \highestid, $v$ can change its role from active only in a phase in which its bit is 0. It then listens in slot 0 and, if it hears no beep there, also in slot 1.
Let $p'$ be the first phase of \highestid where $v$ hears a beep in slot 0 or 1.
If a beep is heard in slot 0, then there must be a node $y \in \N(v,1)$ with $\id_{in}(y) > \id_{in}(v)$, because else $v$ would have turned $y$ passive before, in the most significant position where $v$ has a 1 and $y$ a 0.
The same argument can be made for slot 1:
If $v$ hears a beep in slot 1 of phase $p'$, then it must have been relayed by a passive node $u \in \N(v,1)$, originating from an active node $x \in \N(v,2)$ with $\id_{in}(x) > \id_{in}(v)$:
otherwise, in the most significant position $q$ where $v$ has a 1 and $x$ a 0, node $u$ either beeped in slot 0 itself or heard $v$ in slot 0 and relayed the beep in slot 1, so that $x$ was not active after phase $q$.
\end{proof}

Combining Lemma \ref{S-lemma:3-hop-so-gross} and Lemma \ref{S-lemma:3-hop-so-gross-ich-aktiv} yields:
\begin{corollary}\label{S-corr:fuerdie1}
	\label{S-corr:the-algo-spreads}
	Let $v$ be a node that just finished \Campaigning{$\id_{in}(v)$}.
	If $\id_{in}(v) = \max_{z \in \N(v,3)}\id_{in}(z)$, then $v$ is active and for all nodes $x \in \N(v,1)$ holds: $\id_{out}(x) = \id_{in}(v)$.
\end{corollary}
\begin{proof}[Proof of Theorem \ref{S-theorem:campaign-ueberzeugung}]
The theorem holds by applying Corollary \ref{S-corr:the-algo-spreads} to every node $v \in V$ for one run of the Algorithm \Campaigning.
\end{proof}

\subsection{Construction for the Proof of Theorem \ref{S-theorem:campaign-laufzeit}}
\label{S-subsubsec:thm2}
We now prove the last open statement from Section~\ref{M-sec:conv-your-neighb}, \cref{S-theorem:campaign-laufzeit}.
It is an immediate consequence of the following lemma, which bounds the value $l_{out}$ computed by \longestid and which we use again in \cref{M-sec:conv-your-netw}.

\begin{lemma}
  \label{S-cor:runtime-is-lout}
  Let $v$ be a node that executes \Campaigning{$\id_{in}(v)$}, where every campaigning-identifier is the identifier of some node in $V$. Then
  \begin{tightenumerate}
  \item $l_{out}(v) \leq \max_{w \in \N(v,1)} l_{in}(w)$;
  \item the run time of \Campaigning at $v$ is at most $9 \cdot l_{out}(v)$ rounds, and hence at most $9 \cdot \max_{u \in V} l(u)$ rounds;
  \item if $\id_{in}(v) = \max_{u \in V} \id(u)$, then the run time of \Campaigning at $v$ is exactly $9 \cdot l_{in}(v) = 9 \cdot l_{out}(v)$ rounds.
  \end{tightenumerate}
\end{lemma}

\begin{proof}[Proof of Lemma \ref{S-cor:runtime-is-lout}]
For (1), let $M = \max_{w \in \N(v,1)} l_{in}(w)$. If $v$ still executes \longestid in phase $M$, then every neighbor of $v$ also executes \longestid or has terminated, by the second statement of \cref{S-lemma:gleichenummer}. Only a node $w$ with $l_{in}(w)>M$ could beep in slot~0 of this phase of \longestid. Thus $v$ hears no beep in slot~0 and, since $M \geq l_{in}(v)$, it either turns inactive or finishes the procedure in this phase at the latest. In either case $l_{out}(v) \leq M$, as $l_{out}(v)$ is initialized to $l_{in}(v)$ and incremented once in each phase of \longestid after phase $l_{in}(v)$.

For (2), note that \longestid ends at $v$ in phase $l_{out}(v)$, even if $v$ turns inactive during this phase.
The following procedures \highestid and \transmitid also take at most $l_{out}(v)$ phases each.
As every phase consists of three slots, the total run time is at most $3 \cdot 3 \cdot l_{out}(v) = 9 \cdot l_{out}(v)$ rounds. By (1) and the assumption on the campaigning-identifiers this is at most $9 \cdot \max_{u \in V} l(u)$.

For (3), if $\id_{in}(v)$ is the highest campaigning-identifier, then it is also the highest one in $\N(v,3)$, and $v$ finishes \Campaigning in the active role (\cref{S-lemma:3-hop-so-gross-ich-aktiv}).
Hence, $v$ was active all the time, so \longestid takes exactly $l_{in}(v)$ phases and $l_{out}(v) = l_{in}(v)$; as an active node terminates only after the last slot of its last phase, the other two procedures take exactly $l_{out}(v)$ phases each, which gives $9 \cdot l_{in}(v)$ rounds.

\end{proof}

\begin{proof}[Proof of Theorem \ref{S-theorem:campaign-laufzeit}]
The proofs of (1) and the first bound in (2) of \cref{S-cor:runtime-is-lout} apply to arbitrary positive campaigning-identifiers. Thus the run time of \Campaigning at $v$ is at most $9 \cdot l_{out}(v) \leq 9 \cdot \max_{w \in \N(v,1)} l_{in}(w)$ rounds.
\end{proof}

\section{Proofs for \texorpdfstring{\cref{M-sec:conv-your-netw}}{Section 4}}
\label{S-subsec:proofs-4}
\noindent We recall the balancing property: for any two neighboring nodes that participate, i.e., that are in state \state{Count}, the counter values differ by at most $1$.

\begin{lemma}
  \label{S-lemma:balanced-counter}
  The balanced counter technique satisfies the balancing property.
\end{lemma}

As in \cref{M-sec:balanced-executions}, we assume that each algorithm in the sequence is deterministic and, in the synchronous execution with the specified inputs, terminates at every node after at least one round. Inputs and outputs are encoded as natural numbers. After termination a node keeps its final state and no longer beeps in that algorithm.

\begin{lemma}
  \label{S-cor:balanced-execution-intermediate-results}
  Let $A = (\A_1,\A_2,\dots)$ be a sequence of algorithms.
  Denote, for every $v \in V$, by $\hat o_1(v)$ the output produced at $v$ by $\A_1$ when executed on $G$.
  For $i > 1$ and for every $v \in V$, denote by $\hat o_i(v)$ the output produced at $v$ by $\A_i$ when executed on $G$, where the input to every $u \in V$ for $\A_i$ is specified as $\hat o_{i-1}(u)$.

  It holds that for every node $v$, and for every $i \in \Nat, i \geq 1$, the output $o_i(v)$ produced at $v$ by algorithm $\A_i$ when using the balanced execution technique for $A$ is $o_i(v) = \hat o_i(v)$.
\end{lemma}

\begin{lemma}
  \label{S-lemma:seq-campaigning-correct}
  If $n \geq 2$ and network $G$ executes \Restless, then for every node $u \in V$, the output produced at $u$ by the $D$-th invocation of \Campaigning is $\max_{v\in V} \id(v)$.
\end{lemma}

\begin{theorem}
  \label{S-theorem:seq-campaigning-runtime}
  If $n \geq 2$ and network $G$ executes \Restless, then for every node $u \in V$, the $D$-th invocation of \Campaigning terminates after $O(D \log n)$ rounds.
\end{theorem}

In this section, we give the proofs of Lemmas \ref{S-lemma:balanced-counter}, \ref{S-cor:balanced-execution-intermediate-results}, \ref{S-lemma:seq-campaigning-correct} and Theorem~\ref{S-theorem:seq-campaigning-runtime}. We start with Lemma \ref{S-lemma:balanced-counter} in Subsection \ref{S-subsubsec:die9}.

\subsection{Construction for the Proof of Lemma \ref{S-lemma:balanced-counter}}
\label{S-subsubsec:die9}

For the analysis, we use the identifiers of variables in the balanced counter technique, parametrized by node $u$ and phase $p$, to refer to the variable’s value for $u$ at the end of phase $p$.
Specifically, $state(u,p)$ and $counter(u,p)$ denote the value of the corresponding variables for node $u$ at the end of phase $p$.

We will leverage the following lemma for our proof of Lemma~\ref{S-lemma:balanced-counter}:

\begin{lemma}
  \label{S-lemma:reset-wait}
  Let $p$ be a phase.
  If $state(u,p) = \state{Reset-Wait}$ for some node $u \in V$, then for all $v \in \N(u)$ either $counter(v,p) = 0$ or $counter(v,p) = 1$.
\end{lemma}

\begin{proof}[Proof of \cref{S-lemma:reset-wait}]
We begin with the observation that for every node $u$ in every phase $p$, if $state(u,p) = \state{Reset-Notify}$ or $state(u,p) = \state{Reset-Wait}$, then $counter(u,p) = 0$.
Moreover, the balanced counter technique respects the aforementioned state transition restrictions due to the beeps emitted in slots 3--5 in combination with the implementation of \Reset.
In particular, a node enters \state{Reset-Wait} only in a phase in which no neighbor is in \state{Count}. It follows that if in phase $p$ there is a pair $(u,v) \in E$ with $state(u,p) = \state{Reset-Wait}$ and $state(v,p) = \state{Count}$, then $state(v,x) = \state{Reset-Notify}$ in some phase $x < p$.
Let $q$ be the largest such $x$.
The state transitions for node $v$ after phase $q$ were \state{Reset-Notify} $\to$ \state{Reset-Wait} $\to$ \state{Count}, and when $v$ arrived in \state{Count} in some phase $r$, it is guaranteed that $counter(v,r) = 0$.
Node $u$ did not operate in \state{Reset-Notify} in phase $r$, i.e., $state(u,r-1) \not= \state{Reset-Notify}$, since otherwise $v$ could not have moved to \state{Count}; and as $v$ remained in \state{Count} from then on, $u$ could not enter \state{Reset-Wait} later. So $u$ was in \state{Reset-Wait} throughout.
In every phase $y$ with $r < y \leq p$, node $u$ thus beeps in slot~$0$. Whenever $counter(v,y-1)=1$, node $v$ listens in that slot and cannot increment its counter to $2$. Hence $counter(v,y) \leq 1$ throughout.
\end{proof}

We can now establish that the two counters of neighboring participating nodes (i.e., nodes in state \state{Count}) differ by at most $1$.

\begin{proof}[Proof of \cref{S-lemma:balanced-counter}]
  One needs to show that at the end of every phase $p$ for every participating node $u \in V$, $|counter(u,p) - counter(v,p)| \leq 1$ for all participating $v \in \N(u)$.
  (Here we consider nodes in state \state{Count} at the end of phase $p$.)
  Our proof is by induction on the phases $p$, and the induction is based on phase $p = 1$ as follows.
  At the beginning of phase $1$ the variable counter of all nodes is initialized to be $0$, and the state of all nodes is \state{Count}.
  Thus, at the end of phase $1$, for all $v \in V$ $counter(v,1) \leq 1$, and the assertion holds for $p=1$.

  For the induction step, consider some $p > 1$, and an arbitrary edge $(u,v) \in E$.
  Our goal is to show that the balancing property holds for $(u,v)$ at the end of phase $p$.
  Since $(u,v)$ is arbitrary, this is sufficient to establish the induction.

  If $state(u,p) \not= \state{Count}$ or $state(v,p) \not= \state{Count}$, the assertion holds.
  Otherwise, if $state(u,p) = state(v,p) = \state{Count}$, then there are two cases.
  The first case is that $state(u,p-1) = state(v,p-1) = \state{Count}$.
  Then, by the assertion, $|counter(u,p-1) - counter(v,p-1)| \leq 1$ holds.
  Assume without loss of generality that $counter(u,p-1) \geq counter(v,p-1)$.
  The \Increment method increases the $counter$ variable of node $u$ in phase $p$ only if no beep is received in slot $(counter(u,p-1) - 1 \pmod 3)$.
  If $counter(v,p-1) = counter(u,p-1) - 1$, then $v$ beeps in slot $(counter(v,p-1) \bmod 3) = (counter(u,p-1) - 1 \bmod 3)$ of phase $p$, so $u$ does not increment its counter, and $counter(u,p) = counter(u,p-1) \leq counter(v,p) + 1$; also, $counter(v,p) \leq counter(v,p-1) + 1 = counter(u,p)$.
  Otherwise, $counter(v,p-1) = counter(u,p-1)$, and $counter(u,p) \leq counter(u,p-1)+1 \leq counter(v,p)+1$; symmetrically, $counter(v,p) \leq counter(u,p)+1$.
  It follows that the assertion holds for phase $p$.

  In the second case, at least one of the two nodes was not in \state{Count} in the previous phase.
  Assume without loss of generality that $state(u,p-1) \not= \state{Count}$.
  Due to the allowed state transitions we conclude that $state(u,p-1) = \state{Reset-Wait}$, and thus, due to \cref{S-lemma:reset-wait}, $counter(v,p-1) \leq 1$.
  In phase $p$, node $u$ still beeps in slot $0$, as $counter(u,p-1) = 0$, so $v$ does not increment its counter from $1$ to $2$ at the end of phase $p$.
  Hence $counter(v,p) \leq 1$, and since $counter(u,p) = 0$, the assertion holds for phase $p$.
\end{proof}

We can now prove the last auxiliary lemma for the proof of \cref{S-cor:balanced-execution-intermediate-results}:

\begin{lemma}
  \label{S-lemma:same-reset-count}
  Let $p$ be a phase and let $u$ and $v$ be nodes with $(u,v) \in E$.
  If $state(u,p) = state(v,p) = \state{Count}$, then $u$ and $v$ moved from \state{Count} to \state{Reset-Notify} the same number of times by the end of phase $p$.
\end{lemma}

We prove this lemma below, using the positions of the nodes, which we define next.

\paragraph{Positions} For a node $u$ and a phase $P$, we say that $u$ is \emph{in state $X$ in phase $P$} if $state(u,P-1) = X$, i.e., if $u$ beeps in the slots of state $X$ in phase $P$; state transitions take effect at the end of a phase.
Let $\rho(u,P)$ be the number of phases before $P$ at the end of which $u$ moved from \state{Count} to \state{Reset-Notify}, and let the \emph{position} $\mathit{pos}(u,P)$ be $3\rho(u,P)$, $3\rho(u,P)-2$ or $3\rho(u,P)-1$ if $u$ is in state \state{Count}, \state{Reset-Notify} or \state{Reset-Wait} in phase $P$, respectively.
In the balanced execution technique (\cref{M-sec:balanced-executions}), a node in state \state{Count} in phase $P$ simulates algorithm $\A_{\rho(u,P)+1}$, and a node in state \state{Reset-Notify} or \state{Reset-Wait} has finished algorithm $\A_{\rho(u,P)}$; so $\mathit{pos}$ runs through \state{Count} of $\A_1$, \state{Reset-Notify} and \state{Reset-Wait} after $\A_1$, \state{Count} of $\A_2$, and so on.
The position of a node never decreases, it increases by at most one from one phase to the next (\cref{M-fig:balanced-counter}), and $\mathit{pos}(u,P) \bmod 3$ determines the state.

\begin{lemma}
  \label{S-lemma:d-positions}
  For all neighbors $u$ and $v$ and every phase $P$ of the balanced counter technique, $|\mathit{pos}(u,P) - \mathit{pos}(v,P)| \leq 1$.
\end{lemma}

\begin{proof}[Proof of Lemma \ref{S-lemma:d-positions}]
  By induction on $P$; in the first phase, every node is in state \state{Count}, with $\mathit{pos} = 0$.
  Assume the claim for phase $P$, and let $u$ and $v$ be neighbors. As each position changes by at most one, the difference can exceed one in phase $P+1$ only if, say, $\mathit{pos}(u,P) = \mathit{pos}(v,P) + 1 = m+1$, and $u$ moves at the end of phase $P$ while $v$ does not.
  By \cref{M-fig:balanced-counter}, a node moves from \state{Count} to \state{Reset-Notify} only at the end of a phase in which no neighbor is in \state{Reset-Wait} (no beep in slot~$5$), from \state{Reset-Notify} to \state{Reset-Wait} only if no neighbor is in \state{Count} (slot~$3$), and from \state{Reset-Wait} to \state{Count} only if no neighbor is in \state{Reset-Notify} (slot~$4$). In each case $v$, at position $m$, beeps in precisely the slot that prevents $u$ from moving, a contradiction.
\end{proof}

\begin{proof}[Proof of \cref{S-lemma:same-reset-count}]
In phase $p+1$, both nodes are in state \state{Count}, so $\mathit{pos}(u,p+1) = 3\rho(u,p+1)$ and $\mathit{pos}(v,p+1) = 3\rho(v,p+1)$.
By \cref{S-lemma:d-positions}, these two multiples of $3$ differ by at most $1$, so $\rho(u,p+1) = \rho(v,p+1)$.
\end{proof}

\noindent By \cref{S-lemma:d-positions}, a node in state \state{Count} of $\A_i$ has no neighbor in state \state{Reset-Wait} after $\A_i$ or after a later algorithm, a node in state \state{Reset-Notify} after $\A_i$ has no neighbor in state \state{Count} of $\A_{i+1}$ or of a later algorithm, and a node in state \state{Reset-Wait} after $\A_i$ has no neighbor in state \state{Reset-Notify} after $\A_{i+1}$ or after a later algorithm.

Achieving our initial goal, namely, to execute multiple algorithms in sequence, will rely heavily on the properties guaranteed by \cref{S-lemma:balanced-counter,S-lemma:same-reset-count}.

\subsection{Construction for the Proof of Lemma~\ref{S-cor:balanced-execution-intermediate-results}}
\label{S-subsubsec:die10}
Armed with Lemmas \ref{S-lemma:balanced-counter}, \ref{S-lemma:reset-wait}, \ref{S-lemma:same-reset-count}, \ref{S-lemma:d-positions} we can now prove \cref{S-cor:balanced-execution-intermediate-results}.

\begin{proof}[Proof of \cref{S-cor:balanced-execution-intermediate-results}]
  For $i \geq 1$ and every node $v \in V$, denote by $\hat \eta_i(v)$ the execution of $\A_i$ at node $v$ obtained by executing $\A_i$ on $G$ with input $\hat o_{i-1}(v)$ at each $v$.
  For $i = 1$ we set $\hat o_0(v)=o_0(v)=\id(v)$.
  The action in the first round of $\hat \eta_i(v)$ is fully specified by $v$'s input. Every later action is determined by this input and the preceding rounds at $v$.

  We establish the statement by induction on $k$.
  The assertion is as follows.
  For $k \geq 0$, the assertion $P(k)$ states that for every node $v \in V$ the following two statements hold: %
  \begin{inparaenum}[(1)] %
  \item for $k \geq 1$, $\A_k$ terminates at $v$ with the same final state as in $\hat \eta_k(v)$, in particular $\hat o_k(v) = o_k(v)$, and
  \item $v$ starts its execution of $\A_{k+1}$, having invoked \Reset exactly $k$ times.
  \end{inparaenum}

  If $k = 0$, the assertion holds by initialization.
  For $k > 0$, denote by $\eta_k(v)$ the execution of $\A_k$ at $v$ that is simulated by the balanced execution technique, read off as follows:
  the input of $v$ in $\eta_k(v)$ is the input with which $v$ starts its simulation of $\A_k$;
  $v$ transmits a beep in round $r$ of $\eta_k(v)$ if $v$ beeps in slot $(r \bmod 3) + 6$ while its counter is $r+1$ or $r+2$;
  and $v$ receives a beep in round $r$ of $\eta_k(v)$ if $v$ listens in round $r$ and receives a beep in slot $(r \bmod 3) + 6$ in the phase in which its counter is incremented from $r+1$ to $r+2$.
  (The synchronous execution $\hat \eta_k(v)$ is defined above.)
  We claim that $\eta_k(v) = \hat \eta_k(v)$ for every node $v$.
  Using the assertion for $k-1$, we conclude that for every node $v \in V$:%
  \begin{inparaenum}[(1)]%
  \item the input to $\A_k$ in $\eta_k(v)$ is the same as in $\hat \eta_k(v)$; and
  \item when $v$ starts $\A_k$, the \Reset operation was invoked $k-1$ times by $v$.
  \end{inparaenum}

  \emph{Simulated rounds.} We first show by induction on $r \geq 1$ that whenever $v$ fixes its reception of round $r-1$, its actions, receptions and local state through that round agree with $\hat \eta_k(v)$.
  Suppose that $v$ fixes this reception in phase $p$, i.e., increments its counter from $r$ to $r+1$ while simulating $\A_k$. Its action in round $r-1$ agrees with $\hat \eta_k(v)$ by the induction hypothesis for the preceding rounds, or by equality of the inputs if $r=1$.
  In phase $p$, no participating neighbor of $v$ has counter $r-1$ (by the definition of \Increment) or a counter larger than $r+1$ (by the balancing property, \cref{S-lemma:balanced-counter}).
  Thus every participating neighbor $u$ is in \state{Count} of $\A_k$ (\cref{S-lemma:same-reset-count}) with counter $r$ or $r+1$. It has therefore either determined its action for round $r-1$ after fixing all preceding rounds (none for $r=1$), or terminated in one of them. In the former case the induction hypothesis, or the input for $r=1$, determines the same action for round $r-1$ as in $\hat\eta_k(u)$. In the latter case $u$ is silent in round $r-1$ in both executions by the induction hypothesis.
  Hence $u$ beeps in slot $((r-1) \bmod 3)+6$ of phase $p$ if and only if it beeps in round $r-1$ of $\hat \eta_k(u)$. This includes the case where round $r-1$ was its last round, since it continues re-transmitting until its counter has been incremented once more.
  The only rounds re-transmitted by participating neighbors in phase $p$ are among $r-2$, $r-1$ and $r$, so no other round uses this slot.
  If $v$ has a non-participating neighbor $u$, then there are two cases.

  In the first case, node $u$ is in the \state{Reset-Wait} state.
  From \cref{S-lemma:d-positions} we conclude that $u$ is in this state after $\A_{k-1}$, i.e., $u$ has not yet started $\A_k$.
  By \cref{S-lemma:reset-wait}, the counter of $v$ is $0$ or $1$ at the beginning of phase $p$.
  As $u$ has counter $0$, it beeps in slot $0$ of phase $p$, so $v$ does not increment its counter from $1$ to $2$ at the end of phase $p$.
  Hence, $v$ does not fix its reception of any round of $\A_k$ while $u$ is in the \state{Reset-Wait} state.

  In the second case, node $u$ is in the \state{Reset-Notify} state.
  By \cref{S-lemma:d-positions}, $u$ is in this state after $\A_k$, i.e., $\eta_k(u)$ has terminated and $u$ invoked \Reset $k$ times, whereas $v$ invoked \Reset only $k-1$ times.
  If $\A_k$ took $T$ rounds at $u$, then $u$ had counter $T+2$ at the beginning of the phase in which it left \state{Count}. In that phase, $v$ was already in \state{Count} of $\A_k$ by \cref{S-lemma:d-positions}, since positions never decrease and $u$ could not leave \state{Count} with a neighbor in \state{Reset-Wait}. Thus $v$ already had counter at least $T+1$ by \cref{S-lemma:balanced-counter}. In particular $r-1 \geq T$, so by the induction hypothesis $u$ had also terminated before round $r-1$ in the synchronous execution.
  In \state{Reset-Notify} node $u$ beeps only in slot~$4$.

  Consequently, if $v$ listens in round $r-1$, it receives a beep if and only if some neighbor beeps in that round of the synchronous execution. If $v$ beeps, it receives nothing in either execution. This proves the claim for round $r-1$, including equality of the resulting local states.

  \emph{Progress.} Let $\tau$ be such that every node has started $\A_k$ by the end of phase $\tau$. Such a $\tau$ exists by $P(k-1)$ and the finiteness of $V$, with $\tau=0$ for $k=1$.
  We show by induction on $x \geq 0$ that at the end of phase $\tau+x$, every node still in \state{Count} of $\A_k$ has counter at least $x$.
  This holds for $x=0$. Let $v$ still be in this state at the end of phase $\tau+x+1$. It was in this state at the beginning of that phase as well. No neighbor is in \state{Reset-Wait}, since all nodes have started $\A_k$ and \cref{S-lemma:d-positions} excludes \state{Reset-Wait} after $\A_k$ or a later algorithm. Thus $v$ cannot have had a pending \Reset, as it would have moved to \state{Reset-Notify}.
  If its counter was already larger than $x$, we are done. Otherwise it was $x$, and only a beep in slot $(x-1)\bmod 3$ could prevent the pending \Increment. Such a beep would have to come from a neighbor in \state{Count} of $\A_k$ with counter $x-1$ by \cref{S-lemma:same-reset-count,S-lemma:balanced-counter}, contradicting the induction hypothesis.

  Let $T(v)$ be the number of rounds of $\hat\eta_k(v)$ and $M=\max_{v \in V}T(v)$. By the agreement of simulated rounds, $v$ terminates $\A_k$ when its counter reaches $T(v)+1$, hence by the end of phase $\tau+T(v)+1$, with the same final state and output as in $\hat\eta_k(v)$.
  By the end of phase $\tau+M+2$, every node still in \state{Count} of $\A_k$ has made the extra increment and invoked \Reset. In phase $\tau+M+3$, these nodes move to \state{Reset-Notify}, since none has a neighbor in \state{Reset-Wait}. In the next phase, no node in \state{Reset-Notify} after $\A_k$ has a neighbor in \state{Count}, and in the following phase no node in \state{Reset-Wait} after $\A_k$ has a neighbor in \state{Reset-Notify}, by \cref{S-lemma:d-positions}. Hence every node starts $\A_{k+1}$ by the end of phase $\tau+M+5$, having invoked \Reset once more. This establishes $P(k)$.
\end{proof}

\Cref{S-cor:balanced-execution-intermediate-results} with $i = k$ gives the following corollary. We may extend the sequence by silent one-round algorithms that return their inputs. In particular, the extra increment and the re-transmission of the last round are retained also for $\A_k$.

\begin{corollary}
  \label{S-lemma:sequential-correctness}
  Let $A = (\A_1,\dots,\A_k)$ be a finite sequence of algorithms with $k\geq 1$.
  Denote, for every $v \in V$, by $\hat o_1(v)$ the output produced at $v$ by $\A_1$ when executed on $G$.
  For $1 < i \leq k$ and for every $v \in V$, denote by $\hat o_i(v)$ the output produced at $v$ by $\A_i$ when executed on $G$, where the input to every $u \in V$ for $\A_i$ is specified as $\hat o_{i-1}(u)$.

  It holds that for every node $v$, the output $o(v)$ produced at $v$ when using the balanced execution technique for $A$ is $o(v) = \hat o_k(v)$.
\end{corollary}

\subsection{Construction for the Proof of Lemma \ref{S-lemma:seq-campaigning-correct}}
\label{S-subsubsec:die11}
Using \cref{S-cor:balanced-execution-intermediate-results}, we can now prove Lemma \ref{S-lemma:seq-campaigning-correct}.

\begin{proof}[Proof of \cref{S-lemma:seq-campaigning-correct}]
  For $i \geq 1$ and for every $v \in V$, denote by $o_i(v)$ the output produced at $v$ by the $i$-th invocation of \Campaigning, and set $o_0(v) = \id(v)$.
  Set further $m = \max_{v \in V} \id(v)$.
  Due to \cref{S-cor:balanced-execution-intermediate-results} we may reason about the output of \Restless as if the next invocation of \Campaigning starts synchronized after the previous algorithm reached a quiescent state.
  The statement can now be obtained by applying \cref{S-lemma:i-only-get-ids-from-1-hop,S-theorem:campaign-ueberzeugung} for $D$ times:
  \Cref{S-lemma:i-only-get-ids-from-1-hop} states that every output that is generated by \Campaigning is identical to the identifier of some node in the network, i.e., $o_i(v) \leq m$ for every node $v$.
  Moreover, the node $z$ with $\id(z) = m$ finishes every invocation in the active role (\cref{S-lemma:3-hop-so-gross-ich-aktiv}) and thus keeps its identifier (\cref{S-lemma:only-passive gets bigger}).
  It follows that $m = \max_{v \in V} o_i(v)$ for every integer $i \geq 1$.
  This is sufficient to guarantee that after invocation $i$ of \Campaigning it holds that $o_i(v) = m$ for node $v \in V$ if $o_{i-1}(u) = m$ for some $u \in \N(v)$ due to \cref{S-theorem:campaign-ueberzeugung}.
  By repeating this process $D$ times, we obtain the assertion.
\end{proof}

\subsection{Construction for the Proof of Theorem \ref{S-theorem:seq-campaigning-runtime}}
\label{S-subsubsec:theorem3proof}
We now prove Theorem \ref{S-theorem:seq-campaigning-runtime}, using \cref{S-cor:runtime-is-lout} from Subsection~\ref{S-subsubsec:thm2}.
\begin{proof}[Proof of \cref{S-theorem:seq-campaigning-runtime}]
  Since a phase of the balanced execution technique has constant length, it suffices to show that the $D$-th invocation of \Campaigning terminates after $O(D \log n)$ phases.
  Let $m = \max_v \id(v)$ be the highest ID in $G$, let $z$ be the node with $\id(z) = m$, and let $l(m)$ denote the length of $m$ in bits.
  For a node $v$ and $i \geq 1$, let $B_i(v)$ be the phase at the end of which $v$ starts the $i$-th invocation of \Campaigning, i.e., leaves state \state{Reset-Wait} after the $(i-1)$-th invocation ($B_1(v) = 0$), let $E_i(v)$ be the phase at the end of which the $i$-th invocation terminates at $v$, i.e., in which the reception of its last simulated round is fixed, and let $r_i(v)$ be the number of rounds that $v$ simulates in it; \cref{S-sec:analysis-quiescent} uses the same notation.
  For $i \in \Nat$, $i \geq 1$, denote
  by $S_i$ the set of nodes $v$ starting the $i$-th \Campaigning invocation with $\id_\text{in}(v) = m$,
  by $t_i = \min_{v \in S_i} B_i(v)$ the phase at the end of which the first node in $S_i$ begins the $i$-th \Campaigning invocation, in particular, $t_1 = 0$.
  The node $z$ belongs to every $S_i$, as it finishes every invocation in the active role (\cref{S-lemma:3-hop-so-gross-ich-aktiv}) and thus keeps its campaigning-identifier (\cref{S-lemma:only-passive gets bigger}).
  We claim that, for $i \geq 1$,
  \begin{tightenumerate}
  \item \label{S-claim:ti} $t_{i+1} \leq t_i + 9 l(m) + 5$;
  \item \label{S-claim:si} for all $v \in S_i$, invocation $i$ of \Campaigning starts in phase $t_i$, i.e., $B_i(v) = t_i$; and
  \item \label{S-claim:all} every node $v \in V$ starts invocation $i$ by the end of phase $t_i$, i.e., $B_i(v) \leq t_i$.
  \end{tightenumerate}

  We use the following properties of \cref{M-fig:balanced-counter,M-fig:balanced-execution}. In every phase, the counter of a node increases by at most one, and the node changes its state at most once, at the end of the phase.
  While $v$ is in state \state{Count} of the $i$-th invocation, it always has a pending \Increment until its counter reaches $R_i(v) = r_i(v) + 2$: the counter runs from $0$ to $r_i(v)+1$, which it reaches at the end of phase $E_i(v)$, and after one more increment, which completes the re-transmission of the last round, $v$ invokes \Reset and stays in state \state{Count} with $counter = R_i(v)$ until it moves to \state{Reset-Notify}.
  Hence $E_i(v) \geq B_i(v) + r_i(v) + 1$, and since $v$ moves to \state{Reset-Notify}, \state{Reset-Wait} and \state{Count} at the ends of three phases after the one of its last increment, $B_{i+1}(v) \geq E_i(v) + 4$.
  By \cref{S-cor:runtime-is-lout}, $r_i(v) \leq 9 l(m)$ for every node $v$, and $r_i(v) = 9 l(m)$ for $v \in S_i$; and $r_i(v) \geq 1$, so $R_i(v) \geq 3$.

  We prove claims~(2) and~(3) by induction on $i$, and claim~(1) for $i$ along with claims~(2) and~(3) for $i+1$.
  For $i = 1$, claims~(2) and~(3) hold since $B_1(v) = 0 = t_1$ for every node $v$.
  Let $i \geq 1$, assume claims~(2) and~(3) for $i$, and let $\tau = t_i$.
  By claim~(3), at the end of phase $\tau$ every node is in state \state{Count} of invocation $i$ or in a later state, and as positions never decrease, the same holds at the end of every later phase.

  \emph{Upper bound.} Apply the progress argument in the proof of \cref{S-cor:balanced-execution-intermediate-results} to invocation $i$ with $T(v)=r_i(v)$ and $M=\max_v r_i(v)=9 l(m)$. The only requirements on $\tau$ are that every node has started invocation $i$ by the end of phase $\tau$ and executes the balanced counter from phase $\tau+1$ on. Thus, for every node $v$,
  \[
    E_i(v) \leq \tau + r_i(v) + 1 \leq \tau + 9 l(m) + 1
    \quad\text{and}\quad
    B_{i+1}(v) \leq \tau + 9 l(m) + 5.
  \]

  \emph{Lower bound.} Let $v \in S_{i+1}$. By \cref{S-lemma:i-only-get-ids-from-1-hop}, $v \in S_i$ or $v$ has a neighbor in $S_i$; let $w$ be $v$ in the first case and such a neighbor in the second. By claim~(2) for $i$, $B_i(w) = \tau$, and $r_i(w) = 9 l(m)$, so $E_i(w) \geq \tau + 9 l(m) + 1$; $w$ makes its last increment of invocation $i$ at the end of a phase $\geq \tau + 9 l(m) + 2$ and moves to \state{Reset-Notify} at the end of a later phase, so it is in state \state{Count} of invocation $i$ in the phases $\tau + 1, \dots, \tau + 9 l(m) + 3$; in the phases up to $\tau$, it is in state \state{Reset-Wait} after invocation $i-1$ or in an earlier state.
  If $w = v$, then $B_{i+1}(v) \geq E_i(v) + 4 \geq \tau + 9 l(m) + 5$. Otherwise, $v$ is not in state \state{Reset-Notify} after invocation $i$ in a phase $P \leq \tau$, since $\mathit{pos}(w,P) \leq 3i-4$ there and $\mathit{pos}(v,P) \leq \mathit{pos}(w,P) + 1 < 3i-2$ (\cref{S-lemma:d-positions}). So $v$ moves from \state{Reset-Notify} to \state{Reset-Wait} after invocation $i$ only at the end of a phase $P > \tau$ in which no neighbor is in state \state{Count}, i.e., of a phase $\geq \tau + 9 l(m) + 4$, and it moves to \state{Count} at the end of a later phase; again $B_{i+1}(v) \geq \tau + 9 l(m) + 5$.

  Hence all nodes in $S_{i+1}$ start invocation $i+1$ at the end of the same phase $t_{i+1} = t_i + 9 l(m) + 5$, and every node starts it by then; this establishes claim~(1) for $i$ (with equality) and claims~(2) and~(3) for $i+1$.
  In particular, $t_i = (i-1)(9 l(m) + 5)$, and the $D$-th invocation terminates at every node $v$ by phase $E_D(v) \leq t_D + 9 l(m) + 1 \leq D (9 l(m) + 5)$.
  Since $l(m) \in O(\log n)$, this establishes the theorem.
\end{proof}

\section{Analysis of \texttt{Quiescent-LE}}
\label{S-sec:analysis-quiescent}

For the analysis, we use the same notation as in the \Quiescent algorithm, parametrized by node and phase, to refer to a variable's value in phase $p$.
Namely, we denote by $\lastrole(u,p)$, $\lastin(u,p)$, and $\lastout(u,p)$ the three corresponding values for node $u$ after the first slot of phase $p$, and by $depth_p(u)$ the value of $depth(u)$ at the beginning of phase $p$.
The node $u$ is \emph{active} in phase $p$ if $\lastrole(u,p) = active$.
For a node $u$, we further denote by $\sigma_i(u)$ the state of \Campaigning stored in variable $\sigma$ at $u$ after the $i$-th invocation of \Campaigning has terminated for $u$.
If $var$ is a variable in $\sigma_i(u)$, then we write $var^{\sigma_i(u)}$ to denote the value of that variable in $\sigma_i(u)$.

For a node $c$, we call the nodes $v \in V$ with $\lastout(v,p) = \id(c)$ the \emph{followers} of $c$ in phase $p$.
The \emph{coalition} of $c$ in phase $p$ is the set $C(c,p) = \{ v \in V \mid v$ is a follower of $c$ in phase $p\}$.
Observe that every node is a member of exactly one coalition, and that at the beginning of the leader election algorithm the coalitions are exactly all singleton sets $\{u\}$ where $u \in V$.
In the continued execution defined below, there is only the grand coalition $V$ once all nodes have finished $D$ invocations of \Campaigning (trivially for $n=1$, and by \cref{S-lemma:seq-campaigning-correct,S-lemma:d-display} for $n\geq2$).
Let $z \in V$ be the eventually elected leader node, i.e., $\id(z) > \id(u)$ for all $u \in V \setminus \{z\}$.

Our analysis shows that two adjacent active nodes always belong to the same coalition (\cref{S-lemma:d-ab}), that the depth of an active follower matches its position on a path from its leader (\cref{S-lemma:d-depth-parent}), and that therefore, as long as there is more than one coalition, every active candidate receives up channel beeps (\cref{S-lemma:d-never-silent,S-lemma:d-z-never-silent}).

For a node $u$ and $i \geq 1$, denote by $B_i(u)$ the phase of the balanced execution at the end of which $u$ starts the $i$-th invocation of \Campaigning (leaves \state{Reset-Wait}, or phase~$0$ for $i = 1$), and by $E_i(u)$ the phase of the balanced execution in which the $i$-th invocation of \Campaigning terminates at $u$, i.e., in which the reception of its last simulated round is fixed ($counter(u)$ reaches $r+1$, where $r$ is the number of rounds that $u$ simulates in this invocation).
Phases of the balanced execution consist of nine rounds of \Restless, and each round of \Restless is one phase of \Quiescent, executed in its first slot (\cref{M-fig:overlay-usage}).
We number the phases of \Quiescent from $1$, so that phase $P$ of the balanced execution consists of the rounds of \Restless executed in the phases $9P-8, \dots, 9P$ of \Quiescent.
Since the reception of the last simulated round is fixed at the end of phase $E_i(u)$ (\cref{M-fig:balanced-execution}), we take the $i$-th invocation to terminate at $u$ in the last of these nine rounds, i.e., in the round of \Restless executed in phase $9E_i(u)$ of \Quiescent.
In particular, nodes that terminate an invocation in the same phase of the balanced execution do so in the same phase of \Quiescent.
For a phase $p$ of \Quiescent, we say that invocation $i$ has terminated at $u$ by phase $p$ if it terminated in the round of \Restless executed in phase $p$ or in an earlier phase.
\paragraph{Conventions}
Up to \cref{S-lemma:d-z-never-silent}, we consider the \emph{continued execution} of \Quiescent, in which the nodes run \Restless and the overlay network forever and ignore the termination signal. It coincides with the actual execution up to the first phase in which some candidate initiates the termination signal, since a node terminates only after beeping in the down channel and no such beep precedes the first initiation.
A node is \emph{in state $X$ in a phase $P$ of the balanced execution} if it operates in state $X$ in $P$, i.e., beeps in the slots of state $X$ in $P$; state transitions take effect at the end of a phase (\cref{M-fig:balanced-counter}). A phase $t$ of \Quiescent \emph{belongs to} the phase of the balanced execution that contains the round of \Restless executed in $t$; rules (R1) and (D) refer to the state in that phase.
For a node $u$ and $i \geq 1$, we write $role_i(u)$ and $out_i(u)$ for $role^{\sigma_i(u)}$ and $\id_\text{out}^{\sigma_i(u)}$, and $out_0(u) = \id(u)$. The input of invocation $i$ at $u$ is $out_{i-1}(u)$. By the proof of \cref{S-cor:balanced-execution-intermediate-results}, the entire final state $\sigma_i(u)$ agrees with that of the synchronous execution of invocation $i$, so the lemmas of \cref{M-sec:conv-your-neighb} apply to every single invocation. We write $k_t(u)$ for the number of invocations that have terminated at $u$ by phase $t$ of \Quiescent. Let $h_t(u)$ be the index of the last invocation whose update has been applied at $u$ by the end of the first slot of phase $t$, initially~$0$.
We say that $u$ \emph{displays invocation $i$} in phase $t$ if $h_t(u)=i$. Then $\lastrole(u,t)$, $\lastin(u,t)$ and $\lastout(u,t)$ are the corresponding values in $\sigma_i(u)$ (invocation~$0$ stands for the initial values $\bot$, $\id(u)$, $\id(u)$). Different invocations may give the same three values.
Recall from \cref{M-fig:balanced-execution,M-fig:balanced-counter} that after invocation $i$ has terminated at $u$, in phase $E_i(u)$ of the balanced execution, $u$ increments its counter once more and then immediately invokes \Reset. It moves to \state{Reset-Notify}, to \state{Reset-Wait} and back to \state{Count}, each step at the end of a later phase than the previous one, and starts invocation $i+1$ at the end of phase $B_{i+1}(u)$, the last phase in which it is in state \state{Reset-Wait} after invocation $i$. In particular, $u$ is in state \state{Reset-Wait} after invocation $i$ only in phases $P$ with $E_i(u) + 4 \leq P \leq B_{i+1}(u)$, and $B_{i+1}(u) < E_{i+1}(u)$. A node in state \state{Reset-Notify} or \state{Reset-Wait} has $counter = 0$ and terminates no invocation.

\paragraph{The handshake of the balanced counter}
We use the positions $\mathit{pos}(u,P)$ of the balanced counter and \cref{S-lemma:d-positions} from \cref{S-subsec:proofs-4}. If $B_i(u) < P \leq B_{i+1}(u)$, then $\mathit{pos}(u,P) = 3(i-1)$, $3(i-1)+1$ or $3(i-1)+2$ if $u$ is in state \state{Count}, \state{Reset-Notify} or \state{Reset-Wait} in phase $P$, respectively. Thus $\mathit{pos}$ runs through \state{Count} of invocation~$1$, \state{Reset-Notify} and \state{Reset-Wait} after invocation~$1$, \state{Count} of invocation~$2$, and so on.

\begin{lemma}
  \label{S-lemma:d-waiting}
  Let $u$ be in state \state{Reset-Wait} after invocation $a$ in a phase $P$ of the balanced execution, and let $w$ be a neighbor of $u$.
  \begin{tightenumerate}
  \item In phase $P$, $w$ is in state \state{Reset-Notify} or \state{Reset-Wait} after invocation $a$, or in state \state{Count} of invocation $a+1$; in every round of phase $P$, exactly $a$ invocations have terminated at $w$.
  \item If $P = B_{a+1}(u)$, i.e., $u$ leaves \state{Reset-Wait} at the end of $P$, then $w$ is in state \state{Reset-Wait} after invocation $a$ in phase $P$ or in an earlier phase.
  \end{tightenumerate}
\end{lemma}

\begin{proof}[Proof of Lemma \ref{S-lemma:d-waiting}]
  (1) We have $\mathit{pos}(u,P) = 3a-1$, so $\mathit{pos}(w,P) \in \{3a-2, 3a-1, 3a\}$ by \cref{S-lemma:d-positions}, which gives the states. A node invokes \Reset after invocation $a$ only after invocation $a$ has terminated, so invocations $1, \dots, a$ have terminated at $w$ before phase $P$, and a node in \state{Reset-Notify} or \state{Reset-Wait} terminates no invocation.
  Suppose that $w$ is in state \state{Count} of invocation $a+1$ in phase $P$, and let $P_1 < P$ be the phase at the end of which it left \state{Reset-Wait}. In phase $P_1$, $\mathit{pos}(w,P_1) = 3a-1$ and $u$ was not in \state{Reset-Notify}, so $\mathit{pos}(u,P_1) \in \{3a-1, 3a\}$; as positions never decrease and $\mathit{pos}(u,P) = 3a-1$, $u$ is in state \state{Reset-Wait} in all phases $P_1, \dots, P$, with $counter(u) = 0$, so it beeps in slot~$0$ in each of them. The node $w$ starts invocation $a+1$ with $counter = 0$, and it increments its counter from $1$ to $2$ only at the end of a phase in which it receives no beep in slot~$0$; so $counter(w) \leq 1$ up to the end of phase $P$. Invocation $a+1$ terminates at $w$ only when its counter reaches $r+1 \geq 2$, where $r \geq 1$ is the number of rounds that $w$ simulates in it; so it has not terminated at $w$ by the end of phase $P$.
  (2) The node $u$ leaves \state{Reset-Wait} at the end of $P$ only if no neighbor is in \state{Reset-Notify} in phase $P$ (\cref{M-fig:balanced-counter}). So, by (1), $w$ is in \state{Reset-Wait} after invocation $a$ in phase $P$, or in \state{Count} of invocation $a+1$, which it entered from \state{Reset-Wait} after invocation $a$ at the end of an earlier phase.
\end{proof}

\paragraph{What a node displays}

\begin{lemma}
  \label{S-lemma:d-display}
  Let $u$ be a node, $t$ a phase of \Quiescent, and $k = k_t(u)$.
  \begin{tightenumerate}
  \item Either $u$ displays invocation $k$ in phase $t$, or invocation $k$ is \emph{postponed} at $u$ in phase $t$. In the latter case, $k \geq 1$, $role_k(u) = active$, $u$ displays invocation $k-1$, $\lastrole(u,t) \not= active$, and $u$ has been in state \state{Reset-Wait} after invocation $k$ in no phase of the balanced execution up to the one to which $t$ belongs.
  \item $\lastout(u,t) = out_k(u)$.
  \item If $\lastrole(u,t) = active$, then $u$ displays invocation $k$, and $role_k(u) = active$.
  \item If $u$ is in state \state{Reset-Wait} after invocation $k$ in the phase of the balanced execution to which $t$ belongs, or was in it in an earlier phase, then $u$ displays invocation $k$ in phase $t$.
  \item The index $h_t(u)$ of the displayed invocation never decreases.
  \item The values of $\lastrole$, $\lastin$ and $\lastout$ of all nodes in all phases are determined by the balanced execution of \Restless; they do not depend on the overlay network.
  \end{tightenumerate}
\end{lemma}

\begin{proof}[Proof of Lemma \ref{S-lemma:d-display}]
  For $k=0$ the initial values are still displayed. For $k\geq 1$, by rule (D), the update for invocation $k$ is made when invocation $k$ terminates, unless $role_k(u) = active$ and $\lastrole(u) \not= active$ at the beginning of the phase of \Quiescent in which invocation $k$ terminates. In that case it is made in the first phase of \Quiescent that belongs to a phase of the balanced execution in which $u$ is in state \state{Reset-Wait} after invocation $k$. This is before the next invocation terminates, since $B_{k+1}(u) < E_{k+1}(u)$. Hence $h_t(u)=k$ unless an update is pending, in which case $h_t(u)=k-1$ and $\lastrole(u,t)\not=active$. This gives (1) and (4), and (5) follows since the updates are applied in order.
  (2) If invocation $k$ is postponed, then $role_k(u) = active$, so $out_k(u)$ equals the input $out_{k-1}(u)$ of invocation $k$ (\cref{S-lemma:only-passive gets bigger}), which $u$ displays as $\lastout$. (3) follows from (1). (6) The decisions of rule (D) depend only on the results of the invocations and on the state of the balanced counter. In particular, $\lastin(u,t)=out_{i-1}(u)$ for $i=h_t(u)\geq1$, and $\lastin(u,t)=\id(u)$ for $h_t(u)=0$.
\end{proof}

\begin{lemma}
  \label{S-lemma:d-ab}
  In every phase $t$ of the continued execution, two adjacent active nodes belong to the same coalition, i.e., they display the same $\lastout$.
\end{lemma}

\begin{proof}[Proof of Lemma \ref{S-lemma:d-ab}]
  Let $u$ and $v$ be neighbors that are active in phase $t$, and let $P$ be the phase of the balanced execution to which $t$ belongs.
  First, $|k_t(u) - k_t(v)| \leq 1$: in every round of phase $P$, a node in state \state{Count} of invocation $i$ has terminated $i-1$ or $i$ invocations, and a node in state \state{Reset-Notify} or \state{Reset-Wait} after invocation $i$ has terminated exactly $i$; by \cref{S-lemma:d-positions}, the positions of $u$ and $v$ in phase $P$ differ by at most one, and for any two positions that differ by at most one these numbers differ by at most one.
  Let w.l.o.g.\ $k = k_t(u)$ and $k_t(v) \in \{k, k+1\}$. By \cref{S-lemma:d-display}~(3), $u$ and $v$ display the invocations $k_t(u)$ and $k_t(v)$, which they finished in the active role, and their $\lastout$ values are the outputs of these invocations.
  If $k_t(v) = k$, then $u$ and $v$ are adjacent and both finished invocation $k$ in the active role, so $out_k(u) = out_k(v)$ by \cref{S-corr:different-id-not-both-active}.
  Let $k_t(v) = k+1$, and let $t' \leq t$ be the phase in which invocation $k+1$ terminates at $v$; then $t' \geq 1$, since no invocation has terminated by phase~$0$.
  If $\lastrole(v,t'-1) = active$, then by \cref{S-lemma:d-display}~(3) for phase $t'-1$, in which $k_{t'-1}(v) = k$, $v$ finished invocation $k$ in the active role. Then $out_k(v) = out_k(u)$ as before, and $out_{k+1}(v) = out_k(v)$ (\cref{S-lemma:only-passive gets bigger}), so $\lastout(v,t) = \lastout(u,t)$.
  Otherwise, invocation $k+1$ is postponed at $v$ from phase $t'$ on, and since $v$ displays it in phase $t$, $v$ was in state \state{Reset-Wait} after invocation $k+1$ in some phase $P_0 \leq P$ of the balanced execution by rule (D). By \cref{S-lemma:d-waiting}~(1), $k+1$ invocations had terminated at $u$ in the rounds of phase $P_0$, so $k_t(u) \geq k+1$, a contradiction.
\end{proof}

\begin{lemma}
  \label{S-lemma:d-stable}
  \begin{tightenumerate}
  \item If $c$ is a candidate in phase $t$, then it has neither displayed the passive role nor invoked \JoinMyParent in any phase up to and including $t$, and $depth_t(c) = 0$.
  \item If a node $u$ is active in phases $t$ and $t+1$, then $\lastout(u,t+1) = \lastout(u,t)$ and $depth_{t+1}(u) = depth_t(u)$.
  \end{tightenumerate}
\end{lemma}

\begin{proof}[Proof of Lemma \ref{S-lemma:d-stable}]
  (1) A node that finishes an invocation in the passive role outputs an identifier larger than its input, and outputs never decrease (\cref{S-corr:not-smaller}); by \cref{S-lemma:d-display}~(2), $\lastout(c,t) = out_{k_t(c)}(c) = \id(c)$ in a phase $t$ in which $c$ is a candidate, so $c$ has finished no invocation in the passive role by then and displays none. Hence $c$ has not invoked \JoinMyParent through phase $t$, and its depth has kept its initial value~$0$.
  (2) By \cref{S-lemma:d-display}~(3), $u$ displays invocations $k_t(u)$ and $k_{t+1}(u) \in \{k_t(u), k_t(u)+1\}$, both finished in the active role; if they differ, $out_{k_t(u)+1}(u) = out_{k_t(u)}(u)$ by \cref{S-lemma:only-passive gets bigger}. The depth changes only at the end of a phase in which $u$ invokes \JoinMyParent, which it does not do in phase $t$, as it is active.
\end{proof}

\paragraph{Joining under rules (R1) and (D)}
For a node $x$ that finishes invocation $a$ in the passive role, let $W_x(a)$ be the set of neighbors of $x$ that finish invocation $a$ in the active role, and let $P^*_x(a) = B_{a+1}(x)$ be the last phase of the balanced execution in which $x$ is in state \state{Reset-Wait} after invocation $a$; it exists, as every node starts every invocation (see the proof of \cref{S-theorem:seq-campaigning-runtime}).

\begin{lemma}
  \label{S-lemma:d-join}
  Let $x$ be a node that finishes invocation $a \geq 1$ in the passive role.
  \begin{tightenumerate}
  \item $W_x(a) \not= \emptyset$, and every node of $W_x(a)$ starts invocation $a$ with the identifier $out_a(x)$.
  \item In every phase of \Quiescent that belongs to $P^*_x(a)$, the node $x$ displays invocation $a$ and invokes \JoinMyParent, every neighbor of $x$ displays invocation $a$, and $x$ receives control beeps exactly in the slots $depth(w)$, $w \in W_x(a)$; this set of slots is the same in all these phases, and we denote it by $S_x(a)$.
  \item From the end of the last phase of \Quiescent that belongs to $P^*_x(a)$ until the first phase in which $x$ displays an invocation $b > a$ that it finished in the passive role, $depth(x) \equiv \min S_x(a) + 1 \pmod 3$.
  \end{tightenumerate}
\end{lemma}

\begin{proof}[Proof of Lemma \ref{S-lemma:d-join}]
  (1) By the proof of \cref{S-corr:not-smaller}, $x$ has a neighbor that is active at the end of \highestid; all such neighbors hold the same campaigning-identifier at the beginning of \transmitid, which $x$ outputs (\cref{S-lemma:smaller required}). No node changes its role in \transmitid, so these neighbors form $W_x(a)$, and as they are not passive, they started invocation $a$ with that identifier (\cref{S-lemma:only-passive gets bigger}).
  (2) In the phases of $P^*_x(a)$, exactly $a$ invocations have terminated at $x$, and $x$ displays invocation $a$ (\cref{S-lemma:d-display}~(4)), in the passive role; as its counter is in state \state{Reset-Wait}, it invokes \JoinMyParent. Let $w$ be a neighbor of $x$. By \cref{S-lemma:d-waiting}, exactly $a$ invocations have terminated at $w$ in every round of $P^*_x(a)$, and $w$ is in state \state{Reset-Wait} after invocation $a$ in $P^*_x(a)$ or was in it earlier; so $w$ displays invocation $a$ (\cref{S-lemma:d-display}~(4)). A node beeps in a control slot only in \JoinMyChildren, i.e., if it is active, and then in slot $depth$; so $w$ beeps in a control slot if and only if $w \in W_x(a)$, and then in slot $depth(w)$. A node of $W_x(a)$ is active in all these phases, so its depth does not change between them (\cref{S-lemma:d-stable}~(2)).
  (3) By (2) and \cref{M-fig:overlay-network}, $x$ sets $depth \gets \min S_x(a) + 1 \pmod 3$ at the end of each phase that belongs to $P^*_x(a)$. It changes its depth only at the end of phases in which it invokes \JoinMyParent, i.e., in which it displays the passive role and its counter is in state \state{Reset-Wait}. After $P^*_x(a)$, $x$ is in state \state{Reset-Wait} again only after invocation $a+1$ or a later invocation $b$, and then it displays invocation $b$ (\cref{S-lemma:d-display}~(4)); it invokes \JoinMyParent there only if it finished invocation $b$ in the passive role. So $x$ does not change its depth before the first phase in which it displays such an invocation.
\end{proof}

\noindent For a node $x \not= c$ that finishes an invocation in the passive role with output $\id(c)$, this invocation is unique, as outputs never decrease and passive outputs are larger than inputs (\cref{S-corr:not-smaller}); we denote it by $a_c(x)$.

\begin{lemma}
  \label{S-lemma:d-depth-parent}
  Let $c$ be a node and $x \not= c$ a node that finishes invocation $a = a_c(x)$ in the passive role with output $\id(c)$. Let $\pi(x)$ be a node of $W_x(a)$ with $depth(\pi(x)) \equiv \min S_x(a) \pmod 3$ in the phases of part~(2) of \cref{S-lemma:d-join}.
  Then $\pi(x) = c$, or $\pi(x) \not= c$ and $a_c(\pi(x)) < a$.
  Repeating, $x = w_\lambda, w_{\lambda-1} = \pi(w_\lambda), \dots, w_0 = c$ is a path in $G$, the \emph{depth-parent path} of $x$, and for $1 \leq j \leq \lambda$ and every phase $\tau$ in which $w_j$ displays an invocation that it finished in the active or inactive role with output $\id(c)$, $depth_\tau(w_j) \equiv j \pmod 3$.
\end{lemma}

\begin{proof}[Proof of Lemma \ref{S-lemma:d-depth-parent}]
  By \cref{S-lemma:d-join}~(1), $\pi(x)$ starts invocation $a$ with $\id(c)$. If $\pi(x) \not= c$, its input to invocation~$1$ is $\id(\pi(x)) \not= \id(c)$, so an earlier invocation $a' < a$ changed its campaigning-identifier to $\id(c)$; there $\pi(x)$ was passive (\cref{S-lemma:only-passive gets bigger}), and $a' = a_c(\pi(x))$. Since $a_c$ strictly decreases along $\pi$, the sequence reaches $c$ and consists of distinct nodes; consecutive nodes are adjacent.

  We show the depth statement by induction on $a_c(w_j)$. Let $w = w_j$, $a = a_c(w)$ and $\pi = \pi(w) = w_{j-1}$, and let $\tau$ be a phase in which $w$ displays an invocation $b$ that it finished in the active or inactive role with output $\id(c)$.
  Outputs never decrease and $out_{a-1}(w) < out_a(w) = \id(c)$ (\cref{S-corr:not-smaller}), so $b > a$, and $w$ finished all invocations $a+1, \dots, b$ with input and output $\id(c)$, i.e., not in the passive role (\cref{S-corr:not-smaller}).
  Let $\tau$ belong to phase $P$ of the balanced execution. Since $h_\tau(w)=b$, invocation $b$ has terminated by phase $\tau$, so $P\geq E_b(w)\geq E_{a+1}(w)>B_{a+1}(w)=P^*_w(a)$. Also, $h_t(w)\leq b$ for all $t\leq\tau$ (\cref{S-lemma:d-display}~(5)). By \cref{S-lemma:d-join}~(3), $depth_\tau(w) \equiv \min S_w(a) + 1 \equiv depth(\pi) + 1$, where $depth(\pi)$ is taken in the phases of part~(2) of \cref{S-lemma:d-join} for $w$ and $a$.
  In these phases, $\pi$ displays invocation $a$ (\cref{S-lemma:d-join}~(2)), which it finished in the active role with output $\id(c)$.
  If $\pi = c$, then $c$ is a candidate in these phases, so $depth(\pi) = 0$ (\cref{S-lemma:d-stable}~(1)) and $j = 1$.
  Otherwise, $a_c(\pi) < a$, and the induction hypothesis gives $depth(\pi) \equiv j-1$ in these phases.
  In both cases, $depth_\tau(w) \equiv j$.
\end{proof}

\paragraph{No active candidate other than $z$ is ever silent}
We call a candidate \emph{silent} in a phase if it is active and receives no beep in its up channel slot in that phase. It may itself beep in a different slot. We use phase~$0$ for the initial values, when no node is active.

\begin{lemma}
  \label{S-lemma:d-never-silent}
  Let $c$ be a candidate that is active in a phase $T$ of the continued execution, and assume that some node is not an active follower of $c$ in any phase $\tau \leq T$. Then $c$ receives a beep in its up channel slot in phase $T$. In particular, this holds for every active candidate $c \not= z$.
\end{lemma}

\begin{proof}[Proof of Lemma \ref{S-lemma:d-never-silent}]
  \emph{The path.} Let $F$ be the set consisting of $c$ and of all nodes that are active followers of $c$ in some phase $\tau \leq T$. By assumption, $F \not= V$. If $c \not= z$, the assumption always holds for the node $z$, as $\lastout(z) = \id(z)$ in every phase (outputs never decrease, and every campaigning-identifier is the identifier of some node, \cref{S-corr:not-smaller,S-lemma:i-only-get-ids-from-1-hop}). As $G$ is connected, there is an edge $\{w,v\}$ with $w \in F$ and $v \notin F$.
  If $w \not= c$, then $w$ is active with $\lastout = \id(c)$ in a phase $\tau_w \leq T$; it displays an invocation $b$ with $out_b(w) = \id(c) \not= \id(w)$, so $a = a_c(w)$ exists, and $b > a$ as in the proof of \cref{S-lemma:d-depth-parent}. Let $c = w_0, \dots, w_\lambda = w$ be its depth-parent path (\cref{S-lemma:d-depth-parent}); if $w = c$, let $\lambda = 0$.
  Every node $w_{j-1}$, $1 \leq j \leq \lambda$, is active with $\lastout = \id(c)$ in the phases of part~(2) of \cref{S-lemma:d-join} for $w_j$ and $a_c(w_j)$, and these phases precede every phase in which $w_j$ displays an invocation after $a_c(w_j)$ (proof of \cref{S-lemma:d-depth-parent}); by induction from $j = \lambda$ down to $j = 1$, they precede $\tau_w \leq T$, so $w_{j-1} \in F$. Hence $v \notin \{w_0, \dots, w_\lambda\}$, and $P = v_0, \dots, v_L$, with $v_i = w_i$ for $i \leq \lambda$, $v_L = v$ and $L = \lambda + 1 \geq 1$, is a path in $G$ with $v_0 = c$. It satisfies:
  \begin{tightenumerate}
  \item[(P1)] for $1 \leq i \leq L-1$ and every phase $\tau$: if $v_i$ is active with $\lastout(v_i,\tau) = \id(c)$, then $depth_\tau(v_i) \equiv i \pmod 3$;
  \item[(P2)] $v_L$ is not active with $\lastout = \id(c)$ in any phase $\tau \leq T$.
  \end{tightenumerate}
  (P1) holds by \cref{S-lemma:d-display}~(3) and \cref{S-lemma:d-depth-parent}, and (P2) since $v_L \notin F$.

  \emph{The beep.} Let $i^*$ be the smallest $i \in [1, L]$ such that $T - i < 0$, or $v_i$ is not active in phase $T-i$, or $v_i$ is not active in phase $T-i+1$; let $i^* = L+1$ if there is no such $i$.

  \emph{Claim 1: for $1 \leq i < i^*$, we have $i \leq L-1$, and $v_i$ is active with $\lastout = \id(c)$ and $depth \equiv i \pmod 3$ in phases $T-i$ and $T-i+1$.}
  By induction on $i$. The node $v_{i-1}$ is active with $\lastout = \id(c)$ in phase $T-i+1$: for $i = 1$ it is $c$ in phase $T$, and for $i \geq 2$ this is the claim for $i-1$. As $v_i$ is active in phase $T-i+1$ as well, \cref{S-lemma:d-ab} gives $\lastout(v_i, T-i+1) = \id(c)$, and \cref{S-lemma:d-stable}~(2) gives the same $\lastout$ and the same depth in phase $T-i$. As $T-i+1 \leq T$, $v_i \in F$, so $i \not= L$ by (P2), and (P1) gives $depth \equiv i$.

  \emph{Claim 2: $i^* \leq L$, and $T - i^* + 1 \geq 1$.} The first part follows from Claim~1. For the second part, $v_{i^*-1}$ is active in phase $T-i^*+1$, by assumption for $i^* = 1$ (it is $c$ in phase $T$) and by Claim~1 for $i^* \geq 2$, and no node is active in phase~$0$.

  \emph{Claim 3: $v_{i^*}$ beeps in up channel slot $i^* \bmod 3$ in phase $T-i^*+1$.}
  If $v_{i^*}$ is not active in phase $T-i^*+1$, it beeps in all three up channel slots.
  Otherwise, by the choice of $i^*$, $v_{i^*}$ is not active in phase $T-i^*$: it turns active in phase $T-i^*+1$. In this phase, $v_{i^*-1}$ is active with $\lastout = \id(c)$ (it is $c$ if $i^* = 1$, and by Claim~1 otherwise), so $\lastout(v_{i^*}, T-i^*+1) = \id(c)$ by \cref{S-lemma:d-ab}. Then $v_{i^*} \in F$, so $i^* \not= L$ by (P2), and $depth_{T-i^*+1}(v_{i^*}) \equiv i^*$ by (P1). By rule (M1), $v_{i^*}$ beeps in up channel slot $depth$ in the first phase in which it is active after a phase in which it was not.

  \emph{Claim 4: for $j = i^*, i^*-1, \dots, 1$, $v_j$ beeps in up channel slot $j \bmod 3$ in phase $T-j+1$.}
  The case $j = i^*$ is Claim~3. Let $1 \leq j < i^*$ and assume the claim for $j+1$, i.e., $v_{j+1}$ beeps in up channel slot $(j+1) \bmod 3$ in phase $T-j$. By Claim~1, $v_j$ is active in phase $T-j$ with $depth \equiv j$, so it listens in up channel slot $(j+1) \bmod 3$; it does not beep in that slot, as an active node beeps in the up channel only in slot $depth$ (also under (M1)); so it receives the beep. By Claim~1, $v_j$ is active in phase $T-j+1$ with the same depth, so it relays the beep in up channel slot $j \bmod 3$ (\cref{M-fig:overlay-network}).

  For $j = 1$, $v_1$ beeps in up channel slot~$1$ in phase $T$. The candidate $c$ is active in phase $T$ with $depth(c) = 0$ (\cref{S-lemma:d-stable}~(1)), so it listens in up channel slot~$1$, does not beep in it, and receives the beep.
\end{proof}

The identifier of $z$ spreads by exactly one hop per invocation of \Campaigning.
We write $d(z,v)$ for the hop distance between $z$ and $v$ in $G$.

\begin{lemma}
  \label{S-lemma:z-wave}
  Let $j \geq 1$. A node $v$ starts the $j$-th invocation of \Campaigning with campaigning-identifier $\id(z)$ if and only if $d(z,v) \leq j-1$.
  Every such node finishes the $j$-th invocation in the active role, and every node $v$ with $d(z,v) = j$ finishes it in the passive role with $\id_{out}(v) = \id(z)$.
\end{lemma}

\begin{proof}[Proof of Lemma \ref{S-lemma:z-wave}]
  By the proof of \cref{S-cor:balanced-execution-intermediate-results}, the roles and outputs of the invocations are those of the synchronous executions of \Campaigning, so we argue about these.
  We use induction on $j$. For $j = 1$, every node starts with its own identifier, and identifiers are unique.
  Let $j \geq 1$ and assume that exactly the nodes $v$ with $d(z,v) \leq j-1$ start invocation $j$ with $\id(z)$.
  No node holds a campaigning-identifier larger than $\id(z)$ (\cref{S-lemma:i-only-get-ids-from-1-hop}), so every such node finishes in the active role by \cref{S-lemma:3-hop-so-gross-ich-aktiv}, keeps $\id(z)$ by \cref{S-lemma:only-passive gets bigger}, and all its neighbors output $\id(z)$ by \cref{S-lemma:3-hop-so-gross}.
  A node $v$ with $d(z,v) = j$ thus outputs $\id(z)$, which differs from the identifier it started with; by \cref{S-lemma:only-passive gets bigger}, it finishes in the passive role.
  A node $v$ with $d(z,v) \geq j+1$ has no neighbor that started with $\id(z)$, so by \cref{S-lemma:i-only-get-ids-from-1-hop} it does not output $\id(z)$.
  Hence exactly the nodes $v$ with $d(z,v) \leq j$ start invocation $j+1$ with $\id(z)$.
\end{proof}

Together with claims~(1) and~(2) in the proof of \cref{S-theorem:seq-campaigning-runtime}, \cref{S-lemma:z-wave} shows that the nodes that start invocation $i$ with $\id(z)$ run that invocation in lockstep.
In particular, $S_i = \{v \mid d(z,v) \leq i-1\}$ for the sets $S_i$ of that proof.
Let $\ell = l(m)$ be the length of $\id(z)$, and recall the phases $B_i(v)$ and $E_i(v)$ defined above.
Since the counter of a node increases by at most one per phase, a node that simulates $r$ rounds in invocation $i$ has $E_i(v) \geq B_i(v) + r + 1$, and since at least one further increment and the three phases of \Reset follow, $B_{i+1}(v) \geq E_i(v) + 4$.

\begin{lemma}
  \label{S-lemma:z-lockstep}
  Let $i \geq 1$ and let $v$ be a node with $d(z,v) \leq i-1$. Then $B_i(v) = t_i$ and $E_i(v) = t_i + 9\ell + 1$.
\end{lemma}

\begin{proof}[Proof of Lemma \ref{S-lemma:z-lockstep}]
  By \cref{S-lemma:z-wave}, $v \in S_i$, so $B_i(v) = t_i$ by claim~\ref{S-claim:si} in the proof of \cref{S-theorem:seq-campaigning-runtime}.
  Also by \cref{S-lemma:z-wave}, $v$ finishes invocation $i$ in the active role with $l_{out}(v) = \ell$, so it simulates $9\ell$ rounds by \cref{S-cor:runtime-is-lout}~(3). Hence $E_i(v) \geq t_i + 9\ell + 1$.
  Since $d(z,v) \leq i$, also $v \in S_{i+1}$, so $B_{i+1}(v) = t_{i+1} \leq t_i + 9\ell + 5$ by claim~\ref{S-claim:ti}; with $B_{i+1}(v) \geq E_i(v) + 4$ we get $E_i(v) \leq t_i + 9\ell + 1$.
\end{proof}

\paragraph{The candidate $z$}
Let $\ell$ be the length of $\id(z)$, let $e = \max_v d(z,v)$, and recall $t_k$ from the proof of \cref{S-theorem:seq-campaigning-runtime} and $T_k = t_k + 9\ell + 1$, the phase of the balanced execution in which invocation $k$ terminates at every node $v$ with $d(z,v) \leq k-1$ (\cref{S-lemma:z-lockstep}); by the proof of that lemma, $t_{k+1} = T_k + 4$. We assume $n \geq 2$, so $e \geq 1$. For $k \geq 1$, let $J_k$ be the set of phases of \Quiescent that belong to the phases $T_k + 4, \dots, T_{k+1} + 3$ of the balanced execution; the sets $J_1, J_2, \dots$ are non-empty and follow each other without gaps.

\begin{lemma}
  \label{S-lemma:d-z}
  \begin{tightenumerate}
  \item Let $k \geq 1$. Every node $v$ with $d(z,v) \leq k-1$ is in state \state{Reset-Wait} after invocation $k$ in phase $T_k + 4$ of the balanced execution and in no other phase; every node $v$ with $d(z,v) = k$ has $E_k(v) \leq T_k$.
  \item Every node $v$ with $d = d(z,v) \geq 1$ has $depth(v) \equiv d \pmod 3$ in every phase after the phases that belong to phase $t_{d+1}$ of the balanced execution.
  \item Let $1 \leq k \leq e$ and $\tau \in J_k$. Every node $v$ with $d(z,v) \leq k-1$ is active in phase $\tau$, with $\lastout(v,\tau) = \id(z)$ and $depth_\tau(v) \equiv d(z,v) \pmod 3$; every node $v$ with $d(z,v) = k$ displays the passive role in phase $\tau$.
  \item In every phase from the first phase of $J_{e+1}$ on, every node $v$ is active with $\lastout = \id(z)$ and $depth \equiv d(z,v) \pmod 3$. The node $z$ is not active in any phase before $J_1$.
  \end{tightenumerate}
\end{lemma}

\begin{proof}[Proof of Lemma \ref{S-lemma:d-z}]
  (1) If $d(z,v) \leq k-1$, then $E_k(v) = T_k$ and, as $d(z,v) \leq k$, $B_{k+1}(v) = t_{k+1} = T_k + 4$ (\cref{S-lemma:z-lockstep}); since $v$ is in state \state{Reset-Wait} after invocation $k$ only in phases $P$ with $E_k(v) + 4 \leq P \leq B_{k+1}(v)$ (conventions above), this is phase $T_k + 4$. If $d(z,v) = k$, then $v$ starts invocation $k+1$ with $\id(z)$ (\cref{S-lemma:z-wave}), so $B_{k+1}(v) = t_{k+1}$ by claim~\ref{S-claim:si} in the proof of \cref{S-theorem:seq-campaigning-runtime}, and $E_k(v) \leq B_{k+1}(v) - 4 = T_k$.

  (2) By induction on $d$. By \cref{S-lemma:z-wave}, $v$ finishes invocation $d$ in the passive role with output $\id(z)$, and all later invocations in the active role. By \cref{S-lemma:d-join}~(1) and \cref{S-lemma:z-wave}, every node $w \in W_v(d)$ starts invocation $d$ with $\id(z)$, so $d(z,w) \leq d-1$, i.e., $d(z,w) = d-1$. In the phases of $P^*_v(d) = B_{d+1}(v) = t_{d+1}$ (\cref{S-lemma:z-lockstep}), $depth(w) \equiv d-1$: for $d = 1$, $w = z$ and $depth(z) = 0$ (\cref{S-lemma:d-stable}~(1)); for $d \geq 2$ by the induction hypothesis, since $t_{d+1} > t_d$. So $S_v(d) = \{(d-1) \bmod 3\}$, and by \cref{S-lemma:d-join}~(3), $depth(v) \equiv d$ from the end of these phases on, as $v$ finishes no later invocation in the passive role.

  (3) Let $P$ be the phase of the balanced execution to which $\tau$ belongs; $T_k + 4 \leq P \leq T_{k+1} + 3$.
  Let $d = d(z,v) \leq k-1$. By \cref{S-lemma:z-wave}, $v$ finishes invocations $d+1, d+2, \dots$ in the active role with output $\id(z)$, and invocation $d$ in the passive role if $d \geq 1$. Invocation $d+1$ terminates at $v$ in phase $T_{d+1}$ and is postponed at most until phase $T_{d+1} + 4 \leq P$ of the balanced execution, in which $v$ is in state \state{Reset-Wait} after it (part~(1) with $d \leq (d+1)-1$). From then on, $v$ is active, and as $\lastrole(v) = active$ whenever a later invocation terminates, it stays active, with $\lastout = \id(z)$ (\cref{S-lemma:d-display}). Its depth is $0$ if $v = z$ (\cref{S-lemma:d-stable}~(1)), and $\equiv d$ by part~(2) otherwise, since $P \geq T_{d+1}+4 > t_{d+1}$.
  Let $d(z,v) = k$. Invocation $k$ terminates at $v$ in phase $E_k(v) \leq T_k < P$ (part~(1)) in the passive role (\cref{S-lemma:z-wave}), so it is displayed at once. Invocation $k+1$ terminates at $v$ in phase $T_{k+1}$ (\cref{S-lemma:z-lockstep}) in the active role, while $v$ displays the passive role, so it is postponed until phase $T_{k+1} + 4 > P$, the only phase in which $v$ is in \state{Reset-Wait} after it (part~(1)). So $v$ displays invocation $k$, in the passive role, in phase $\tau$.

  (4) The first statement follows as the first case of~(3), for $k = e+1$ and all $v$, as that case uses only $P \geq T_k + 4$. The node $z$ finishes invocation~$1$ in the active role while $\lastrole(z) = \bot$, so this invocation is postponed until the first phase of $J_1$, which belongs to phase $T_1 + 4$ of the balanced execution.
\end{proof}

\begin{lemma}
  \label{S-lemma:d-z-never-silent}
  In every phase $t \in J_1 \cup \dots \cup J_e$ of the continued execution, $z$ receives a beep in its up channel slot.
\end{lemma}

\begin{proof}[Proof of Lemma \ref{S-lemma:d-z-never-silent}]
  Let $v$ be a node with $d(z,v) = e$. By \cref{S-lemma:z-wave}, invocation $e+1$ is the first one that $v$ finishes in the active role with output $\id(z)$. In the phases of $J_e$, $v$ displays invocation $e$ in the passive role (proof of \cref{S-lemma:d-z}~(3)). By \cref{S-lemma:d-display}~(5), $h_\tau(v)\leq e$ for every $\tau$ up to the last phase of $J_e$. Thus $v$ has never been an active follower of $z$ by that phase. By \cref{S-lemma:d-z}~(3), $z$ is an active candidate in phase $t$, so the claim follows from \cref{S-lemma:d-never-silent}.
\end{proof}

\paragraph{After the first termination}
Once nodes have terminated, they no longer beep, also not in the slots of \Restless, and the remaining nodes run \Restless without them. The following lemma shows that the remaining nodes keep their role, output and depth once all nodes are active followers of $z$ with matching depths.

\begin{lemma}
  \label{S-lemma:after-initiation}
  Let $e = \max_{v} d(z,v)$. Let $\phi$ be a phase of \Quiescent such that no node has terminated before phase $\phi$, and such that in phase $\phi$ every node $v$ is active with $\lastout(v,\phi) = \id(z)$ and $depth_\phi(v) \equiv d(z,v) \pmod 3$. Then the following holds in the actual execution.
  \begin{tightenumerate}
  \item In every phase $\tau \geq \phi$, every node $v$ that has not terminated before phase $\tau$ is active with $\lastout(v,\tau) = \id(z)$ and $depth_\tau(v) \equiv d(z,v) \pmod 3$. In particular, only $z$ can be a candidate.
  \item If $p \geq \phi$ is the first phase of the execution in which some candidate initiates the termination signal, then every node $v$ terminates after a phase $q \leq p + d(z,v) + 1$ and returns $\id(z) = \max_{u \in V} \id(u)$, and from phase $p + e + 2$ on no node beeps.
  \end{tightenumerate}
\end{lemma}

\begin{proof}[Proof of Lemma \ref{S-lemma:after-initiation}]
  A node terminates after a complete phase of \Quiescent, which contains one round of \Restless; afterwards it executes no further slot. So in a phase of the balanced execution in which a node terminates, it executes a prefix of the nine rounds of that phase and sends the beeps of \cref{M-fig:balanced-counter,M-fig:balanced-execution} in these rounds, and it sends no beep afterwards.

  \emph{The balanced execution among nodes that have not terminated.} The proofs of \cref{S-lemma:reset-wait,S-lemma:balanced-counter,S-lemma:same-reset-count,S-lemma:d-positions} use only necessary conditions for a move of either endpoint of an edge. In particular, a move that requires silence in a slot is blocked if the other endpoint beeps there. Thus the statements hold at the beginning of each phase of the balanced execution that both endpoints start, by induction over the preceding phases that both executed completely. Neither endpoint has to complete the current phase for these bounds to hold at its beginning.
  Now suppose that $v$ listens in round $r-1$ of invocation $j$ and fixes its reception in a phase $P$ of the balanced execution, i.e., increments its counter from $r$ to $r+1$ at the end of $P$. Let $w$ be a neighbor from which $v$ receives a beep in slot $((r-1) \bmod 3) + 6$ of $P$. Then $w$ executes this slot and hence also the earlier slot $((r-1) \bmod 3)$ of $P$, even if it terminates before the end of $P$. Only nodes in state \state{Count} beep in slots $6$--$8$, so $w$ is in state \state{Count} at the end of phase $P-1$, simulating invocation $j$ (\cref{S-lemma:same-reset-count}) with $counter(w,P-1) \in \{r-1, r, r+1\}$ (\cref{S-lemma:balanced-counter}); and $counter(w,P-1) \not= r-1$, since otherwise $w$ beeps in slot $((r-1) \bmod 3)$ of $P$ and $v$ does not increment its counter at the end of $P$. As in the proof of \cref{S-cor:balanced-execution-intermediate-results}, $w$ then beeps in slot $((r-1) \bmod 3) + 6$ of $P$ only if it beeps in round $r-1$ of invocation $j$, and it determined this action before phase $P$, from the input alone if $r=1$.
  \begin{itemize}
  \item[($*$)] So $v$ receives a beep in round $r-1$ of invocation $j$ only if some neighbor $w$ beeps in round $r-1$ of invocation $j$, by an action that $w$ determined before phase $P$.
  \end{itemize}

  \emph{All later invocations behave as if all nodes held $\id(z)$.} Let $U$ be the synchronous execution of \Campaigning on $G$ in which every node starts with $\id(z)$. As \Campaigning is deterministic, all nodes take the same action in every round of $U$, by induction on the rounds: in a round in which they listen, no node beeps, so no node receives a beep. In particular, every node finishes $U$ in the active role with output $\id(z)$, as $z$ does (\cref{S-lemma:3-hop-so-gross-ich-aktiv,S-lemma:only-passive gets bigger}).
  As no node has terminated before phase $\phi$, all nodes have executed \Restless through phase $\phi$ as in the continued execution. Thus the displayed values and depths agree as well. For a node $v$, let $k(v)$ be the number of invocations that have terminated at $v$ by phase $\phi$. As $v$ is active in phase $\phi$, it displays invocation $k(v)$, which it finished in the active role with output $\id(z)$ (\cref{S-lemma:d-display}~(3)). So it also started this invocation with $\id(z)$ (\cref{S-lemma:only-passive gets bigger}). While a node remains in the active role in \Campaigning, its actions depend only on its campaigning-identifier, since every reception that influences its actions also makes it passive or inactive (\cref{M-fig:algo-campaign}). Hence, $v$ took the actions of $U$ in all rounds of invocation $k(v)$.
  We show, by induction over the phases of the balanced execution, that for every node $v$ and every $j > k(v)$, if $v$ starts invocation $j$, then it starts it with $\id(z)$ and remains in the active role throughout the invocation. Every action of invocation $j$ that $v$ determines is its action in $U$, and if invocation $j$ terminates at $v$, then it does so in the active role with output $\id(z)$.
  The input of invocation $j$ at $v$ is the output of invocation $j-1$ at $v$, which is $\id(z)$ (for $j = k(v)+1$ as just shown, and for $j > k(v)+1$ by the induction hypothesis), so $v$'s action in round $0$ is its action in $U$. In the continued execution $v$ finishes invocation $k(v)+1$ in the active role (\cref{S-lemma:z-wave}). As above, this gives the claim for every prefix of that invocation already simulated by phase $\phi$ in the actual execution.
  Now let $v$ fix its reception of round $r-1$ of invocation $j$ at the end of a phase $P$ of the balanced execution that ends after phase $\phi$ (possibly the one to which $\phi$ belongs). By induction, $v$ is in the active role in invocation $j$ and its action in round $r-1$ is its action in $U$. If $v$ beeps in round $r-1$, it receives nothing. Otherwise, all nodes listen in round $r-1$ of $U$. By ($*$), $v$ receives a beep only if a neighbor $w$ beeps in round $r-1$ of invocation $j$. If $j > k(w)$, then $w$ took its action in $U$ by the induction hypothesis. If $j \leq k(w)$, then $j = k(w)$, since $k(v) < j$ and $|k(v) - k(w)| \leq 1$ (as shown at the beginning of the proof of \cref{S-lemma:d-ab}), and $w$ took its action in $U$ as well, as shown above. So $w$ does not beep in this round, and $v$'s reception is empty, as in $U$. Hence $v$ stays in the active role. It either determines its action in round $r$ as in $U$ or finishes invocation $j$ with output $\id(z)$ as in $U$. This argument does not require the remaining nodes to make progress in \Restless.

  (1) Let $\tau \geq \phi$, and let $v$ be a node that has not terminated before phase $\tau$. Every invocation that terminates at $v$ after phase $\phi$ is an invocation $j > k(v)$, so it ends in the active role with output $\id(z)$. As $v$ is active in phase $\phi$, no update is postponed at $v$ in phase $\phi$ (\cref{S-lemma:d-display}~(1)), and as long as $v$ is active, it makes the update for an invocation that terminates at $v$ at once and takes its role and output (\cref{M-fig:overlay-usage}); so $v$ is active with $\lastout = \id(z)$ in every phase of $[\phi, \tau]$. A node invokes \JoinMyParent only if $\lastrole = passive$, and its depth changes only at the end of a phase in which it invokes \JoinMyParent; so $depth_\tau(v) = depth_\phi(v) \equiv d(z,v)$. Since $\lastout(v,\tau) = \id(z)$, $v$ is a candidate if and only if $v = z$.

  (2) By~(1), only $z$ can be a candidate from phase $\phi$ on, so the termination signal is initiated by $z$, in phase $p$, and by no other node; $z$ beeps in down channel slot $depth(z) = 0$ in phase $p+1$ and terminates after phase $p+1$. Before phase $p+1$, no node beeps in the down channel, as beeps in the down channel originate only from an initiation and are relayed from there (\cref{M-fig:overlay-network}). Let $q_z=p$. For $v\not=z$, let $q_v$ be the first phase in which $v$ receives a beep in down channel slot $depth(v)-1 \pmod 3$, or $\infty$ if there is no such phase. By \cref{M-fig:overlay-usage}, $v$ terminates if and only if $q_v$ is finite, in which case it terminates after phase $q_v+1$. We show $q_v \leq p + d(z,v)$ for every node $v$, by induction on $k = d(z,v)$; the case $k = 0$ is $q_z = p$.
  Let $k \geq 1$, let $v$ be a node with $d(z,v) = k$, and let $u$ be a neighbor of $v$ with $d(z,u) = k-1$. In phase $q_u + 1 \leq p + k$, $u$ beeps in down channel slot $depth(u) \equiv k-1 \pmod 3$: for $u = z$ this is the beep of the initiation, and otherwise $u$ relays the beep that it received in phase $q_u$ (\cref{M-fig:overlay-network}); $u$ executes phase $q_u+1$, as it terminates only after it, and $depth(u) \equiv k-1$ by~(1). If $q_v \leq q_u$, we are done. Otherwise, $v$ has received no such beep by phase $q_u$, so it executes phase $q_u+1$. By~(1), it is active in this phase with $depth(v) \equiv k$, so it listens in down channel slot $k-1 \pmod 3$ and does not beep there (it beeps in the down channel only in slot $depth(v)$). Hence it receives the beep of $u$, and $q_v \leq q_u + 1 \leq p + k$.
  So every node $v$ terminates after phase $q_v + 1 \leq p + d(z,v) + 1 \leq p + e + 1$, and by~(1) it returns $\lastout = \id(z)$, which is $\max_{u \in V} \id(u)$. A node that has terminated does not beep, so from phase $p + e + 2$ on no node beeps.
\end{proof}

In the continued execution, the coalition of $z$ contains all nodes once all nodes have finished $D$ invocations of \Campaigning (\cref{S-lemma:seq-campaigning-correct,S-lemma:d-display}).
The actual execution may terminate earlier.
We now combine \cref{S-lemma:d-z,S-lemma:d-z-never-silent,S-lemma:after-initiation} with the run time bound of \cref{S-theorem:seq-campaigning-runtime}.

\begin{theorem}
  \label{S-theorem:terminate}
  The uniform algorithm \Quiescent terminates at every node, for $n \geq 2$ after $O(D \log n)$ rounds.
  Every node returns the same output $\max_{v \in V} \id(v)$.
\end{theorem}

\begin{proof}[Proof of Theorem \ref{S-theorem:terminate}]
  For $n=1$, the only node $z$ becomes active in the first \state{Reset-Wait} after invocation~$1$ (\cref{S-lemma:z-wave,S-lemma:d-display}) and receives no beep in its up channel slot, even in the phase in which it beeps by (M1). After $18$ such phases it initiates the termination signal and terminates after the next phase. Let $n\geq2$.
  In the continued execution, no active candidate other than $z$ is ever silent by \cref{S-lemma:d-never-silent}, and $z$ is silent only in phases in which every node is active with $\lastout = \id(z)$ by \cref{S-lemma:d-z-never-silent} and \cref{S-lemma:d-z}~(4), since $z$ is not active before $J_1$ and all nodes are active with $\lastout = \id(z)$ from $J_{e+1}$ on.

  \emph{Only $z$ can initiate, and only when all nodes are active with $\id(z)$.} If a candidate $c$ first initiates the termination signal in phase $p$, then $c$ is active and silent in phases $p-17,\dots,p$. By \cref{S-lemma:d-never-silent}, $c=z$. As just shown, every node is then active with $\lastout=\id(z)$. Since no down channel beep precedes the first initiation, the actual execution agrees with the continued one through phase $p$.

  \emph{Run time.} Let $\phi$ be the first phase of $J_{e+1}$ in the continued execution. From phase $\phi$ on, every node is active with $\lastout = \id(z)$ and has the fixed depth $depth(v) \equiv d(z,v) \pmod 3$ (\cref{S-lemma:d-z}~(4)). In phase $\phi$ the nodes at distance $e$ turn active and beep by (M1), since they were passive in $J_e$ (\cref{S-lemma:d-z}~(3)). After $\phi$ no node turns active. From $\phi$ on, every node $v$ that beeps in the up channel beeps in slot $d(z,v) \bmod 3$. A node $v$ listens in up channel slot $d(z,v)+1 \pmod 3$, and its neighbors $w$ have $d(z,w) \in \{d(z,v)-1, d(z,v), d(z,v)+1\}$, so it receives only beeps of neighbors with $d(z,w) = d(z,v)+1$. Hence, in a phase $\tau > \phi$, a node at distance $k$ beeps in the up channel only if a node at distance $k+1$ did so in phase $\tau-1$ (it was active in phase $\tau-1$, so rule (M1) does not apply). As no node is at distance more than $e$, no node at distance at least~$1$ beeps in the up channel in a phase $\tau \geq \phi + e$; in particular, $z$ receives nothing in its up channel slot from phase $\phi + e$ on. As $z$ is not silent before $\phi$, it first reaches $18$ consecutive silent phases in a phase $p_z$ with $\phi + 17 \leq p_z \leq \phi + e + 17$. Thus in the actual execution $z$ initiates the termination signal in phase $p_z$ and beeps in down channel slot $depth(z) = 0$ in phase $p_z+1$.
  \emph{After the initiation.} From phase $p_z+2$ on, the execution of \Restless can differ from the continued one, because nodes that have terminated no longer beep, also not in the slots of \Restless. As $p_z \geq \phi + 17$, no node has terminated before phase $\phi$; and by \cref{S-lemma:d-z}~(4), every node $v$ is active in phase $\phi$ with $\lastout = \id(z)$ and $depth \equiv d(z,v) \pmod 3$. So \cref{S-lemma:after-initiation} applies to $\phi$. Only $z$ ever initiates the signal. Every node that has not terminated keeps displaying the active role with $\lastout = \id(z)$ and its depth, also after the first terminations, and every node terminates after a phase $q \leq p_z + e + 1$, returning $\id(z) = \max_{v \in V} \id(v)$.
  The first phase of $J_{e+1}$ belongs to phase $T_{e+1} + 4 = t_{e+1} + 9\ell + 5 \leq (e+1)(9\,l(m) + 5)$ of the balanced execution (claim~\ref{S-claim:ti} in the proof of \cref{S-theorem:seq-campaigning-runtime}, $t_1 = 0$, $\ell = l(m)$), and each phase of the balanced execution consists of nine phases of \Quiescent. So all nodes terminate within $O(D\, l(m)) + O(D) = O(D \log n)$ phases of constant length. Here $l(m) = O(\log n)$, as identifiers have $O(\log n)$ bits.
  After termination, no node beeps.
\end{proof}

\paragraph{Exact round numbers}
The proofs also give the number of rounds without asymptotic notation.
Recall that $l(m)$ is the length of the highest identifier in bits, and let $e = \max_{v \in V} d(z,v) \leq D$.

\begin{corollary}
  \label{S-cor:exact-rounds}
  Let $n \geq 2$.
  \begin{tightenumerate}
  \item In \Restless, the $D$-th invocation of \Campaigning has terminated at every node after at most $9\,(D\,(9\,l(m)+5) - 4) = 81\,D\,l(m) + 45\,D - 36$ rounds, and at $z$ it terminates after exactly this number of rounds.
  \item In \Quiescent, every node $v$ terminates after exactly $9\,(e+1)(9\,l(m)+5) + e + d(z,v) + 10$ phases of $10$ rounds each. Hence, the last node terminates after exactly
  $810\,(e+1)\,l(m) + 470\,e + 550$ rounds, i.e., after at most $810\,(D+1)\,l(m) + 470\,D + 550$ rounds.
  \item In \Quiescent, every node $v$ can compute $d(z,v)$ and $e$ when it terminates, if it counts its rounds and invocations. So all nodes know a common round by which every node has terminated, and the diameter up to a factor of $2$, as $e \leq D \leq 2e$.
  \item The run time of \Quiescent is $\Theta(D \log n)$ rounds in every network; the last node does not terminate before $405\,D \log_2 n$ rounds.
  \end{tightenumerate}
\end{corollary}

\begin{proof}[Proof of \cref{S-cor:exact-rounds}]
  (1) By the proof of \cref{S-theorem:seq-campaigning-runtime}, $E_D(v) \leq t_D + 9\,l(m) + 1$ with $t_D = (D-1)(9\,l(m)+5)$, i.e., $E_D(v) \leq D\,(9\,l(m)+5) - 4$, and equality holds for $v = z$ by \cref{S-lemma:z-lockstep}. Each phase of the balanced execution consists of $9$ rounds.

  (2) We use the notation of the proof of \cref{S-theorem:terminate}. The first phase $\phi$ of $J_{e+1}$ is the first of the nine phases of \Quiescent that belong to phase $T_{e+1} + 4 = (e+1)(9\,l(m)+5)$ of the balanced execution, so $\phi = 9\,(e+1)(9\,l(m)+5) - 8$.

  We first show $p_z = \phi + e + 17$. For this calculation we consider the continued execution. By the proof of \cref{S-theorem:terminate}, $z$ receives no beep in its up channel slot from phase $\phi + e$ on, so it suffices that it receives one in every phase before $\phi + e$ in which it is active.
  Let $z = v_0, v_1, \dots, v_e$ be a shortest path to a node at distance $e$, and let $\phi_i$ be the first phase of $J_{i+1}$, so $\phi_e = \phi$.
  By \cref{S-lemma:d-z}~(3) and~(4), $v_i$ is active with $\lastout = \id(z)$ and $depth \equiv i \pmod 3$ in every phase $t \geq \phi_i$, and it displays the passive role in the phases of $J_i$ if $i \geq 1$; in particular, it is not active in phase $\phi_i - 1$.
  We claim that, for $0 \leq i < e$, the node $v_i$ receives a beep in its up channel slot in every phase $t$ with $\phi_i \leq t \leq \phi + e - i - 1$; for $i = 0$, this is what we need, as $z$ is not active before $\phi_0$.
  We use induction on $t$, for all $i$ at once. As $v_i$ is active with $depth \equiv i$ in phase $t$, it listens in up channel slot $i+1 \pmod 3$ and beeps at most in up channel slot $i \pmod 3$, so it suffices that $v_{i+1}$ beeps in slot $i+1 \pmod 3$ in phase $t$.
  If $v_{i+1}$ is not active in phase $t$, it beeps in all three up channel slots. Otherwise, $t \geq \phi_{i+1}$, since $v_{i+1}$ displays the passive role in $J_{i+1}$, i.e., in the phases from $\phi_i$ up to $\phi_{i+1} - 1$; so $depth(v_{i+1}) \equiv i+1$ in phase $t$.
  If $t = \phi_{i+1}$, then $v_{i+1}$ was not active in phase $t-1$ and beeps by rule (M1).
  If $t > \phi_{i+1}$, then $i+1 < e$, since $t \leq \phi = \phi_e$ for $i = e-1$; as $\phi_{i+1} \leq t-1 \leq \phi + e - (i+1) - 1$, the node $v_{i+1}$ received a beep in its up channel slot in phase $t-1$ by the induction hypothesis, and it relays this beep in phase $t$.
  So the first $18$ consecutive phases in which $z$ is silent are $\phi + e, \dots, \phi + e + 17$, and $p_z = \phi + e + 17$.

  By \cref{S-lemma:after-initiation}~(2), every node $v$ terminates after phase $p_z + d(z,v) + 1$ or earlier. It does not terminate earlier: the first beep in the down channel is sent by $z$ in phase $p_z + 1$, and it is relayed by one hop per phase, so $v \not= z$ receives no beep in the down channel before phase $p_z + d(z,v)$, and it terminates one phase after the first such beep; $z$ terminates after phase $p_z + 1$.
  Thus $v$ terminates after phase $\phi + e + 18 + d(z,v) = 9\,(e+1)(9\,l(m)+5) + e + d(z,v) + 10$. For $d(z,v) = e$, this gives $10 \cdot (9\,(e+1)(9\,l(m)+5) + 2e + 10) = 810\,(e+1)\,l(m) + 470\,e + 550$ rounds.

  (3) When $v$ terminates, it returns $\id(z)$ (\cref{S-theorem:terminate}), so it knows $\id(z)$ and $l(m)$.
  In the continued execution, $v$ starts the $j$-th invocation with campaigning-identifier $\id(z)$ if and only if $j \geq d(z,v) + 1$ (\cref{S-lemma:z-wave}). Since the executions agree through phase $\phi$, for $v\not=z$ the last change of $\lastout$ occurs at the end of invocation $d(z,v)$, in which $v$ adopts $\id(z)$ in the passive role, before phase $\phi$. There is no later change by \cref{S-lemma:z-wave,S-lemma:after-initiation}. At $z$ the output never changes. It suffices to keep the index of the last invocation that changed $\lastout$, initially~$0$.
  By~(2), $v$ terminates after
  \[ 9\,(e+1)(9\,l(m)+5) + e + d(z,v) + 10 \;=\; e\,(81\,l(m)+46) + 9\,(9\,l(m)+5) + d(z,v) + 10 \]
  phases. As $v$ knows this number, $l(m)$ and $d(z,v)$, it can solve for $e$. The last node terminates after $810\,(e+1)\,l(m) + 470\,e + 550$ rounds by~(2), which $v$ can now compute; this is the common round.
  Lastly, $e \leq D$ holds by the definition of $D$, and $d(u,w) \leq d(u,z) + d(z,w) \leq 2e$ for all $u,w \in V$, i.e., $D \leq 2e$.

  (4) The upper bound is \cref{S-theorem:terminate}. For the lower bound, the $n$ identifiers are distinct positive integers, so the highest one is at least $n$, and $l(m) = \lfloor \log_2 \id(z) \rfloor + 1 \geq \lfloor \log_2 n \rfloor+1 > \log_2 n$. With $e \geq D/2$ from~(3), the last node terminates by~(2) after more than $810\,e\,l(m) \geq 405\,D \log_2 n$ rounds.
\end{proof}

\paragraph{The number of silent phases}
The threshold of $18$ silent phases in \Quiescent is not optimized; for $n \geq 2$, a single silent phase suffices.
If an active candidate is silent in some phase, then it is $z$ (\cref{S-lemma:d-never-silent}), and in this phase every node is active with $\lastout = \id(z)$ and $depth \equiv d(z,v) \pmod 3$ (\cref{S-lemma:d-z-never-silent,S-lemma:d-z}), so that \cref{S-lemma:after-initiation} applies to this phase already.
With this threshold, every node terminates exactly $17$ phases, i.e., $170$ rounds, earlier than stated in \cref{S-cor:exact-rounds}~(2). The formalization proves correctness and the corresponding round bounds with and without the wake-up protocol for every threshold $K\geq1$. In the per-node phase counts of \cref{S-cor:exact-rounds}~(2) and \cref{S-cor:wake-up}, the final summand $10$ becomes $K-8$.

\section{Proof for \texorpdfstring{\cref{M-sec:wake-up-protocol}}{Section 6}}
\label{S-supp:wakeup}
\begin{corollary}
  \label{S-cor:wake-up}
  Let $n \geq 2$, let $W = \max_{v \in V} \min_{s \in S} d(s,v)$ be the largest distance of a node to a node that wakes up in round~$0$, and let $W' = \max\{0, W-1\}$.
  With the wake-up protocol, \Quiescent is correct, i.e., every node returns $\max_{v \in V} \id(v)$ and no node beeps after the last node has terminated. Every node $v$ terminates after at most $9\,(W' + (e+1)(9\,l(m)+5)) + e + d(z,v) + 10$ phases of $22$ rounds each, counted from round~$0$. Hence, the last node terminates after at most
  \[ 1782\,(e+1)\,l(m) + 1034\,e + 198\,W' + 1210 \]
  rounds. If $W \leq 1$, both bounds hold with equality.
\end{corollary}

\begin{proof}[Proof of \cref{S-cor:wake-up}]
  \emph{Waking up.} We first consider the continued execution, in which no node terminates. A node \emph{joins the execution} at the first original slot it executes. This is distinct from participation in the balanced counter, which requires state \state{Count}. Until a node is awake, we call it asleep, including the intermediate snooze state. We count an original slot as completed at the end of its silent second slot. In particular, we read the display after the first such pair, before the control slots. A phase of \Quiescent now consists of $2 + 2 \cdot 10 = 22$ rounds. In an original slot and the slot after it, no node receives two consecutive beeps, as the second slot is always silent; the last of these slots is silent as well. Moreover, an awake node beeps in both wake-up slots of a phase or in neither, so an asleep node that receives a beep in the second wake-up slot also received one in the first, and is awake before the first original slot. So an asleep node turns awake only in the two wake-up slots at the beginning of a phase of the balanced execution. A newly awakened node joins the execution after these two slots, so it first sends a wake-up pair in the next phase of the balanced execution. By induction, all awake nodes agree on the beginning of these phases, and a node at distance $w\geq1$ from $S$ turns awake in the wake-up slots of phase $w$ of the balanced execution, after $198(w-1)+2$ rounds. Thus all nodes have joined by the first original slot of phase $W'+1$, and neighbors join at most one balanced phase apart.

  \emph{Late starts.} We regard an asleep node as a node in state \state{Count} of the first invocation with $counter = 0$ that sends no beeps. While a node $v$ is asleep, a neighbor $u$ runs at most one phase of the balanced execution, in which it can only increment its counter from $0$ to $1$. Start the induction for each edge in the first phase in which both endpoints have joined. Their positions are then both $0$, their counters differ by at most one, and neither has fixed a reception, since the first reception is fixed on incrementing from $1$ to $2$. Hence the proofs of \cref{S-lemma:reset-wait,S-lemma:balanced-counter,S-lemma:same-reset-count,S-lemma:d-positions} apply from this phase on. Whenever a node fixes a reception, all its neighbors have already joined. This gives the same simulated rounds as in the proof of \cref{S-cor:balanced-execution-intermediate-results}. For the progress argument there, start with $\tau=W'$ for the first invocation, since all nodes have joined by the first original slot of phase $W'+1$. We use \cref{S-lemma:d-waiting,S-lemma:d-display,S-lemma:d-ab,S-lemma:d-stable,S-lemma:d-join,S-lemma:d-depth-parent,S-lemma:z-wave} with these starting times. Before joining the execution, a node retains its initial display and depth in the analysis. Only nodes in $S$ transmit before they join, in the two initial wake-up slots. In particular, whenever a node operates in \state{Reset-Wait}, it and all its neighbors have already joined. For a node that finished the invocation in the passive role, the argument of \cref{S-lemma:d-join} therefore applies to each of the nine phases of its last waiting block.
  The proof of \cref{S-lemma:d-never-silent} uses in addition that a neighbor of an active node beeps in all up channel slots if it is not active. This holds, as a node is active only if it has already finished an invocation. For this, its counter must have reached at least $2$, which is impossible while a neighbor is asleep.

  \emph{Depths.} Once a node $v$ is an active follower of $z$, it remains one, as it finishes all later invocations in the active role with output $\id(z)$ (\cref{S-lemma:z-wave}). The depth of $z$ is $0$ (\cref{S-lemma:d-stable}). For $v\not=z$, by \cref{S-lemma:d-depth-parent}, its depth as an active follower of $z$ is congruent to the length of its depth-parent path modulo~$3$. This length is $d(z,v)$. Indeed, by \cref{S-lemma:z-wave}, $v$ adopts $\id(z)$ in invocation $d(z,v)$. The distance thus strictly decreases towards $z$ along the path, by exactly one as consecutive nodes are adjacent.

  \emph{The first initiation.} Let $\tau_i = W' + (i-1)(9\,l(m)+5)$. As above, all nodes have started the first invocation by the end of phase $\tau_1$, counting an asleep node as having started this invocation. All nodes have joined by the first original slot of phase $\tau_1+1$. By induction, the upper bound in the proof of \cref{S-theorem:seq-campaigning-runtime} gives $B_i(v) \leq \tau_i$ for every node $v$ and every $i\geq1$. In phase $B_{e+2}(v) \leq \tau_{e+2}$, $v$ is in state \state{Reset-Wait} after invocation $e+1$, which it finished in the active role with output $\id(z)$ (\cref{S-lemma:z-wave}). So from the first phase $\phi' = 9\,\tau_{e+2} - 8$ of \Quiescent that belongs to phase $\tau_{e+2}$ on, every node is an active follower of $z$ with matching depth (\cref{S-lemma:d-display}~(4) and the preceding paragraph). As in the proof of \cref{S-theorem:terminate}, $z$ then receives no beep in its up channel slot from phase $\phi' + e$ on. Hence a first phase $p$ in which some candidate $c$ initiates the termination signal exists and satisfies $p \leq \phi' + e + 17$.

  \emph{Only $z$ initiates.} The actual execution agrees with the continued one through $p$. The candidate $c$ is active and silent in phases $p-17,\dots,p$. By \cref{S-lemma:d-never-silent}, $c=z$, and every node has been an active follower of $z$ by phase $p-17$. Thus all nodes are awake in phase $p-17$ and are active followers of $z$ with matching depths. In particular, no node terminates while another node is asleep.

  \emph{After the initiation.} Let $P$ be the phase of the balanced execution to which $p-17$ belongs. All nodes have joined by the first original slot of $P$, since they join only at such a boundary. At its beginning the positions and counters on every edge satisfy the bounds proved above, and all actions determined so far agree with the synchronous simulations. Start the argument of \cref{S-lemma:after-initiation} at this boundary, with $\phi=p-17$. In particular, a neighbor that transmits in a data slot of $P$ or a later phase has executed the corresponding earlier counter slot of that same phase. The argument for ($*$) thus applies even to nodes that missed the first phases of the balanced execution. It follows that every node $v$ terminates after phase $p+d(z,v)+1$ or earlier, returns $\id(z)$ and sends no further beep.

  \emph{Run time.} With $\tau_{e+2} = W' + (e+1)(9\,l(m)+5)$ and $p\leq 9\,\tau_{e+2}-8+e+17$, this gives the claimed bounds. The last node terminates after at most $22 \cdot (9\,(W' + (e+1)(9\,l(m)+5)) + 2e + 10)$ rounds.
  If $W \leq 1$, then $W' = 0$ and all nodes have joined by the first original slot of phase~$1$, as in \cref{S-cor:exact-rounds}, so the numbers of phases are the same as there.
\end{proof}

\section{Extended Discussion of Related Work}
\label{S-app:related}
\subsection{Related Work}
In the asymptotic bounds in this section, we take logarithmic factors to be at least one.
Leader election is one of the fundamental problems in distributed computing, often used as the first step for solving a myriad of other problems in networks.
As such, the problem was studied over decades in various communication and network models \cite{Lynch1996}.

In radio networks, communication takes usually place in synchronous rounds, and nodes may either transmit or listen in every round.
If a node transmits, it cannot hear incoming messages, but the message is sent to all its neighbors at once.
If a node listens, it receives messages from all its neighbors, but the message obtained depends on the model of collision detection.
Should collision detection be available, then a node can separate between no message sent, exactly one message sent, or a collision of multiple messages.
With no collision detection available nodes can only distinguish between exactly one message sent to it or just noise.

Leader election in radio networks was first considered in single-hop radio networks, followed by the study of multi-hop radio networks.
We start with a short coverage of the single-hop case:

For deterministic algorithms in single-hop radio networks, the run time highly depends on the availability of collision detection:
With collision detection, it is $\Theta( \log n)$ \cite{Capetanakis1979,Greenberg1985,Hayes1978,Tsybakov1978}, while without collision detection, it is $\Theta(n  \log n)$~\cite{Clementi2003}.
A similar case can be made for randomized algorithms in single-hop radio networks:
With collision detection, the expected run time is $\Theta(\log \log n)$ \cite{Willard1986}.
The run time
is $O(\log n)$ w.h.p.
Should no collision detection be available, then the run time increases to $\Theta(\log n)$ in the expected case \cite{Bar-Yehuda1992,Kushilevitz1998}, and to $\Theta(\log^2 n) $ w.h.p.\ \cite{Jurdzinski2005}.
In the context of single-hop beeping networks, Gilbert and Newport~\cite{DBLP:conf/wdag/GilbertN15} also studied the size constraints on the leader election algorithm's state machine representation, recently also considering so-called noisy processes~\cite{DBLP:conf/podc/GilbertN17}, inspired by biological distributed algorithms.

We would argue that the study of leader election in multi-hop radio networks can be divided into the following fields for related work to our results.
One can consider (1)~radio networks with or (2)~without collision detection, and (3)~the beeping model.
Second, the used algorithms can be either deterministic or randomized.
We refer to \cite{Chlebus2012,Ghaffari2013,Kowalski2013} for an extended overview of these areas.

For deterministic algorithms, Kowalski and Pelc \cite{Kowalski2013}~displayed the discrepancy between models with and without collision detection.
They showed that if collision detection is available, the run time is $\Theta(n)$, while without collision detection, there is a lower bound of $\Omega(n \log n)$.
Chlebus, Kowalski, and Pelc~\cite{Chlebus2012} give a deterministic algorithm for the model without collision detection with a run time of $O(n \log^{3/2}n\sqrt{\log \log n})$. Moreover, Czumaj and Davies~\cite{DBLP:journals/siamcomp/CzumajD18} improve the run time for small diameter networks and consider directed networks as well.
The $O(n)$ algorithm with collision detection of Kowalski and Pelc \cite{Kowalski2013} relies on a careful combination of multiple innovative techniques, e.g., remote token elimination and distributed fuzzy-degree clustering.
In contrast to the model in this article, they require messages of logarithmic size, collision detection, and the knowledge of an upper bound polynomial in the number of identifiers.
Our algorithm can be simulated therein since their model is strictly stronger.
Asymptotically, we achieve a better run time for graphs with a diameter $D \in o(n/\log n)$, cf.~\cite{Ghaffari2013}.

For randomized algorithms in radio networks without collision detection, Chlebus, Kowalski, and Pelc~\cite{Chlebus2012} and Ghaffari and Haeupler~\cite{Ghaffari2013}~broke the $\Omega(n \log n)$ barrier from deterministic algorithms.
Chlebus, Kowalski, and Pelc~\cite{Chlebus2012} present a randomized algorithm with $O(n)$ expected time and prove a lower bound of $\Omega(n)$.
In parallel, Ghaffari and Haeupler~\cite{Ghaffari2013} obtained an algorithm for radio networks without collision detection which elects a leader in $O((D \log \frac{n}{D} + \log^3 n) \cdot \min\{\log \log n, \log \frac{n}{D}\})$ w.h.p., i.e., in $O(n)$ as well, close to their lower bound~\cite[Corollary~3.2]{Ghaffari2014} of $\Omega(D \log \frac{n}{D} + \log^2 n)$ for non-synchronous wake-up. For synchronous wake-up, the corresponding lower bound is $\Omega(D+\log^2 n)$.
The above two algorithmic results from~\cite{Chlebus2012,Ghaffari2013} use logarithmic size messages and also assume that an upper bound on the network size is known.
Further advances leverage spontaneous transmissions, which Haeupler and Wajc~\cite{DBLP:conf/podc/HaeuplerW16} used for faster broadcasting: Czumaj and Davies~\cite{DBLP:conf/podc/CzumajD17,CzumajD21jacm} solve both broadcasting and leader election in $O(D \frac{\log n}{\log D}+ \log^{O(1)}n)$ time w.h.p., respectively $O(D)$ if $D$ is polynomial in $n$.

 Ghaffari and Haeupler~\cite{Ghaffari2013} also studied randomized leader election  w.h.p.\ in the beeping model.
Their algorithm runs in $O((D + \log n \log \log n) \cdot \min(\log \log n,$ $\log{\frac{n}{D}}))$ time, with a lower bound of $\Omega(D+\log n)$.
To choose the random starting set of candidates, they rely on knowledge of $n$, while we assume our algorithms to be uniform.
To cope with overlapping transmissions, they present a sophisticated technique using superimposed codes.
Given $n$ and $D$, Czumaj and Davies obtain an expected run time of $O(D+\log n)$~\cite{DBLP:conf/podc/CzumajD16}.
We deem our overhead of $O(\log n)$ in the worst case bearable.

The authors of \cite{Ghaffari2013} also consider a variant of the beeping model in which only a subset $S \subseteq V$ of the nodes wakes up in round $0$ \cite{Ghaffari2014}.
We adapt our algorithm to this setting in \cref{M-sec:wake-up-protocol}.
The difficulty is to allow nodes that are being woken up by neighbors to synchronize their execution with that of nodes already awake.
The related wake-up problem, where nodes may also activate spontaneously and no collision detection is available was studied in its own right, for single-hop \cite{Gasieniec2001} as well as multi-hop \cite{Chrobak2007} networks, see also~\cite{DBLP:journals/tpds/CzyzowiczGKP11}.
In \cite{Pelc2007} the goal is to activate the whole network if exactly one node is active initially.

Lastly, Dufoulon, Burman, and Beauquier~\cite{new} improved on our and the results of Ghaffari and Haeupler~\cite{Ghaffari2013} and Czumaj and Davies~\cite{DBLP:conf/podc/CzumajD16} for the beeping model.
First, for randomized algorithms, Dufoulon et al.\ obtain a run time of $O(D + \log n)$ w.h.p.\ without identifiers, if a polynomial upper bound on the number of nodes is provided.
Second, for deterministic algorithms with unique identifiers, they achieve a run time of $O(D + \log n)$ in a uniform setting, which matches the lower bound of $\Omega(D+\log n)$ from~\cite{Ghaffari2013}.
To these ends, Dufoulon, Burman, and Beauquier in a first step extend a new information diffusion technique from Casteigts et al.~\cite{DBLP:journals/algorithmica/CasteigtsMRZ19,DBLP:conf/wdag/CasteigtsMRZ16} to the beeping model, which allows to distribute the largest identifier in a pipelined fashion. In a second step, in order to achieve quiescence respectively termination, Dufoulon, Burman, and Beauquier adapt the overlay network approach (see Section~\ref{M-sec:terminating}).
While their deterministic algorithm is asymptotically faster than ours, its phases are long, though of constant length: with the parameters given in~\cite{new}, each phase consists of $1664$ rounds for communication and $8320$ rounds for termination detection, i.e., of $9984$ rounds.
Let $l$ be the length of the highest identifier, and let $e \leq D$ be the largest distance of a node from the leader.
For $n\geq 2$, we count complete phases through the last node's exit from the election loop of~\cite[Algorithm~2]{new}. As in Section~1.2 of the article, we use the deletion rule of Casteigts et al.~\cite[pp.~1908--1909]{DBLP:journals/algorithmica/CasteigtsMRZ19}. Among all deletions allowed by rules~1 and~2 of~\cite{new}, the node chooses one that deletes the most letters.
As in~\cite[Table~2]{new}, we decode length differences using the centered residue, here in $[-6,6]$ modulo~$13$. The formalization verifies that each node correctly decodes every received prefix using the length modulo~$13$ and up to six trailing bits.
Write $a=2l+1$ for the length of the encoded highest identifier. For this variant, the Lean formalization proves the following two properties used in the count. In the dissemination algorithm the leader remains a candidate and every node at distance $d$ has the leader's prefix from phase $a+6d$ on. Only the node with the highest identifier can be the first to leave the loop as leader.

Until the first exit, the prefixes evolve as in the dissemination algorithm. We count the joining phase as age zero. A node listens to its children in the up channel and to its parent in the down channel, at depths one higher and one lower modulo three, respectively. From age six a root exits only if it is off the border and hears no child in the up channel. The leader starts its overlay network in phase $a$ and first tests for silence in phase $a+6$~\cite[Section~3.2.2]{new}. If no node has left the loop before phase $a+6d$, a node at distance $d$ joins in that phase, since each layer invites the next one to join six phases later. Thus consecutive layers along a shortest path to a farthest node start six phases apart. Each non-root node beeps towards the leader in its first seven phases in the overlay. These beeps and their relays leave no gap at the leader: the first beep from layer $d$ arrives in phase $a+6d+d-1$, and the last of the seven arrives six phases later. Nor can a border node originate a later beep, since by its seventh phase all its neighbors have the leader's prefix. Hence the last beep reaches the leader in phase $a+7e+5$. The leader leaves the loop and sends the termination signal in phase $a+7e+6=2l+7e+7$. Its neighbors leave the loop in the same phase, and the signal advances one hop per phase. The last node thus leaves the loop in phase $2l+8e+6$, i.e., after $9984\,(2l+8e+6)$ rounds. This count excludes the relay in the following phase. In our algorithm each node terminates after sending or relaying the signal.

Our algorithm needs $810\,(e+1)\,l + 470\,e + 550$ rounds (\cref{S-cor:exact-rounds}), which is smaller whenever $l \leq 98$ or $e \leq 23$, e.g., for all networks with $64$-bit identifiers, see \cref{M-fig:comparison}.
For identifiers of at most $48$ bits, it needs less than half as many rounds.
We note that the constants in~\cite{new} were not optimized.
In their paper, they~\cite{new} also leverage these deterministic leader election results for more efficient symmetry-breaking and communication procedures.
The beeping model has also been studied with noisy channels, where Ashkenazi, Gelles, and Leshem~\cite{AshkenaziGL22} obtain a randomized leader election algorithm by simulation,
and with severely restricted nodes: Vacus and Ziccardi~\cite{VacusZ25} give a uniform protocol with only six states and without identifiers, which converges to a single leader in $O(D^2 \log n)$ rounds with high probability (or $O(D \log n)$ if $D$ is known up to a constant factor), but in which nodes do not learn that a single leader has been elected.
Further work on the beeping model since our extended abstract includes simulations of message passing, where Davies-Peck~\cite{DaviesPeck25} gives a randomized simulation of polynomially many rounds of Broadcast CONGEST in $O(\Delta \log n)$ noisy or noiseless beeping rounds per simulated round w.h.p., with matching lower bounds; the effect of noise on single-hop beeping protocols~\cite{EfremenkoKS20}; multi-broadcast~\cite{BeauquierBDD19}; and synchronization primitives for networks in which nodes wake up at arbitrary times~\cite{DufoulonBB20,FeldmannKS20}, a setting related to the wake-up variant we consider in \cref{M-sec:wake-up-protocol}.
Recently, Kowalski and Mosteiro~\cite{KowalskiM26} generalized the model to weighted beeping networks, where a node hears a beep only if the signals of its beeping neighbors are strong enough in total.
If initially awake nodes beep immediately and each other node wakes up on the first beep and relays it in the next round, neighbors start at most one round apart. Three rounds then suffice to simulate one round of an algorithm for synchronized clocks. Dufoulon, Emek, and Gelles~\cite{DufoulonEG23} use this in their randomized shortest path algorithms, and point to~\cite{DBLP:conf/wdag/ForsterSW14} for such simulations.
Our balanced execution also keeps neighbors at most one step apart, but in addition composes algorithms that terminate at different times at different nodes.
Czumaj and Davies also published journal versions of their leader election results~\cite{CzumajD19tcs,CzumajD21jacm}.

Deterministic symmetry breaking in the beeping model with unique identifiers has progressed as well.
Beauquier, Burman, Dufoulon, and Kutten~\cite{BeauquierBDK18} give uniform deterministic protocols for maximal independent set and $(\Delta+1)$-coloring that run in $O(\Delta^2 \log n + \Delta^3)$ rounds, where $\Delta$ is the maximum degree,
and Garncarek, Kowalski, Kutten, and Mosteiro~\cite{GarncarekKKM25} deterministically simulate a round of the CONGEST model in $O(\Delta^2 \log^{O(1)} n)$ beeping rounds, which improves the dependence on $\Delta$ of deterministic maximal independent set computation.
Giakkoupis, Turau, and Ziccardi~\cite{GiakkoupisTZ26} compute a maximal independent set with randomized algorithms that are self-stabilizing, i.e., that recover from arbitrary initial states, provided that nodes have some knowledge of the degrees and can listen while beeping.
In contrast, our algorithm relies on a common initial state.
For nodes that are even weaker than ours, leader election has been studied in the stone age model~\cite{EmekW13}, where nodes are randomized finite automata without identifiers:
there, Afek, Emek, and Kolikant~\cite{AfekEK18} show that a leader can be selected from a bounded number of initial candidates in $\tilde{O}(D)$ time, while for an unbounded number of candidates no algorithm succeeds with constant probability,
Emek and Keren~\cite{EmekK21} give a self-stabilizing synchronizer and self-stabilizing leader election, both for a known bound on the diameter,
and Alistarh, Rybicki, and Voitovych~\cite{AlistarhRV25} study stable leader election by population protocols on general interaction graphs.
Finally, leader election has recently been studied in content-oblivious networks, in which every message arrives with its content destroyed, so that only its arrival carries information~\cite{FreiGGN26,ChalopinCCDZ25}.
As in our setting, the deterministic algorithms among them rely on unique identifiers, and the distinction between algorithms that terminate and algorithms that merely become quiescent reappears there.

\subsection{Work Building on the Preliminary Version}
The algorithm and the techniques of the preliminary version of this article~\cite{DBLP:conf/wdag/ForsterSW14} have been used in later work in three ways.

\paragraph{The algorithm as a subroutine}
Czumaj and Davies~\cite{DBLP:conf/opodis/CzumajD15,CzumajD19jpdc} study global communication in the beeping model.
Their algorithms for multi-broadcast begin with our deterministic leader election, since it needs no knowledge of the network: the elected leader then coordinates the network, and the highest identifier serves as an upper bound on all identifiers.
They use a time $t$ known to the leader such that nodes at distance $i$ have terminated by time $t+i$. In our algorithm, the termination signal takes one phase of ten rounds per hop (\cref{S-lemma:after-initiation}). With simultaneous starts, we can simply take $t$ to be the common round by which all nodes have terminated (\cref{S-cor:exact-rounds}~(3)). A subsequent algorithm can thus start at all nodes at the same time.

\paragraph{The overlay network}
Dufoulon, Burman, and Beauquier~\cite{new} detect the termination of their time-optimal algorithm with an adapted version of our overlay network (\cref{M-sec:terminating}), in which the beeps also indicate to which overlay network they belong, so that different overlay networks do not interfere with each other; see also \cref{M-sec:related-work}.

\paragraph{The balanced execution}
Beauquier, Burman, Dufoulon, and Kutten~\cite{BeauquierBDK18} build their deterministic protocols for maximal independent set and $(\Delta+1)$-coloring from phases that end at different times at different nodes.
Our balanced execution technique (\cref{M-sec:balanced-executions}) keeps neighbors synchronized in this situation; they extend it to nested phases, i.e., to algorithms with loops inside of loops, where neighbors wait for each other at the end of each loop, see also the thesis of Dufoulon~\cite{Dufoulon19thesis}.

\medskip
The guarantees and the asymptotic run time of our algorithm are the same as those stated in the preliminary version, so that the corrections in the present article do not affect results that use the algorithm as a subroutine.
For the balanced execution and for the overlay network, we recommend to use the versions given here.

\clearpage
\pdfbookmark[0]{Lean Formalization}{lean-formalization}
\section*{Lean Formalization}

The accompanying archive \texttt{lean-proofs.zip} contains the Lean 4 source
for the article and proof supplement. The result index
(\texttt{lean/RESULTS.md}) maps the 27 lemmas, four theorems, and seven
corollaries to their Lean declarations. It also identifies which declarations
jointly establish a stated result.

The project pins Lean 4.24.0 and specifies the Mathlib revision used for the real
asymptotic bounds. After unpacking the archive, run
\texttt{bash scripts/check-lean.sh} from its root. The script builds the
library, checks the examples and exact timing results, and audits the
declarations' axiom dependencies.

The comparison in Section~\ref{M-sec:related-work} uses the DBB variant that chooses a longest
permitted deletion. The cited DBB protocol with its printed rule priority
is a separate formalization question.

\end{document}